\ifdefined\pdfoutput\pdfoutput=1\fi
\documentclass[11pt,a4paper]{article}
\usepackage[margin=24mm]{geometry}
\usepackage{iftex}
\ifPDFTeX
  \usepackage[T1]{fontenc}
  \usepackage[utf8]{inputenc}
  \usepackage{lmodern}
\else
  \usepackage{fontspec}
\fi
\usepackage{amsmath,amssymb,booktabs,array,longtable,tabularx,graphicx}
\usepackage{microtype,xcolor,enumitem}
\usepackage{soul}
\usepackage[numbers,sort&compress]{natbib}
\usepackage{tikz}
\usetikzlibrary{arrows.meta,positioning,fit,calc,shapes.geometric}
\usepackage[unicode,colorlinks=true,linkcolor=teal,citecolor=teal,urlcolor=teal]{hyperref}
\usepackage{xurl}
\newcolumntype{P}[1]{>{\raggedright\arraybackslash}p{#1}}

\newcolumntype{Y}{>{\raggedright\arraybackslash}X}
\title{Machine Learning for Materials Property Prediction: A Critical Survey}
\usepackage{authblk}

\author{Jianjun Hu}
\affil{Department of Computer Science and Engineering\protect\\University of South Carolina, Columbia, SC 29201, USA\protect\\\href{mailto:jianjunh@cse.sc.edu}{jianjunh@cse.sc.edu}}
\begin{document}
\maketitle
\begin{abstract}
Machine learning has become a cornerstone of inorganic materials property prediction, enabling high-throughput screening, generative design, and autonomous discovery. This survey traces the evolution of the field from hand-crafted descriptors and classical machine learning to equivariant neural networks and universal foundation models. Building on nearly forty previous reviews, we provide a unified perspective on materials representations, learning paradigms, property-specific applications, small-data learning, out-of-distribution generalization, and benchmarking. By synthesizing evidence across diverse property domains, we identify several recurring patterns that have important implications for materials discovery. Random-split evaluations on redundant databases often overestimate predictive performance on unexplored materials, while benchmark design can substantially alter model rankings. For complex properties, learning physically meaningful intermediate quantities, such as spectral functions, migration barriers, and force constants, can improve generalization over direct property regression. We further highlight the importance of integrating physical knowledge, exploiting heterogeneous data, and quantifying uncertainty under distribution shift. We argue that advancing machine learning for materials discovery requires a broader focus on reliable extrapolation, uncertainty calibration, and experimental synthesizability. To facilitate future research, we release \url{https://github.com/usccolumbia/awesome-materials-property-prediction}, a curated collection of 600 verified resources accompanied by a comprehensive compilation of materials property datasets.
\end{abstract}
\noindent\textbf{Keywords:} materials property prediction; graph neural networks; materials descriptors; representation learning; out-of-distribution generalization; small data; transfer learning; Matbench; JARVIS-Leaderboard; interatomic potentials.
\clearpage
\section{Introduction}
The properties of a crystalline material---its formation energy, band gap, elastic moduli, thermal and ionic conductivity, dielectric and piezoelectric response---are determined by its composition and periodic atomic arrangement. Computing them from first principles is reliable but expensive, and measuring them is slower still. Machine-learning (ML) property predictors replace or pre-screen these calculations by learning the mapping from a composition or structure to a property from existing data \citep{Ramprasad2017Informatics,Butler2018Nature,Schmidt2019Npj}. They are now embedded in nearly every stage of computational materials discovery: they rank candidates from substitution and generative models, estimate thermodynamic stability before density-functional theory (DFT) relaxation \citep{Merchant2023Gnome,Riebesell2025Matbenchdiscovery}, and supply the objective functions for Bayesian and active-learning loops \citep{Lookman2019ActiveLearning}.

The field has passed through three overlapping eras. The first, roughly 2012--2017, paired hand-crafted descriptors of composition and local structure with kernel ridge regression, random forests, and gradient-boosted trees \citep{Rupp2012Fast,Bartok2013Representing,Meredig2014Combinatorial,Ward2016Magpie}. The second began with the crystal graph convolutional neural network \citep{Xie2018CGCNN} and related message-passing models \citep{Schutt2017SchNet,Chen2019MEGNet}, which learn representations directly from atoms and bonds; successive generations added line-graph angles \citep{Choudhary2021ALIGNN}, attention and transformers \citep{Yan2022Matformer,Yan2024ComFormer,Taniai2024Crystalformer}, and rotational equivariance \citep{Batzner2022NequIP,Batatia2022MACE}. The third, from 2022, is the era of large pretrained models: universal machine-learning interatomic potentials (uMLIPs) trained on millions of DFT frames \citep{Chen2022M3GNet,Deng2023Mptrj,Batatia2023MACEMP0,BarrosoLuque2024Omat24,Wood2025UMA}, and language models that read crystal descriptions or CIF text \citep{Rubungo2025Llmprop,Antunes2024Crystallm,Jablonka2024Predictive}.

Reported accuracy has improved steadily across these eras, but a parallel literature has shown that much of the apparent progress depends on how models are evaluated. Materials databases are highly redundant, so random train--test splits place near-duplicates on both sides and inflate scores \citep{Li2023Redundancy,Li2024MDHIT}. Accurate formation energies do not imply accurate stability predictions \citep{Bartel2020Stability}. Models trained on one database version degrade on the next \citep{Li2023Robustness}, and performance collapses on structurally or chemically novel test sets \citep{Meredig2018Extrapolation,Omee2024Ood}. Most target properties beyond DFT energies have only hundreds to a few thousand labeled examples, and experimental data are scarcer still \citep{Zhuo2018Bandgap,Xu2023SmallDataReview}. These issues are why community benchmarks---Matbench \citep{Dunn2020Matbench}, Matbench Discovery \citep{Riebesell2025Matbenchdiscovery}, and JARVIS-Leaderboard \citep{Choudhary2024Jarvisleaderboard}---have become central to the field.

\subsection{Scope and contributions}
This survey covers ML prediction of properties of inorganic, mainly crystalline, materials from composition and/or structure. Molecular property prediction, polymers, and catalysis are discussed only where a method transferred to crystals. Generative design and crystal structure prediction are out of scope except where property predictors serve as their evaluators. Section~\ref{sec:related} relates it to earlier reviews. Its distinguishing emphasis is the joint treatment of representation and model design with \emph{generalization}: redundancy, out-of-distribution (OOD) evaluation, uncertainty, and small-data learning, and with the benchmarks and leaderboards that operationalize them.

\begin{figure}[!tbp]
\centering
\resizebox{\linewidth}{!}{\providecommand{\figsub}[1]{{\tiny\color{black!60}#1}}
\begin{tikzpicture}[x=1mm,y=1mm,font=\sffamily\scriptsize,
group/.style={draw=#1!60!black,rounded corners=3pt,fill=#1!4,minimum width=64mm,minimum height=46mm},
gtitle/.style={font=\sffamily\footnotesize\bfseries,anchor=north west},
item/.style={anchor=west,align=left,text width=50mm,font=\sffamily\scriptsize},
arr/.style={-{Stealth[length=1.8mm]},thick,draw=black!40}]
\node[group=teal,anchor=north west] at (0,100) {};
\node[group=orange,anchor=north east] at (172,100) {};
\node[group=blue,anchor=south west] at (0,0) {};
\node[group=violet,anchor=south east] at (172,0) {};
\node[gtitle,text=teal!50!black] at (2,98.5) {Discovery: filter and rank};
\node[gtitle,text=orange!50!black] at (110,98.5) {Design: steer generation};
\node[gtitle,text=blue!50!black] at (2,44.5) {Decisions: use the uncertainty};
\node[gtitle,text=violet!50!black] at (110,44.5) {Knowledge: fill gaps and explain};
\node[draw=teal!70!black,line width=1pt,rounded corners=5pt,fill=teal!12,minimum width=38mm,minimum height=26mm,align=center] (hub) at (86,50)
  {\textbf{Property model}\\[1.5mm]$\mathbf{x}\ \longrightarrow\ \hat{y}\pm\sigma$\\[1.5mm]{\tiny composition or structure in,}\\[-0.5mm]{\tiny prediction and uncertainty out}};
\draw[arr] (hub.north west)--(64.5,56); \draw[arr] (hub.north east)--(107.5,56);
\draw[arr] (hub.south west)--(64.5,44); \draw[arr] (hub.south east)--(107.5,44);
\begin{scope}[shift={(4,86)}]\fill[teal!45] (0,2)--(6,2)--(4,-1.5)--(2,-1.5)--cycle;\draw[teal!60!black] (3,-1.5)--(3,-3);\end{scope}
\node[item] at (12,86) {High-throughput virtual screening\\\figsub{rank millions of candidates before DFT}};
\begin{scope}[shift={(3.5,71.5)}]\draw[teal!60!black,thick] (0,3)--(2.5,0)--(5,1)--(7,3.5);\fill[orange!80!black] (3.8,2.2) circle (0.7);\end{scope}
\node[item] at (12,73) {Stability and synthesizability pre-filter\\for generated or substituted candidates\\\citep{Merchant2023Gnome,Jang2020PUSynth,Antoniuk2023SynthNN}};
\begin{scope}[shift={(4,58)}]\foreach \y/\w in {1.5/4.5,3/5.5}{\draw[teal!60!black,thick] (0,\y)--(\w,\y);}\fill[orange!80!black] (0,-0.4) rectangle (6,0.4);\end{scope}
\node[item] at (12,60) {Ranking candidate structures in\\crystal structure prediction \citep{Podryabinkin2019ActiveCSP}};
\begin{scope}[shift={(110,84.8)}]\foreach \p in {(0,0),(1.2,2.0),(2.2,0.5)}{\fill[black!30] \p circle (0.45);}\draw[-{Stealth[length=1mm]},orange!70!black] (2.8,1.2)--(4.2,1.2);\draw[orange!70!black] (4.6,0) rectangle (7,2.4);\fill[orange!80!black] (5.8,1.2) circle (0.5);\end{scope}
\node[item] at (120,86) {Property-guided generation\\(conditioning, guidance) \citep{Zeni2025MatterGen}};
\begin{scope}[shift={(110,71.7)}]\draw[orange!70!black,thick] (0,0) rectangle (2.8,2.6);\node[font=\sffamily\tiny] at (1.4,1.3) {G};\draw[-{Stealth[length=1mm]},orange!70!black] (2.8,1.3)--(4.6,1.3);\node[star,star points=5,fill=orange!80!black,inner sep=0,minimum size=3mm] at (6.1,1.3) {};\end{scope}
\node[item] at (120,73) {Reward models for reinforcement-\\learning fine-tuning of generators \citep{Chen2025MatInvent}};
\begin{scope}[shift={(110,57.5)}]\draw[black!40] (0,0)--(0,5) (0,0)--(7,0);\draw[orange!70!black,thick] plot[smooth] coordinates {(0.5,4.5) (2,2.2) (4,1.1) (6.5,0.5)};\foreach \p in {(1,3.5),(2.6,1.8),(4.8,0.9)}{\fill[orange!80!black] \p circle (0.45);}\end{scope}
\node[item] at (120,60) {Inverse design by optimization,\\incl.\ multi-objective (Pareto) \citep{Tian2025TargetBO}};
\begin{scope}[shift={(7,32)}]\draw[blue!60!black,thick,-{Stealth[length=1.1mm]}] (2.4,0) arc (0:300:2.4);\fill[blue!60!black] (0,0) circle (0.7);\end{scope}
\node[item] at (12,32) {Active learning, Bayesian optimization\\\figsub{choose the next experiment or calculation} \citep{Lookman2019ActiveLearning}};
\begin{scope}[shift={(4.5,16)}]\draw[blue!60!black,thick] (2.5,0)--(2.5,6) (1.5,0)--(3.5,0) (1.5,6)--(3.5,6);\fill[blue!60!black] (2.5,3) circle (0.7);\end{scope}
\node[item] at (12,19) {Uncertainty triage: send uncertain cases\\to DFT; flag out-of-domain inputs \citep{Varivoda2023UQ,Schultz2025Applicability}};
\begin{scope}[shift={(5,3.5)}]\draw[blue!60!black,thick] (1,4.5)--(1,2.8)--(0,0)--(3,0)--(2,2.8)--(2,4.5);\fill[blue!30] (0.35,0.6)--(2.65,0.6)--(2.25,1.6)--(0.75,1.6)--cycle;\end{scope}
\node[item] at (12,6) {Autonomous laboratories\\\figsub{predictions choose synthesis targets} \citep{Szymanski2023ALab}};
\begin{scope}[shift={(110,29)}]\foreach \x in {0,1,2} \foreach \y in {0,1,2}{\draw[black!35] (\x*2,\y*2) rectangle ++(2,2);}\fill[violet!60] (2,2) rectangle (4,4) (4,0) rectangle (6,2);\end{scope}
\node[item] at (120,32) {Database completion: predict missing\\or costly properties of known materials \citep{Choudhary2020Jarvis}};
\node[draw=violet!60!black,rounded corners=1pt,inner sep=1pt,font=\sffamily\tiny] at (113.5,19) {$f(r,n)$};
\node[item] at (120,19) {Design rules and interpretability\\\figsub{symbolic descriptors, feature attribution} \citep{Bartel2019New,Pilania2021Explainable}};
\begin{scope}[shift={(110,3.5)}]\draw[black!40] (0,0)--(7,0);\draw[violet!60!black,thick] plot[smooth] coordinates {(0,0) (2,2.5) (3.5,3.2) (5,2.5) (7,0.3)};\draw[violet!60!black,thick] plot[smooth] coordinates {(0,4.5) (2,4) (3.5,4.2) (5,4.6) (7,4.2)};\end{scope}
\node[item] at (120,6) {Derived properties via universal\\potentials: phonons, elasticity, $\kappa$ \citep{Loew2025Phonons}};
\end{tikzpicture}}
\caption{Where machine-learning property models are used. A property model maps a composition or structure to a predicted property and, ideally, an uncertainty. It filters and ranks candidates in discovery, steers generative models in design, selects calculations and experiments through its uncertainty, and fills gaps and supplies design rules as a source of knowledge. Representative works are cited for each use.}
\label{fig:applications}
\end{figure}
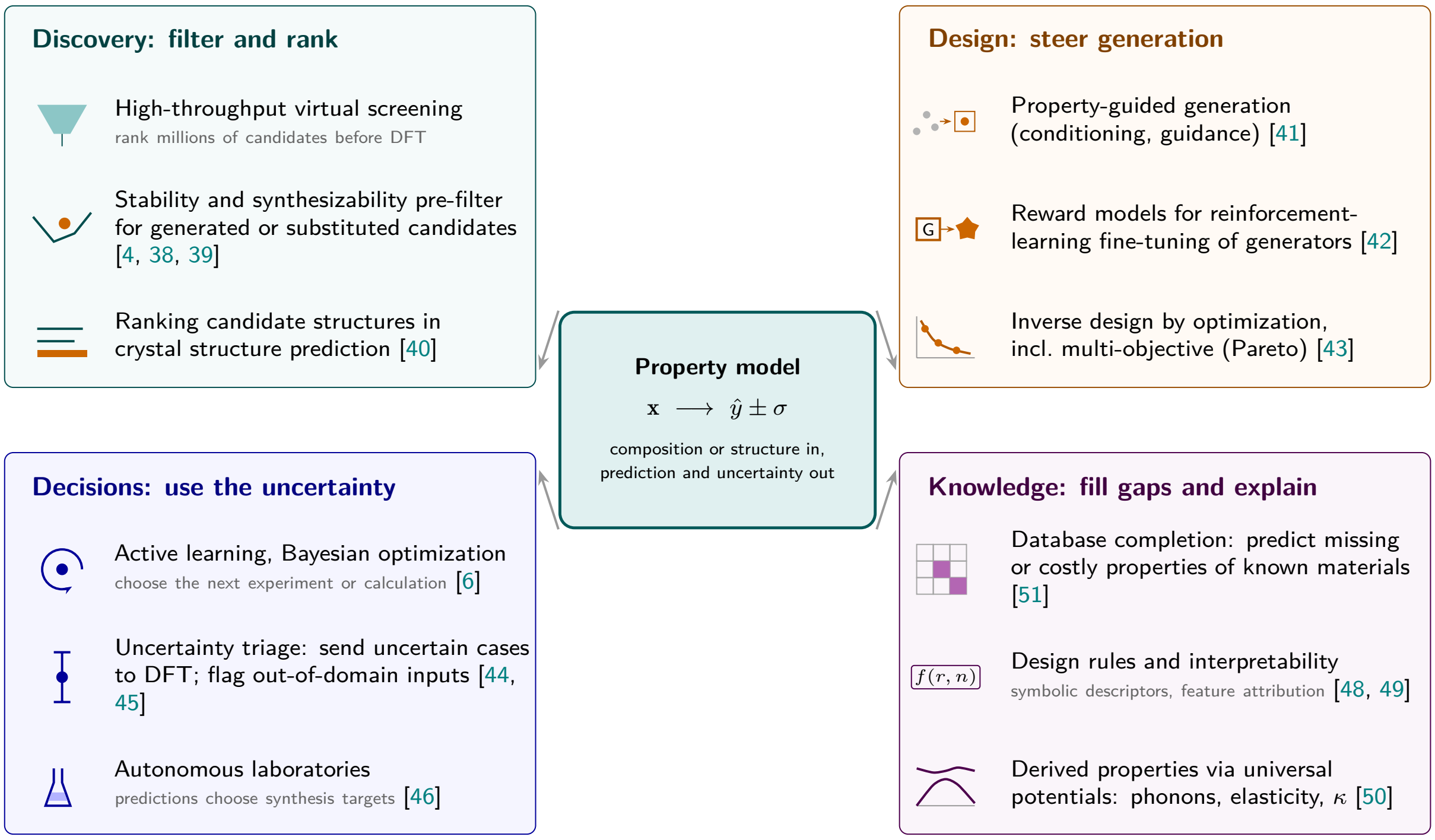

Property models are rarely an end in themselves; they are components of larger discovery workflows (Figure~\ref{fig:applications}). In discovery, they screen large candidate pools and pre-filter generated or substituted structures for stability \citep{Merchant2023Gnome} and synthesizability \citep{Jang2020PUSynth,Antoniuk2023SynthNN} before any DFT calculation, and they rank candidate structures inside crystal structure prediction \citep{Podryabinkin2019ActiveCSP}. In design, they steer generative models, either as conditioning or guidance signals \citep{Zeni2025MatterGen} or as reward models for reinforcement-learning fine-tuning \citep{Chen2025MatInvent}, and serve as objectives for inverse design and multi-objective optimization \citep{Tian2025TargetBO}. In decision-making, their uncertainty selects the next experiment or calculation in active learning and Bayesian optimization \citep{Lookman2019ActiveLearning}, decides which predictions need DFT verification \citep{Varivoda2023UQ,Schultz2025Applicability}, and chooses targets for autonomous laboratories \citep{Szymanski2023ALab}. They also fill gaps in databases, up to completing 140 properties for 14.6 million known crystals \citep{Song2026MateriaViva}, yield interpretable design rules \citep{Bartel2019New,Pilania2021Explainable}, and, as universal interatomic potentials, deliver derived properties such as phonons and elastic constants \citep{Loew2025Phonons}. Each role places different demands on a model: screening rewards ranking accuracy, generation rewards smooth and robust predictions that cannot be exploited by the generator, and decision loops require calibrated uncertainty, which is why this survey treats generalization and uncertainty alongside accuracy.

\begin{figure}[!tbp]
\centering
\resizebox{\linewidth}{!}{\begin{tikzpicture}[font=\sffamily\small,
box/.style={draw=teal!60!black,rounded corners=3pt,fill=teal!5,align=center,text width=42mm,minimum height=13mm,inner sep=2.5mm},
wide/.style={box,text width=145mm,fill=blue!4},
warn/.style={box,fill=orange!8,draw=orange!60!black},
arr/.style={-Stealth,thick,draw=teal!70!black}]
\node[wide] (data) {Data\\DFT databases (MP, OQMD, AFLOW, JARVIS, Alexandria, OMat24) / experimental sets / multi-fidelity labels};
\node[box,below=9mm of data.south,anchor=north] (b) {Structure descriptors\\SOAP / Coulomb / OFM / topology};
\node[box,left=4mm of b] (a) {Composition features\\Magpie / element embeddings};
\node[box,right=4mm of b] (c) {Learned representations\\graphs / self-supervised / text};
\node[box,below=4mm of a] (d) {Classical ML\\kernels / trees / SISSO};
\node[box,below=4mm of b] (e) {Invariant GNNs and transformers\\CGCNN / ALIGNN / ComFormer};
\node[box,below=4mm of c] (f) {Equivariant models and foundation potentials\\MACE / eSEN / UMA};
\node[draw=teal!30,rounded corners,fit=(a)(b)(c)(d)(e)(f),inner sep=2.5mm] (grp) {};
\node[wide,below=9mm of grp.south,anchor=north,fill=violet!5,draw=violet!60!black] (apps) {Major application areas\\magnetic / superconducting / thermal / thermoelectric\\electronic and optoelectronic / ionic transport / dielectric and piezoelectric};
\node[warn,below=9mm of apps.south,anchor=north] (ood2) {Small data\\transfer / multi-fidelity / active};
\node[warn,left=4mm of ood2] (ood1) {Generalization\\redundancy / OOD splits / UQ};
\node[warn,right=4mm of ood2] (ood3) {Non-scalar targets\\tensors / DOS / phonons};
\node[wide,below=9mm of ood2] (bench) {Evaluation\\Matbench / Matbench Discovery / JARVIS-Leaderboard / OOD and LLM benchmarks};
\draw[arr] (data.south)--(grp.north);
\draw[arr] (grp.south)--(apps.north);
\draw[arr] (apps.south)--(ood2.north);
\draw[arr] (ood2.south)--(bench.north);
\end{tikzpicture}}
\caption{Organization of this survey. Data feed hand-crafted or learned representations, which feed model families; the models are applied to major property areas with their own physics and data; generalization, small-data learning, and non-scalar targets cut across all model families; benchmarks and leaderboards close the loop.}
\label{fig:taxonomy}
\end{figure}
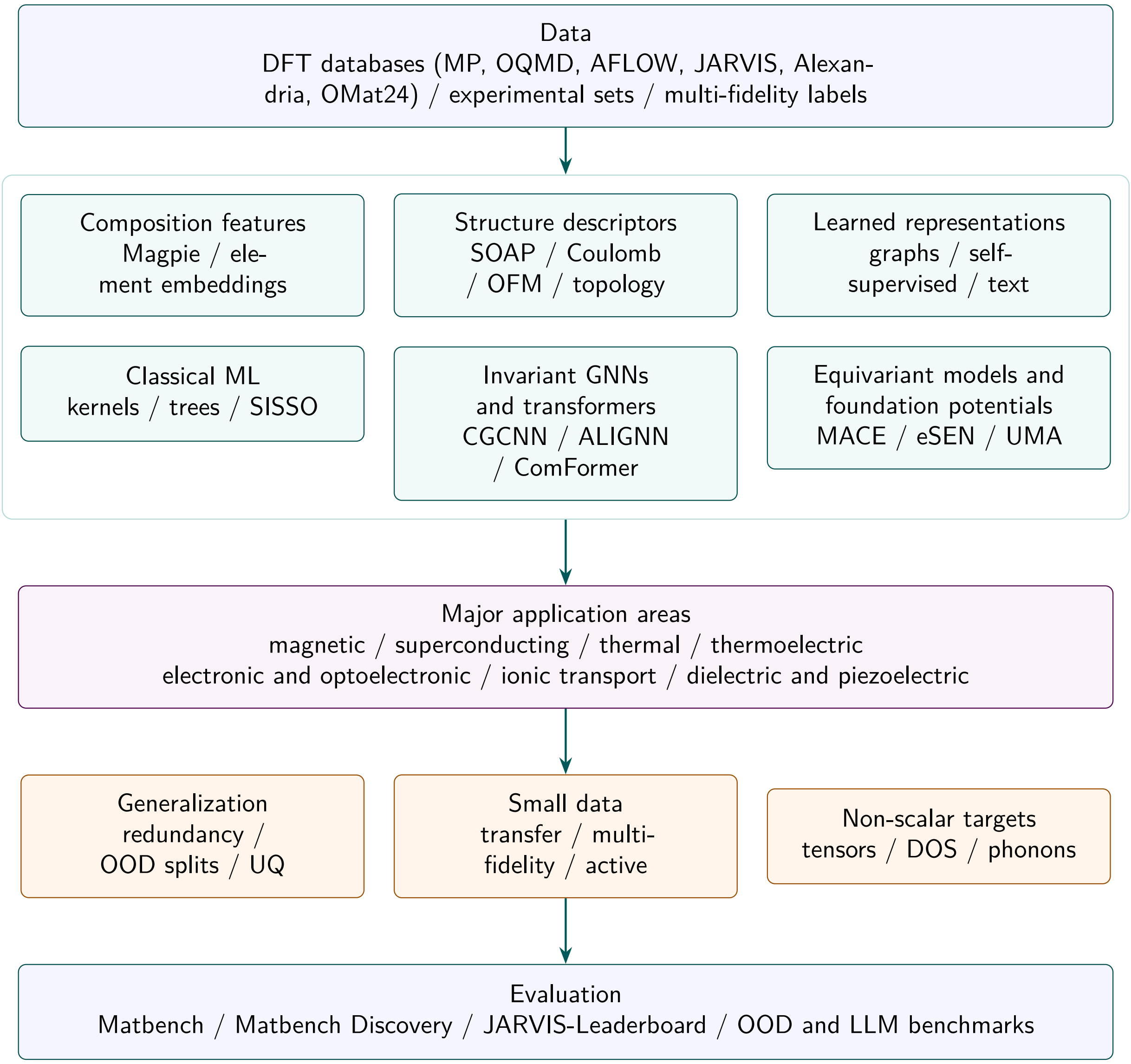

The literature was assembled in November 2026 from targeted searches for each section of this survey, including the property-specific application areas, and from citation chaining. Every retained record was checked against Crossref or the arXiv API for title, year, and identifier. The resulting catalogue of 600 records, including databases, methods, benchmarks, and reviews, is released with this survey as a curated list. The paper itself cites 400 of them, giving priority to distinct algorithms, datasets, and benchmarks. Figure~\ref{fig:taxonomy} shows the organization used in the remainder of the paper.

\subsection{Related reviews}\label{sec:related}
Machine learning for materials has been reviewed many times, and this survey builds on that work.

\paragraph{General reviews.} Broad reviews introduced machine learning to materials science and charted its early applications \citep{Ramprasad2017Informatics,Butler2018Nature,Schmidt2019Npj,Morgan2020Annrev,Choudhary2022Npj}. Four reviews are closest in scope. Chibani and Coudert \citep{Chibani2020MLReview} introduced the machine-learning workflow for property prediction to chemists and materials scientists new to the field, illustrating each stage with examples. Huang et al.\ \citep{Huang2023MLSynthesisReview} surveyed common algorithms and their applications to property prediction and synthesis guidance, organized by application area such as superconductivity, thermoelectrics, photovoltaics, catalysis, and high-entropy alloys. Alghadeer et al.\ \citep{Alghadeer2024Composition} reviewed prediction from chemical composition alone, with an emphasis on physics-guided machine learning. Sadeghian et al.\ \citep{Sadeghian2025CSPCPP} reviewed crystal structure prediction and crystal property prediction together, tracing the transition from classical optimization to machine learning and including crystal defects.

\paragraph{Method-focused reviews.} Other reviews treat one class of methods in depth: graph neural networks \citep{Reiser2022Gnn}, machine-learned interatomic potentials \citep{Friederich2021Mlp,Jacobs2025Mlipguide}, foundation models and agents \citep{Yuan2026Foundation,Van2026Survey}, explainable and interpretable machine learning \citep{Pilania2021Explainable,Zhong2022XAIReview}, physics- and knowledge-guided learning \citep{Karpatne2017Theory,Huang2021QML}, uncertainty quantification \citep{Dai2024UQReview}, small-data learning \citep{Xu2023SmallDataReview}, and the computational databases on which all of these depend \citep{Liu2026Dbroadmap}. Reviews of inverse design \citep{Babu2026InverseDesignReview} are closely related, because exploration-, optimization-, and generation-based design all rely on property predictors as screening filters, objective functions, conditioning signals, or rewards (Figure~\ref{fig:applications}); this survey covers the predictors themselves, and those reviews cover the design loops built around them.

\paragraph{Property- and material-specific reviews.} A third group covers one property or material class: thermodynamic stability \citep{Griesemer2023Stability}, thermal transport \citep{Qian2021MLThermalReview,Luo2023MiniReview}, thermoelectrics \citep{Wang2019TEMLReview,Fu2025TEDefectReview}, optoelectronic materials \citep{Shu2025Optoelectronic}, solid-state electrolytes \citep{Jain2026SSEReview}, superconductivity \citep{Boeri2022Roadmap,Bai2024HydrideMLReview}, magnetic and magnetocaloric materials \citep{Katsikas2021MagneticMLReview,Mo2025MCEReview}, ferroelectrics \citep{Bai2026FerroMLMD}, alloys and high-entropy materials \citep{Hart2021Mlalloys,Liu2023Heareview}, glasses \citep{Ravinder2021Glasschallenges}, polymers \citep{Chen2021Polymerinformatics}, and heterogeneous catalysis \citep{Esterhuizen2022Interpretablecatalysis}.

\paragraph{How this survey differs.} Compared with the general reviews, this survey is organized by representation, model family, and generalization rather than by algorithm or application, is written for practitioners, and covers the period in which graph networks, transformers, universal interatomic potentials, and self-supervised and multimodal foundation models replaced descriptor-based learners as the main predictors. Unlike the composition-focused review, it treats composition as one input type among several and concentrates on structure-aware and pretrained models; unlike the joint structure-and-property review, it leaves structure prediction out of scope and treats synthesis only where it is itself a predicted property (synthesizability), which allows property prediction to be covered in more depth. Compared with the method-focused reviews, it connects each method to the properties it is used for and to its out-of-distribution behavior; and compared with the property-specific reviews, it places superconducting, magnetic, thermal, ionic, dielectric, and other targets within a common framework of representations, models, uncertainty, and benchmarks, so that lessons transfer across properties.

\subsection{Problem formulation}\label{sec:problem}
A property predictor learns $f_\theta:\mathcal X\to\mathcal Y$ from a labeled set $\mathcal D=\{(x_i,y_i)\}_{i=1}^n$. The input $x$ may be a composition $\mathbf c=(c_1,\dots,c_K)$ of element fractions, or a periodic structure $X=(\mathbf A,\mathbf F,\mathbf L)$ of atomic species, fractional coordinates, and lattice vectors. Composition-only models are applicable before a structure is known, which is essential for screening novel chemistries, but cannot distinguish polymorphs \citep{Goodall2020Roost,Murdock2020Domainknowledge}. Structure-based models resolve polymorphs but require a relaxed structure, which for a hypothetical material is itself the output of an expensive calculation; this circularity motivates both Wyckoff-based coarse representations \citep{Goodall2022Rapid} and uMLIPs that relax and predict jointly \citep{Riebesell2025Matbenchdiscovery}.

The target $y$ is usually a scalar (formation energy, band gap, modulus, or a stability class), but increasingly a tensor (elastic, dielectric, piezoelectric), a function (electronic or phonon density of states), or an operator (the DFT Hamiltonian). A valid predictor must respect the symmetries of the input: invariance to atom permutation, lattice translation, choice of unit cell and, for scalars, rotation; equivariance under rotation for tensors and forces. How these symmetries are encoded---by the descriptor, by the network architecture, or only approximately by augmentation---is the thread that runs through Sections~\ref{sec:features}--\ref{sec:models}.
\section{Data sources}\label{sec:data}
\subsection{Computational databases}
Almost all structure-based property models are trained on high-throughput DFT databases. The Materials Project \citep{Jain2013Materialsproject}, the Open Quantum Materials Database (OQMD) \citep{Saal2013Oqmd,Kirklin2015Oqmd}, AFLOW \citep{Curtarolo2012Aflow}, and JARVIS-DFT \citep{Choudhary2020Jarvis} each provide relaxed structures with formation energies, band gaps, and subsets of mechanical, dielectric, and other properties. Repositories such as NOMAD \citep{Draxl2019Nomadlab} aggregate raw calculations from many groups. The second generation of databases was built in part by ML-accelerated search: Alexandria \citep{Schmidt2023Phasediagram,Schmidt2024Largedatasets} and GNoME \citep{Merchant2023Gnome} used property predictors to select candidates for DFT, which raises the question of whether models evaluated on these data are being tested on distributions their predecessors helped shape. At the largest scale, MateriaViva matches structures across 55 databases into 14.6 million distinct crystals with more than a billion property values, and uses an equivariant graph transformer to train 140 property models that complete the missing values for every structure; the completed database reveals tens of thousands of overlooked high-performance candidates among known materials and shows that 55--100\% of reportedly new inverse-designed structures already exist \citep{Song2026MateriaViva}.

Property-specific datasets remain small. Elastic tensors \citep{deJong2015Elastic}, piezoelectric tensors \citep{deJong2015Piezo}, density-functional-perturbation dielectric and infrared data \citep{Choudhary2020Dfpt}, and hybrid-functional band gaps \citep{Kim2020Hybridgap} each cover thousands rather than hundreds of thousands of compounds. The two-dimensional database C2DB \citep{Haastrup2018C2db} is a widely used non-bulk set.

For interatomic potentials and pretraining, relaxation trajectories rather than relaxed endpoints are the unit of data. MPtrj \citep{Deng2023Mptrj}, released with CHGNet, and OMat24 \citep{BarrosoLuque2024Omat24}, which samples far-from-equilibrium structures, are the principal open sets; MatPES \citep{Kaplan2025Matpes} targets consistent potential-energy-surface sampling across functionals, and LeMat-Bulk \citep{Siron2025Lematbulk} harmonizes Materials Project, OQMD, and Alexandria entries into a single compatible set. The catalysis dataset OC20 \citep{Chanussot2021Oc20} is not a bulk-property set but supplied many of the architectures and training practices later used for crystals.

\subsection{Property datasets at a glance}
Table~\ref{tab:property-datasets} lists, for each commonly predicted property, the datasets that provide it, with sample counts and links. Three kinds of collection appear. Curated benchmark tasks (Matbench \citep{Dunn2020Matbench} and the wider matminer catalogue \citep{Ward2018Matminer}) fix a cleaned subset of a property. Single-source databases, of which JARVIS-DFT is the broadest in property coverage, provide many properties computed with one consistent protocol: its 2022.12.12 release contains 75,993 bulk entries, all with OptB88vdW formation energies and band gaps, 19,805 TBmBJ band gaps, 23,824 Voigt bulk and shear moduli, 23,218 BoltzTraP thermoelectric records, 11,377 spin--orbit spillage values for topology screening, 4,799 DFPT piezoelectric records, and 1,058 BCS-inspired superconducting $T_c$ estimates \citep{Choudhary2020Jarvis}. Aggregations merge many sources: the MateriaViva-Open dataset on Hugging Face combines 55 databases into about 10.9 million deduplicated structures carrying 148 properties, keeping values from different methods side by side rather than harmonizing them, while LeMat-Bulk harmonizes three DFT databases into compatible energies \citep{Siron2025Lematbulk}. The table makes two points that matter for the rest of this survey: the number of labels falls by two to four orders of magnitude from energies to response and transport properties, and the same nominal property often exists at several fidelities, so ``the'' dataset for a property must always be qualified by its source and method.

\begin{scriptsize}
\setlength{\tabcolsep}{3pt}
\begin{longtable}{P{31mm}P{13mm}P{40mm}P{24mm}rP{24mm}}
\caption{Datasets for commonly predicted properties. Counts prefixed by $\sim$ are approximate; others were read from the official page or counted from the released file (JARVIS 2022.12.12 releases). MateriaViva counts are structures carrying the property.}\label{tab:property-datasets}\\
\toprule Property & Unit & Dataset & Collection & Samples & Fidelity\\ \midrule\endfirsthead
\toprule Property & Unit & Dataset & Collection & Samples & Fidelity\\ \midrule\endhead
\bottomrule\endfoot
\multicolumn{6}{l}{\textbf{Energetics and stability}}\\
Decomposition energy / stability & eV/\allowbreak{}atom & \href{https://github.com/google-deepmind/materials_discovery}{GNoME stable materials} & GNoME & $\sim$381,000 & DFT-PBE\\
Energy above hull & eV/\allowbreak{}atom & \href{https://huggingface.co/datasets/AI4QC/MateriaViva-Open}{MateriaViva-Open} & MateriaViva (HF, AI4QC) & 7,259,115 & mixed (per-method)\\
Energy above hull & eV/\allowbreak{}atom & \href{https://ndownloader.figshare.com/files/38521619}{JARVIS dft\_\allowbreak{}3d (2022.12.12)} & JARVIS-DFT & 75,993 & DFT-OptB88vdW\\
Energy of nitride polymorphs & eV/\allowbreak{}atom & \href{https://hackingmaterials.lbl.gov/matminer/dataset_summary.html}{tholander\_\allowbreak{}nitrides} & matminer datasets & 12,815 & DFT\\
Energy, forces (aggregated MLIP data) & various & \href{https://huggingface.co/colabfit}{ColabFit (HF org)} & ColabFit & 369 datasets & various DFT\\
Energy, forces, stress & eV; eV/\allowbreak{}A; GPa & \href{https://huggingface.co/datasets/facebook/OMAT24}{OMat24} & OMat24 & $\sim$110,000,000 & DFT-PBE/\allowbreak{}PBE+U\\
Energy, forces, stress & eV; eV/\allowbreak{}A; GPa & \href{https://matpes.ai}{MatPES} & MatPES & $\sim$400,000 & DFT-PBE and r2SCAN\\
Energy, forces, stress, magmom & eV; eV/\allowbreak{}A; GPa & \href{https://figshare.com/articles/dataset/23713842}{MPtrj} & MPtrj & $\sim$1,580,395 & DFT-PBE/\allowbreak{}PBE+U\\
Energy, formation energy & eV/\allowbreak{}atom & \href{https://huggingface.co/datasets/LeMaterial/LeMat-Bulk}{LeMat-Bulk} & LeMaterial (HF) & $\sim$6,700,000 & DFT-PBE/\allowbreak{}PBESol/\allowbreak{}SCAN\\
Exfoliation energy & meV/\allowbreak{}atom & \href{https://huggingface.co/datasets/AI4QC/MateriaViva-Open}{MateriaViva-Open} & MateriaViva (HF, AI4QC) & 5,824 & mixed (per-method)\\
Exfoliation energy & meV/\allowbreak{}atom & \href{https://ndownloader.figshare.com/files/38521619}{JARVIS dft\_\allowbreak{}3d (2022.12.12)} & JARVIS-DFT & 813 & DFT-OptB88vdW\\
Exfoliation energy & meV/\allowbreak{}atom & \href{https://ndownloader.figshare.com/files/38521268}{JARVIS dft\_\allowbreak{}2d (2022.12.12)} & JARVIS-DFT & 748 & DFT-OptB88vdW\\
Exfoliation energy & meV/\allowbreak{}atom & \href{https://matbench.materialsproject.org/}{matbench\_\allowbreak{}jdft2d} & Matbench v0.1 & 636 & DFT-OptB88vdW\\
Formation energy & eV/\allowbreak{}atom & \href{https://huggingface.co/datasets/AI4QC/MateriaViva-Open}{MateriaViva-Open} & MateriaViva (HF, AI4QC) & 8,777,728 & mixed (per-method)\\
Formation energy & eV/\allowbreak{}atom & \href{https://matbench.materialsproject.org/}{matbench\_\allowbreak{}mp\_\allowbreak{}e\_\allowbreak{}form} & Matbench v0.1 & 132,752 & DFT-PBE\\
Formation energy & eV/\allowbreak{}atom & \href{https://ndownloader.figshare.com/files/38521619}{JARVIS dft\_\allowbreak{}3d (2022.12.12)} & JARVIS-DFT & 75,993 & DFT-OptB88vdW\\
Formation energy & eV/\allowbreak{}atom & \href{https://hackingmaterials.lbl.gov/matminer/dataset_summary.html}{flla} & matminer datasets & 3,938 & DFT-PBE\\
Formation energy & eV/\allowbreak{}atom & \href{https://ndownloader.figshare.com/files/38521268}{JARVIS dft\_\allowbreak{}2d (2022.12.12)} & JARVIS-DFT & 1,103 & DFT-OptB88vdW\\
Formation energy \& vacancy formation energy (perovskite oxides) & eV/\allowbreak{}atom & \href{https://hackingmaterials.lbl.gov/matminer/dataset_summary.html}{wolverton\_\allowbreak{}oxides} & matminer datasets & 4,914 & DFT-PBE\\
Formation energy (perovskites) & eV/\allowbreak{}unit cell & \href{https://matbench.materialsproject.org/}{matbench\_\allowbreak{}perovskites /\allowbreak{} castelli\_\allowbreak{}perovskites} & Matbench v0.1 / matminer & 18,928 & DFT-RPBE\\
Formation energy / energy above hull & eV/\allowbreak{}atom & \href{https://next-gen.materialsproject.org/}{Materials Project} & Materials Project & $\sim$170,000 & DFT-PBE/\allowbreak{}PBE+U (r2SCAN mixing)\\
Formation energy / stability & eV/\allowbreak{}atom & \href{https://oqmd.org}{OQMD} & OQMD & $\sim$1,300,000 & DFT-PBE\\
Formation energy, band gap & eV/\allowbreak{}atom; eV & \href{https://aflowlib.org}{AFLOW} & AFLOW & $\sim$3,500,000 & DFT-PBE\\
Formation energy, ehull, band gap, magnetization & eV/\allowbreak{}atom & \href{https://alexandria.icams.rub.de}{Alexandria PBE 3D} & Alexandria & $\sim$4,500,000 & DFT-PBE\\
Formation enthalpy (experimental) & eV/\allowbreak{}atom & \href{https://hackingmaterials.lbl.gov/matminer/dataset_summary.html}{expt\_\allowbreak{}formation\_\allowbreak{}enthalpy\_\allowbreak{}kingsbury} & matminer datasets & 2,135 & experiment\\
Formation enthalpy (experimental) & eV/\allowbreak{}atom & \href{https://hackingmaterials.lbl.gov/matminer/dataset_summary.html}{expt\_\allowbreak{}formation\_\allowbreak{}enthalpy} & matminer datasets & 1,276 & experiment\\
Stability (ehull) & eV/\allowbreak{}atom & \href{https://matbench-discovery.materialsproject.org}{WBM (Matbench Discovery test)} & Matbench Discovery & $\sim$256,963 & DFT-PBE\\
\multicolumn{6}{l}{\textbf{Electronic}}\\
Band gap & eV & \href{https://huggingface.co/datasets/AI4QC/MateriaViva-Open}{MateriaViva-Open} & MateriaViva (HF, AI4QC) & 7,824,894 & mixed (per-method)\\
Band gap & eV & \href{https://next-gen.materialsproject.org/}{Materials Project} & Materials Project & $\sim$170,000 & DFT-PBE\\
Band gap & eV & \href{https://matbench.materialsproject.org/}{matbench\_\allowbreak{}mp\_\allowbreak{}gap} & Matbench v0.1 & 106,113 & DFT-PBE\\
Band gap (double perovskites) & eV & \href{https://hackingmaterials.lbl.gov/matminer/dataset_summary.html}{double\_\allowbreak{}perovskites\_\allowbreak{}gap} & matminer datasets & 1,306 & DFT-GLLBSC\\
Band gap (experimental) & eV & \href{https://hackingmaterials.lbl.gov/matminer/dataset_summary.html}{expt\_\allowbreak{}gap} & matminer datasets & 6,354 & experiment\\
Band gap (experimental) & eV & \href{https://matbench.materialsproject.org/}{matbench\_\allowbreak{}expt\_\allowbreak{}gap /\allowbreak{} expt\_\allowbreak{}gap\_\allowbreak{}kingsbury} & Matbench v0.1 / matminer & 4,604 & experiment\\
Band gap (HSE06) & eV & \href{https://ndownloader.figshare.com/files/38521619}{JARVIS dft\_\allowbreak{}3d (2022.12.12)} & JARVIS-DFT & 56 & DFT-HSE06\\
Band gap (OptB88vdW) & eV & \href{https://ndownloader.figshare.com/files/38521619}{JARVIS dft\_\allowbreak{}3d (2022.12.12)} & JARVIS-DFT & 75,993 & DFT-OptB88vdW\\
Band gap (OptB88vdW) & eV & \href{https://ndownloader.figshare.com/files/38521268}{JARVIS dft\_\allowbreak{}2d (2022.12.12)} & JARVIS-DFT & 1,103 & DFT-OptB88vdW\\
Band gap (PBE, HSE) of MOFs & eV & \href{https://github.com/Andrew-S-Rosen/QMOF}{QMOF} & QMOF & $\sim$20,000 & DFT-PBE/\allowbreak{}HSE\\
Band gap (TBmBJ) & eV & \href{https://ndownloader.figshare.com/files/38521619}{JARVIS dft\_\allowbreak{}3d (2022.12.12)} & JARVIS-DFT & 19,805 & DFT-TBmBJ\\
Band gap (TBmBJ) & eV & \href{https://ndownloader.figshare.com/files/38521268}{JARVIS dft\_\allowbreak{}2d (2022.12.12)} & JARVIS-DFT & 246 & DFT-TBmBJ\\
Band gap, magnetic, stiffness, etc. (2D) & various & \href{https://c2db.fysik.dtu.dk}{C2DB} & C2DB & $\sim$16,000 & DFT-PBE/\allowbreak{}HSE/\allowbreak{}G0W0\\
Bulk/shear modulus, Debye temp, thermal conductivity (AEL-AGL) & GPa; K; W/\allowbreak{}m/\allowbreak{}K & \href{https://aflowlib.org}{AFLOW AEL-AGL} & AFLOW & $\sim$5,000 & DFT-PBE (AEL-AGL quasi-harmonic)\\
Effective mass (electron) & m\_e & \href{https://huggingface.co/datasets/AI4QC/MateriaViva-Open}{MateriaViva-Open} & MateriaViva (HF, AI4QC) & 5,209 & mixed (per-method)\\
Electric field gradient (max) & V/\allowbreak{}m\^{}2 & \href{https://ndownloader.figshare.com/files/38521619}{JARVIS dft\_\allowbreak{}3d (2022.12.12)} & JARVIS-DFT & 11,871 & DFT\\
Electron effective mass & m\_e & \href{https://ndownloader.figshare.com/files/38521619}{JARVIS dft\_\allowbreak{}3d (2022.12.12)} & JARVIS-DFT & 17,645 & DFT-BoltzTraP\\
Electronic transport (Seebeck, conductivity) & various & \href{https://hackingmaterials.lbl.gov/matminer/dataset_summary.html}{ricci\_\allowbreak{}boltztrap\_\allowbreak{}mp\_\allowbreak{}tabular} & matminer datasets & 47,737 & DFT-PBE\\
Hole effective mass & m\_e & \href{https://ndownloader.figshare.com/files/38521619}{JARVIS dft\_\allowbreak{}3d (2022.12.12)} & JARVIS-DFT & 17,645 & DFT-BoltzTraP\\
Lattice thermal conductivity & W/\allowbreak{}m/\allowbreak{}K & \href{https://doi.org/10.1038/s41524-026-02033-w}{Phonix} & Phonix & $\sim$6,500 & DFT (anharmonic phonons)\\
Metallicity (classification) & bool & \href{https://matbench.materialsproject.org/}{matbench\_\allowbreak{}mp\_\allowbreak{}is\_\allowbreak{}metal} & Matbench v0.1 & 106,113 & DFT-PBE\\
Metallicity (classification) & bool & \href{https://matbench.materialsproject.org/}{matbench\_\allowbreak{}expt\_\allowbreak{}is\_\allowbreak{}metal} & Matbench v0.1 & 4,921 & experiment\\
Phonon band structure/DOS (DFPT) & cm\^{}-1 & \href{https://doi.org/10.6084/m9.figshare.c.3938023}{Petretto phonon DB} & Materials Project & $\sim$1,521 & DFT-PBEsol (DFPT)\\
Phonon DOS peak frequency (last PhDOS peak) & cm\^{}-1 & \href{https://matbench.materialsproject.org/}{matbench\_\allowbreak{}phonons} & Matbench v0.1 & 1,265 & DFT-PBEsol (DFPT)\\
Seebeck / power factor / effective mass & various & \href{https://hackingmaterials.lbl.gov/matminer/dataset_summary.html}{boltztrap\_\allowbreak{}mp} & matminer datasets & 8,924 & DFT-PBE\\
Spin-orbit spillage & unitless & \href{https://huggingface.co/datasets/AI4QC/MateriaViva-Open}{MateriaViva-Open} & MateriaViva (HF, AI4QC) & 16,003 & mixed (per-method)\\
Spin-orbit spillage (topology) & - & \href{https://ndownloader.figshare.com/files/38521619}{JARVIS dft\_\allowbreak{}3d (2022.12.12)} & JARVIS-DFT & 11,377 & DFT-SOC\\
Spin-orbit spillage (topology) & - & \href{https://ndownloader.figshare.com/files/38521268}{JARVIS dft\_\allowbreak{}2d (2022.12.12)} & JARVIS-DFT & 603 & DFT-SOC\\
Thermal conductivity & W/\allowbreak{}m/\allowbreak{}K & \href{https://huggingface.co/datasets/AI4QC/MateriaViva-Open}{MateriaViva-Open} & MateriaViva (HF, AI4QC) & 7,710 & mixed (per-method)\\
Thermal conductivity (experimental) & W/\allowbreak{}m/\allowbreak{}K & \href{https://hackingmaterials.lbl.gov/matminer/dataset_summary.html}{citrine\_\allowbreak{}thermal\_\allowbreak{}conductivity} & matminer datasets & 872 & experiment\\
Thermoelectric properties (Seebeck, ZT, conductivity) & various & \href{https://hackingmaterials.lbl.gov/matminer/dataset_summary.html}{ucsb\_\allowbreak{}thermoelectrics} & matminer datasets & 1,093 & experiment\\
\multicolumn{6}{l}{\textbf{Mechanical}}\\
Bulk \& shear modulus (superhard) & GPa & \href{https://hackingmaterials.lbl.gov/matminer/dataset_summary.html}{brgoch\_\allowbreak{}superhard\_\allowbreak{}training} & matminer datasets & 2,574 & DFT-PBE\\
Bulk modulus (log10 K\_VRH) & log10(GPa) & \href{https://matbench.materialsproject.org/}{matbench\_\allowbreak{}log\_\allowbreak{}kvrh} & Matbench v0.1 & 10,987 & DFT-PBE\\
Bulk modulus (Voigt) & GPa & \href{https://ndownloader.figshare.com/files/38521619}{JARVIS dft\_\allowbreak{}3d (2022.12.12)} & JARVIS-DFT & 23,824 & DFT-OptB88vdW\\
Bulk modulus K\_VRH & GPa & \href{https://huggingface.co/datasets/AI4QC/MateriaViva-Open}{MateriaViva-Open} & MateriaViva (HF, AI4QC) & 184,040 & mixed (per-method)\\
Elastic moduli / elastic tensor & GPa & \href{https://hackingmaterials.lbl.gov/matminer/dataset_summary.html}{elastic\_\allowbreak{}tensor\_\allowbreak{}2015} & matminer datasets & 1,181 & DFT-PBE\\
Elastic properties (MAX phases) & GPa & \href{https://hackingmaterials.lbl.gov/matminer/dataset_summary.html}{m2ax} & matminer datasets & 223 & DFT\\
Elastic tensor & GPa & \href{https://ndownloader.figshare.com/files/38521619}{JARVIS dft\_\allowbreak{}3d (2022.12.12)} & JARVIS-DFT & 25,513 & DFT-OptB88vdW\\
Elastic tensor & GPa & \href{https://next-gen.materialsproject.org/}{Materials Project} & Materials Project & $\sim$12,000 & DFT-PBE\\
Piezoelectric modulus & C/\allowbreak{}m\^{}2 & \href{https://huggingface.co/datasets/AI4QC/MateriaViva-Open}{MateriaViva-Open} & MateriaViva (HF, AI4QC) & 8,663 & mixed (per-method)\\
Poisson ratio & - & \href{https://ndownloader.figshare.com/files/38521619}{JARVIS dft\_\allowbreak{}3d (2022.12.12)} & JARVIS-DFT & 23,597 & DFT-OptB88vdW\\
Shear modulus (log10 G\_VRH) & log10(GPa) & \href{https://matbench.materialsproject.org/}{matbench\_\allowbreak{}log\_\allowbreak{}gvrh} & Matbench v0.1 & 10,987 & DFT-PBE\\
Shear modulus (Voigt) & GPa & \href{https://ndownloader.figshare.com/files/38521619}{JARVIS dft\_\allowbreak{}3d (2022.12.12)} & JARVIS-DFT & 23,824 & DFT-OptB88vdW\\
Shear modulus G\_VRH & GPa & \href{https://huggingface.co/datasets/AI4QC/MateriaViva-Open}{MateriaViva-Open} & MateriaViva (HF, AI4QC) & 181,088 & mixed (per-method)\\
Yield strength (steels) & MPa & \href{https://matbench.materialsproject.org/}{matbench\_\allowbreak{}steels /\allowbreak{} steel\_\allowbreak{}strength} & Matbench v0.1 / matminer & 312 & experiment\\
\multicolumn{6}{l}{\textbf{Dielectric, optical and piezoelectric}}\\
Dielectric constant (DFPT, max) & - & \href{https://ndownloader.figshare.com/files/38521619}{JARVIS dft\_\allowbreak{}3d (2022.12.12)} & JARVIS-DFT & 4,706 & DFPT\\
Dielectric constant (total) & unitless & \href{https://huggingface.co/datasets/AI4QC/MateriaViva-Open}{MateriaViva-Open} & MateriaViva (HF, AI4QC) & 148,795 & mixed (per-method)\\
Dielectric function (OptB88vdW, x) & - & \href{https://ndownloader.figshare.com/files/38521619}{JARVIS dft\_\allowbreak{}3d (2022.12.12)} & JARVIS-DFT & 52,168 & DFT-OptB88vdW\\
Dielectric function (OptB88vdW, x) & - & \href{https://ndownloader.figshare.com/files/38521268}{JARVIS dft\_\allowbreak{}2d (2022.12.12)} & JARVIS-DFT & 887 & DFT-OptB88vdW\\
Dielectric function (TBmBJ, x) & - & \href{https://ndownloader.figshare.com/files/38521619}{JARVIS dft\_\allowbreak{}3d (2022.12.12)} & JARVIS-DFT & 18,293 & DFT-TBmBJ\\
Dielectric tensor & unitless & \href{https://next-gen.materialsproject.org/}{Materials Project} & Materials Project & $\sim$7,000 & DFT-PBE (DFPT)\\
Dielectric tensor / refractive index & unitless & \href{https://hackingmaterials.lbl.gov/matminer/dataset_summary.html}{dielectric\_\allowbreak{}constant} & matminer datasets & 1,056 & DFT-PBE (DFPT)\\
Max IR mode & cm\^{}-1 & \href{https://ndownloader.figshare.com/files/38521619}{JARVIS dft\_\allowbreak{}3d (2022.12.12)} & JARVIS-DFT & 4,805 & DFPT\\
Phonon \& dielectric properties & various & \href{https://hackingmaterials.lbl.gov/matminer/dataset_summary.html}{phonon\_\allowbreak{}dielectric\_\allowbreak{}mp} & matminer datasets & 1,296 & DFT-PBEsol (DFPT)\\
Piezoelectric coefficient d\_ij (max) & pC/\allowbreak{}N & \href{https://ndownloader.figshare.com/files/38521619}{JARVIS dft\_\allowbreak{}3d (2022.12.12)} & JARVIS-DFT & 3,347 & DFPT\\
Piezoelectric coefficient e\_ij (max) & C/\allowbreak{}m\^{}2 & \href{https://ndownloader.figshare.com/files/38521619}{JARVIS dft\_\allowbreak{}3d (2022.12.12)} & JARVIS-DFT & 4,799 & DFPT\\
Piezoelectric tensor & C/\allowbreak{}m\^{}2 & \href{https://next-gen.materialsproject.org/}{Materials Project} & Materials Project & $\sim$3,000 & DFT-PBE (DFPT)\\
Piezoelectric tensor & C/\allowbreak{}m\^{}2 & \href{https://hackingmaterials.lbl.gov/matminer/dataset_summary.html}{piezoelectric\_\allowbreak{}tensor} & matminer datasets & 941 & DFT-PBE (DFPT)\\
Refractive index & unitless & \href{https://huggingface.co/datasets/AI4QC/MateriaViva-Open}{MateriaViva-Open} & MateriaViva (HF, AI4QC) & 13,287 & mixed (per-method)\\
Refractive index & unitless & \href{https://matbench.materialsproject.org/}{matbench\_\allowbreak{}dielectric} & Matbench v0.1 & 4,764 & DFT-PBE (DFPT)\\
SLME & \% & \href{https://huggingface.co/datasets/AI4QC/MateriaViva-Open}{MateriaViva-Open} & MateriaViva (HF, AI4QC) & 12,430 & mixed (per-method)\\
SLME (solar efficiency) & \% & \href{https://ndownloader.figshare.com/files/38521619}{JARVIS dft\_\allowbreak{}3d (2022.12.12)} & JARVIS-DFT & 9,770 & DFT-TBmBJ\\
\multicolumn{6}{l}{\textbf{Thermal and vibrational}}\\
Debye temperature & K & \href{https://huggingface.co/datasets/AI4QC/MateriaViva-Open}{MateriaViva-Open} & MateriaViva (HF, AI4QC) & 18,914 & mixed (per-method)\\
Phonon max frequency & THz & \href{https://huggingface.co/datasets/AI4QC/MateriaViva-Open}{MateriaViva-Open} & MateriaViva (HF, AI4QC) & 39,491 & mixed (per-method)\\
Phonon properties (harmonic) & THz & \href{http://phonondb.mtl.kyoto-u.ac.jp}{Togo phonondb (MDR)} & phonondb & $\sim$10,000 & DFT-PBEsol\\
\multicolumn{6}{l}{\textbf{Thermoelectric and transport}}\\
Power factor (n) & uW/\allowbreak{}(mK\^{}2) & \href{https://ndownloader.figshare.com/files/38521619}{JARVIS dft\_\allowbreak{}3d (2022.12.12)} & JARVIS-DFT & 23,218 & DFT-BoltzTraP\\
Seebeck coefficient & muV/\allowbreak{}K & \href{https://huggingface.co/datasets/AI4QC/MateriaViva-Open}{MateriaViva-Open} & MateriaViva (HF, AI4QC) & 31,097 & mixed (per-method)\\
Seebeck coefficient (n) & uV/\allowbreak{}K & \href{https://ndownloader.figshare.com/files/38521619}{JARVIS dft\_\allowbreak{}3d (2022.12.12)} & JARVIS-DFT & 23,218 & DFT-BoltzTraP\\
Seebeck coefficient (n) & uV/\allowbreak{}K & \href{https://ndownloader.figshare.com/files/38521268}{JARVIS dft\_\allowbreak{}2d (2022.12.12)} & JARVIS-DFT & 806 & DFT-BoltzTraP\\
Thermoelectric properties (experimental) & various & \href{https://www.starrydata2.org}{Starrydata /\allowbreak{} Citrine TE} & Starrydata & 55,422 & experiment\\
\multicolumn{6}{l}{\textbf{Magnetic and superconducting}}\\
Magnetic moment & mu\_B & \href{https://ndownloader.figshare.com/files/38521619}{JARVIS dft\_\allowbreak{}3d (2022.12.12)} & JARVIS-DFT & 71,320 & DFT-OptB88vdW\\
Magnetic moment / Heusler properties & muB & \href{https://hackingmaterials.lbl.gov/matminer/dataset_summary.html}{heusler\_\allowbreak{}magnetic} & matminer datasets & 1,153 & DFT\\
Magnetic ordering / moment & muB & \href{https://next-gen.materialsproject.org/}{Materials Project} & Materials Project & $\sim$170,000 & DFT-PBE\\
Superconducting Tc & K & \href{https://mdr.nims.go.jp/collections/4c428a0d-a5d0-41e5-bc1c-6b9a5a3e8bb3}{SuperCon (NIMS)} & SuperCon & $\sim$33,000 & experiment\\
Superconducting Tc & K & \href{https://hackingmaterials.lbl.gov/matminer/dataset_summary.html}{superconductivity2018} & matminer datasets & 16,414 & experiment\\
Superconducting Tc (BCS-inspired) & K & \href{https://ndownloader.figshare.com/files/38521619}{JARVIS dft\_\allowbreak{}3d (2022.12.12)} & JARVIS-DFT & 1,058 & DFPT/\allowbreak{}Eliashberg\\
Superconductor class & category & \href{https://huggingface.co/datasets/AI4QC/MateriaViva-Open}{MateriaViva-Open} & MateriaViva (HF, AI4QC) & 1,918 & mixed (per-method)\\
Total magnetization & muB & \href{https://huggingface.co/datasets/AI4QC/MateriaViva-Open}{MateriaViva-Open} & MateriaViva (HF, AI4QC) & 6,048,431 & mixed (per-method)\\
\multicolumn{6}{l}{\textbf{Structural and other}}\\
CO2 uptake (MOFs) & mol/\allowbreak{}kg & \href{https://huggingface.co/datasets/AI4QC/MateriaViva-Open}{MateriaViva-Open} & MateriaViva (HF, AI4QC) & 415,108 & mixed (per-method)\\
Contributed property sets & various & \href{https://contribs.materialsproject.org}{MPContribs} & Materials Project & 72 projects & various\\
Glass-forming ability & bool & \href{https://hackingmaterials.lbl.gov/matminer/dataset_summary.html}{glass\_\allowbreak{}ternary\_\allowbreak{}landolt} & matminer datasets & 7,191 & experiment\\
Glass-forming ability & bool & \href{https://hackingmaterials.lbl.gov/matminer/dataset_summary.html}{glass\_\allowbreak{}binary} & matminer datasets & 5,959 & experiment\\
Glass-forming ability (classification) & bool & \href{https://matbench.materialsproject.org/}{matbench\_\allowbreak{}glass} & Matbench v0.1 & 5,680 & experiment\\
Glass-forming ability (HiTp sputtering) & bool & \href{https://hackingmaterials.lbl.gov/matminer/dataset_summary.html}{glass\_\allowbreak{}ternary\_\allowbreak{}hipt} & matminer datasets & 5,170 & experiment\\
Mixed DFT outputs & various & \href{https://nomad-lab.eu}{NOMAD} & NOMAD & $\sim$19M entries & various DFT\\
Multiple (11 properties) & various & \href{https://github.com/vertaix/LLM4Mat-Bench}{LLM4Mat-Bench} & LLM4Mat-Bench & $\sim$1,900,000 & various\\
Pore geometry (MOFs) & A; m\^{}2/\allowbreak{}g & \href{https://zenodo.org/records/3677685}{CoRE MOF 2019} & CoRE MOF & $\sim$14,000 & geometric\\
\end{longtable}
\end{scriptsize}

\subsection{Experimental data}
Experimental property data are fragmented, noisy, and small. Curated experimental band gaps \citep{Zhuo2018Bandgap} and the Pauling File/MPDS \citep{Blokhin2020Paulingfile} are the most frequently used inorganic sources. SuperCon3D pairs experimental superconducting transition temperatures with ordered and disordered crystal structures, enabling structure-based models of an experimental property that include partial site occupancy \citep{Chen2024Superconductivity}. Because experimental sets rarely include a refined structure for every entry, most experimental-data models are composition based, and transfer from abundant DFT labels to scarce experimental labels is the standard strategy (Section~\ref{sec:smalldata}).

\subsection{Label fidelity and consistency}
The same nominal property differs across databases because of exchange--correlation functional, Hubbard-$U$ corrections, pseudopotentials, and convergence settings. PBE band gaps are systematically underestimated relative to hybrid functionals and experiment \citep{Kim2020Hybridgap}, and formation energies depend on the elemental reference and correction scheme. Combining sources therefore requires either harmonization \citep{Siron2025Lematbulk} or explicit multi-fidelity modeling \citep{Chen2021MultiFidelity}. Label noise sets a floor on achievable error: once a model's error on a held-out set approaches the disagreement between two DFT databases or between DFT and experiment, further improvement on that benchmark has limited physical meaning \citep{Choudhary2024Jarvisleaderboard}.
\subsection{Data quality, noise, and bias}\label{sec:dataquality}
Two kinds of imperfection limit what a property model can learn: noise in the labels and bias in which materials are labeled at all. On the computational side, the precision of DFT itself is no longer the bottleneck. The Delta test showed that 15 codes with 40 potential or basis-set choices agree on the equations of state of 71 elemental crystals about as well as high-precision experiments agree with each other \citep{Lejaeghere2016Delta}, and all-electron reference data now extend such comparisons to elements up to $Z=96$ \citep{Bosoni2023Acwf}. Workflow settings matter more. AFLOW, the Materials Project, and OQMD disagree by up to 0.105~eV/atom in formation energy and 0.21~eV in band gap, comparable to the DFT--experiment error, and up to 7\% of records differ on whether a material is metallic and up to 15\% on whether it is magnetic \citep{Hegde2023Htdftuncertainty}. OQMD formation energies differ from experiment by 0.096~eV/atom, while independent experiments differ from each other by 0.082~eV/atom \citep{Kirklin2015Oqmd}. Experimental datasets add transcription and curation errors, including in large datasets curated with language models; statistical consistency filters can catch errors that conventional curation misses \citep{Athar2025Tecuration}.

Bias is harder to detect because it does not show up in the test error. Reported chemistry reflects human choices: in reaction data for amine-templated metal oxides, 17\% of amines appeared in 79\% of reported compounds, and models trained on a smaller randomized dataset outperformed models trained on the larger human-selected one \citep{Jia2019Anthropogenic}. Crystal databases are likewise concentrated in well-studied chemistries and ground-state structures. A graph network trained only on ground states ranks polymorphs poorly until hypothetical higher-energy structures are added \citep{Pandey2021Hypothetical}, and entire property families, such as thermal conductivity and electron--phonon properties, still lack systematic computational databases \citep{Liu2026Dbroadmap}. Small test errors should therefore be read against the noise floor discussed above and against the coverage of the training data. Redundancy control and OOD splits (Section~\ref{sec:ood}) address part of this bias, and synthesizability models inherit it (Section~\ref{sec:semisup}).

\section{Features and descriptors}\label{sec:features}
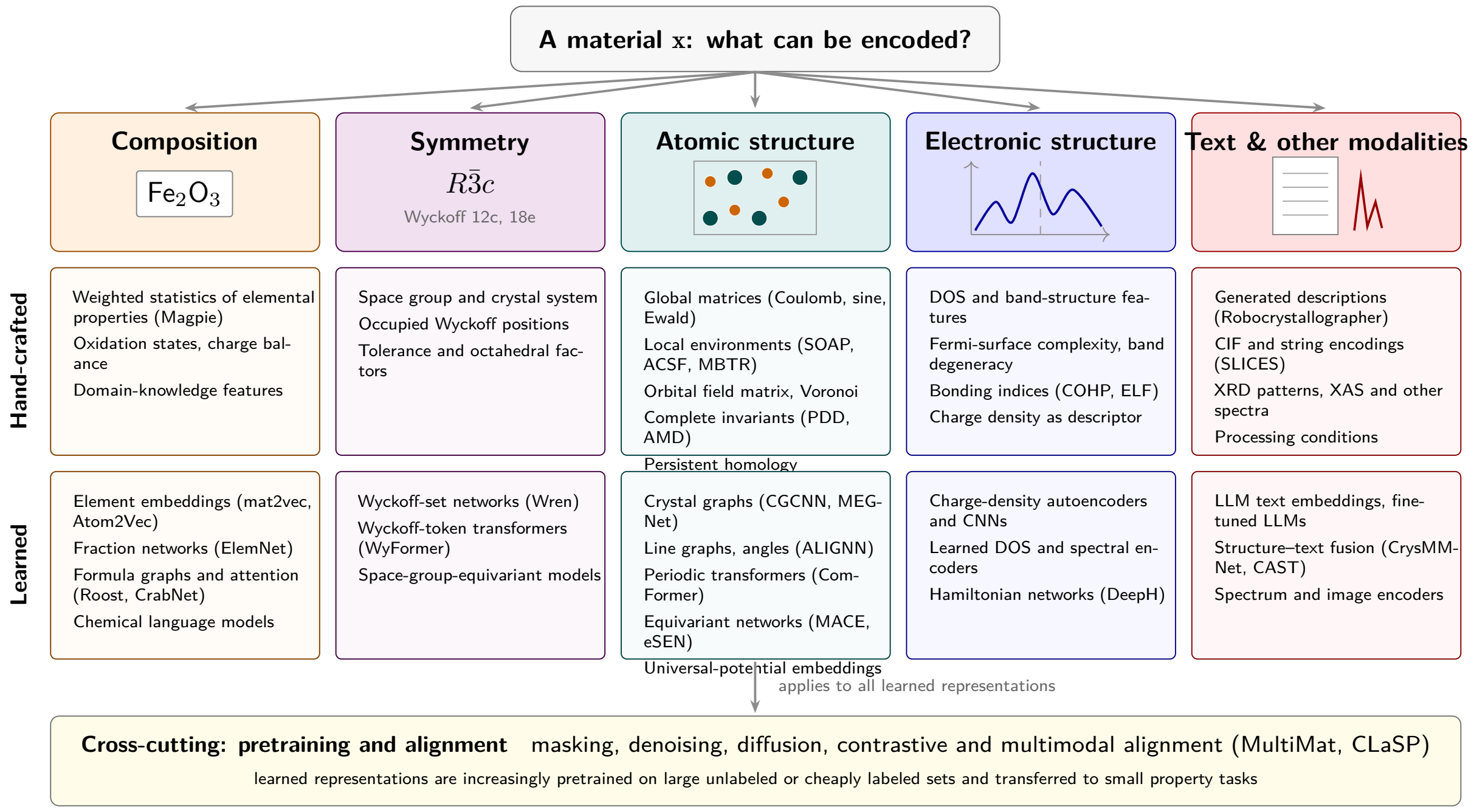
\begin{figure}[!tbp]
\centering
\resizebox{\linewidth}{!}{\begin{tikzpicture}[x=1mm,y=1mm,font=\sffamily\scriptsize,
head/.style={draw=#1!60!black,rounded corners=3pt,fill=#1!12,minimum width=33mm,minimum height=17mm,anchor=north west},
cell/.style={draw=#1!50!black,rounded corners=2pt,fill=#1!3,minimum width=33mm,minimum height=23mm,anchor=north west},
htitle/.style={font=\sffamily\footnotesize\bfseries,anchor=north},
ltitle/.style={font=\sffamily\scriptsize\bfseries,anchor=north west},
txt/.style={font=\sffamily\tiny,anchor=north west,align=left,text width=30mm},
rowlab/.style={font=\sffamily\scriptsize\bfseries,rotate=90,anchor=south},
arr/.style={-{Stealth[length=1.6mm]},thick,draw=black!45},
atom/.style={circle,inner sep=0,minimum size=1.9mm,draw=white,line width=.2pt}]
\node[draw=black!60,rounded corners=4pt,fill=black!3,minimum width=60mm,minimum height=8mm,font=\sffamily\footnotesize\bfseries] (mat) at (86.5,101) {A material $\mathbf{x}$: what can be encoded?};
\foreach \i in {0,...,4} {\draw[arr] (mat.south) -- (\i*35+16.5,92.5);}
\def\top{92}
\node[head=orange] at (0,\top) {}; \node[htitle] at (16.5,\top-1) {Composition};
\node[draw=black!50,rounded corners=1pt,fill=white,font=\sffamily\small] at (16.5,\top-10) {Fe$_2$O$_3$};
\node[head=violet] at (35,\top) {}; \node[htitle] at (51.5,\top-1) {Symmetry};
\node[font=\sffamily\small] at (51.5,\top-8.5) {$R\bar{3}c$};
\node[font=\sffamily\tiny,text=black!60] at (51.5,\top-13) {Wyckoff 12c, 18e};
\node[head=teal] at (70,\top) {}; \node[htitle] at (86.5,\top-1) {Atomic structure};
\begin{scope}[shift={(79,\top-15)}]
  \draw[black!40] (0,0) rectangle (15,9);
  \foreach \p in {(2,2),(8,2),(5,7),(13,7)} {\node[atom,fill=teal!60!black] at \p {};}
  \foreach \p in {(5,3),(11,4),(2,6.5),(9,7.5)} {\node[atom,fill=orange!80!black,minimum size=1.4mm] at \p {};}
\end{scope}
\node[head=blue] at (105,\top) {}; \node[htitle] at (121.5,\top-1) {Electronic structure};
\begin{scope}[shift={(113,\top-15)}]
  \draw[->,black!45] (0,0)--(17,0); \draw[->,black!45] (0,0)--(0,9);
  \draw[blue!60!black,thick] plot[smooth] coordinates {(0.5,0.5) (3,4) (5,1.5) (7.5,7.5) (10,2.5) (12.5,5.5) (16,1)};
  \draw[dashed,black!40] (8.5,0)--(8.5,9);
\end{scope}
\node[head=red] at (140,\top) {}; \node[htitle] at (156.5,\top-1) {Text \& other modalities};
\begin{scope}[shift={(150,\top-15)}]
  \draw[black!50,fill=white] (0,0) rectangle (8,9.5);
  \foreach \y in {7.5,5.8,4.1,2.4} {\draw[black!35] (1.2,\y)--(6.8,\y);}
  \draw[red!60!black,thick] (10,0.5) -- (10.8,7) -- (11.6,1) -- (12.6,4) -- (13.4,0.8);
\end{scope}
\node[rowlab] at (-1.5,61.5) {Hand-crafted};
\node[rowlab] at (-1.5,36.5) {Learned};
\def\hr{73}
\node[cell=orange] at (0,\hr) {};
\node[txt] at (1.5,\hr-1.5) {Weighted statistics of elemental properties (Magpie)\\[0.8mm] Oxidation states, charge balance\\[0.8mm] Domain-knowledge features};
\node[cell=violet] at (35,\hr) {};
\node[txt] at (36.5,\hr-1.5) {Space group and crystal system\\[0.8mm] Occupied Wyckoff positions\\[0.8mm] Tolerance and octahedral factors};
\node[cell=teal] at (70,\hr) {};
\node[txt] at (71.5,\hr-1.5) {Global matrices (Coulomb, sine, Ewald)\\[0.8mm] Local environments (SOAP, ACSF, MBTR)\\[0.8mm] Orbital field matrix, Voronoi\\[0.8mm] Complete invariants (PDD, AMD)\\[0.8mm] Persistent homology};
\node[cell=blue] at (105,\hr) {};
\node[txt] at (106.5,\hr-1.5) {DOS and band-structure features\\[0.8mm] Fermi-surface complexity, band degeneracy\\[0.8mm] Bonding indices (COHP, ELF)\\[0.8mm] Charge density as descriptor};
\node[cell=red] at (140,\hr) {};
\node[txt] at (141.5,\hr-1.5) {Generated descriptions (Robocrystallographer)\\[0.8mm] CIF and string encodings (SLICES)\\[0.8mm] XRD patterns, XAS and other spectra\\[0.8mm] Processing conditions};
\def\lr{48}
\node[cell=orange] at (0,\lr) {};
\node[txt] at (1.5,\lr-1.5) {Element embeddings (mat2vec, Atom2Vec)\\[0.8mm] Fraction networks (ElemNet)\\[0.8mm] Formula graphs and attention (Roost, CrabNet)\\[0.8mm] Chemical language models};
\node[cell=violet] at (35,\lr) {};
\node[txt] at (36.5,\lr-1.5) {Wyckoff-set networks (Wren)\\[0.8mm] Wyckoff-token transformers (WyFormer)\\[0.8mm] Space-group-equivariant models};
\node[cell=teal] at (70,\lr) {};
\node[txt] at (71.5,\lr-1.5) {Crystal graphs (CGCNN, MEGNet)\\[0.8mm] Line graphs, angles (ALIGNN)\\[0.8mm] Periodic transformers (ComFormer)\\[0.8mm] Equivariant networks (MACE, eSEN)\\[0.8mm] Universal-potential embeddings};
\node[cell=blue] at (105,\lr) {};
\node[txt] at (106.5,\lr-1.5) {Charge-density autoencoders and CNNs\\[0.8mm] Learned DOS and spectral encoders\\[0.8mm] Hamiltonian networks (DeepH)};
\node[cell=red] at (140,\lr) {};
\node[txt] at (141.5,\lr-1.5) {LLM text embeddings, fine-tuned LLMs\\[0.8mm] Structure--text fusion (CrysMMNet, CAST)\\[0.8mm] Spectrum and image encoders};
\node[draw=black!55,rounded corners=3pt,fill=yellow!10,minimum width=173mm,minimum height=11mm,anchor=north west,align=center] at (0,18)
  {\textbf{Cross-cutting: pretraining and alignment}\quad masking, denoising, diffusion, contrastive and multimodal alignment (MultiMat, CLaSP)\\[0.6mm] {\tiny learned representations are increasingly pretrained on large unlabeled or cheaply labeled sets and transferred to small property tasks}};
\draw[arr] (86.5,24.6)--(86.5,18.3);
\node[font=\sffamily\tiny,text=black!60,anchor=west] at (88,21.5) {applies to all learned representations};
\end{tikzpicture}}
\caption{Categories of materials representations, arranged by what is encoded (columns) and whether the encoding is hand-crafted or learned (rows). Composition: elemental statistics \citep{Ward2016Magpie} and oxidation states \citep{Fu2023BERTOS}, or learned element and formula embeddings \citep{Tshitoyan2019Unsupervised,Goodall2020Roost,Wang2021Compositionally}. Symmetry: space group and Wyckoff positions, learned by Wyckoff-set and Wyckoff-token models \citep{Goodall2022Rapid,Kazeev2025Wyckoff}. Atomic structure: matrices, local-environment fingerprints, and complete invariants \citep{Bartok2013Representing,Widdowson2022Average}, or learned crystal-graph, transformer, and equivariant encodings \citep{Xie2018CGCNN,Choudhary2021ALIGNN,Yan2024ComFormer,Batatia2022MACE}. Electronic structure: band-structure and bonding descriptors or the charge density itself \citep{Gibbs2017FermiSurface,Chen2025ChargeDensity}, and learned charge-density and Hamiltonian encoders \citep{Kumar2026ChargeDensity,Li2022DeepH}. Text and other modalities: generated descriptions, string encodings, and spectra \citep{Wang2024Slicesplus}, encoded by language models or fused with structure \citep{Das2023Crysmmnet,Lee2025Cast}. Pretraining and multimodal alignment cut across all learned representations \citep{Moro2025MultiMat,Suzuki2025CLaSP}. Sections~\ref{sec:features} and~\ref{sec:representation} discuss hand-crafted and learned representations, respectively.}
\label{fig:representation-taxonomy}
\end{figure}
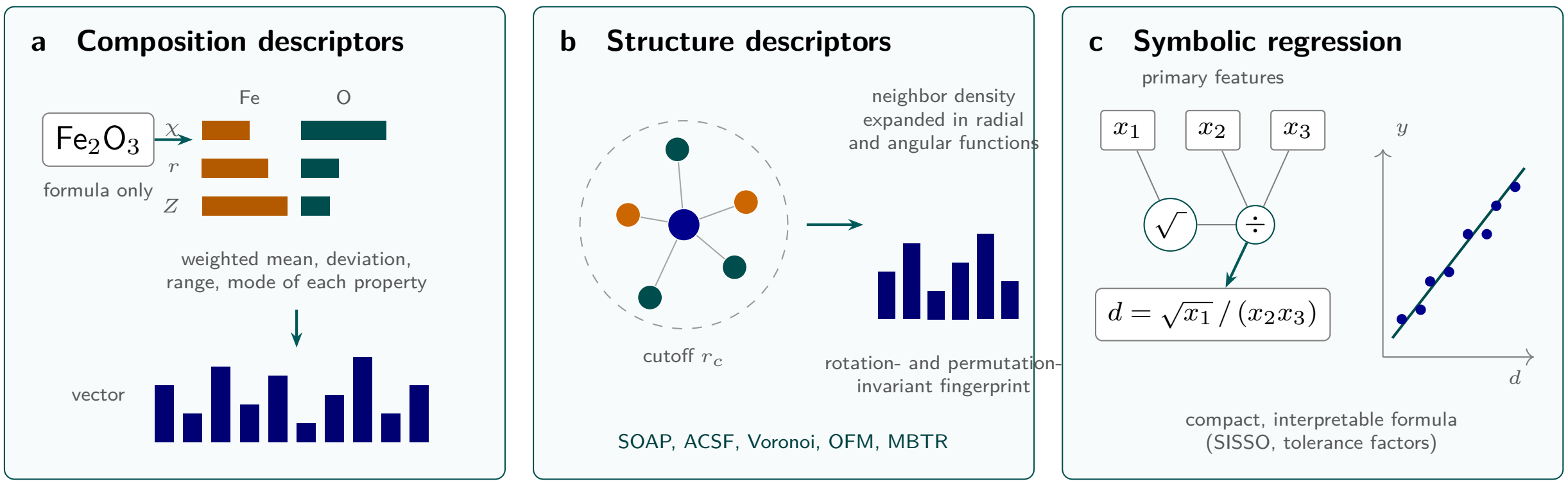
\begin{figure}[!tbp]
\centering
\resizebox{\linewidth}{!}{\begin{tikzpicture}[x=1mm,y=1mm,font=\sffamily\scriptsize,
panel/.style={draw=teal!60!black,rounded corners=3pt,fill=teal!3,minimum width=53mm,minimum height=50mm},
ptitle/.style={font=\sffamily\footnotesize\bfseries,anchor=north west},
note/.style={font=\sffamily\tiny,text=black!65,align=center},
arr/.style={-{Stealth[length=1.6mm]},thick,draw=teal!70!black},
atom/.style={circle,inner sep=0,minimum size=2.6mm,draw=white,line width=.3pt},
bar/.style={fill=blue!45!black}]
\node[panel,anchor=south west] at (0,0) {};
\node[ptitle] at (1.5,49) {a\quad Composition descriptors};
\node[draw=black!50,rounded corners=2pt,fill=white,font=\sffamily\small] (f) at (10,36) {Fe$_2$O$_3$};
\node[note] at (10,30.5) {formula only};
\begin{scope}[shift={(20,27)}]
  \foreach \lab/\y in {$\chi$/9,$r$/5,$Z$/1}{\node[note,anchor=east] at (0,\y+1) {\lab};}
  \foreach \w/\y in {5/9,7/5,9/1}{\fill[orange!70!black] (1,\y) rectangle ++(\w,2);}
  \foreach \w/\y in {9/9,4/5,3/1}{\fill[teal!60!black] (11.5,\y) rectangle ++(\w,2);}
  \node[note] at (6,13.5) {Fe}; \node[note] at (16,13.5) {O};
\end{scope}
\draw[arr] (f.east)--(20,36);
\node[note] at (31,22) {weighted mean, deviation,\\range, mode of each property};
\draw[arr] (31,18)--(31,14);
\begin{scope}[shift={(13,4)}]
  \foreach \h [count=\i] in {6,3,8,4,7,2,5,9,3,6} {\fill[bar] (\i*3,0) rectangle ++(2,\h);}
\end{scope}
\node[note] at (10,9) {vector};
\begin{scope}[shift={(56,0)}]
\node[panel,anchor=south west] at (0,0) {};
\node[ptitle] at (1.5,49) {b\quad Structure descriptors};
\draw[black!40,dashed] (16,27) circle (11);
\node[note] at (16,13) {cutoff $r_c$};
\foreach \a/\r/\c in {20/7/orange!80!black,95/8/teal!60!black,170/6/orange!80!black,245/8.5/teal!60!black,320/7/teal!60!black} {
  \draw[black!35] (16,27)--++(\a:\r);
  \node[atom,fill=\c] at ($(16,27)+(\a:\r)$) {};}
\node[atom,fill=blue!55!black,minimum size=3.4mm] at (16,27) {};
\draw[arr] (29,27)--(35,27);
\node[note] at (43.5,38) {neighbor density\\expanded in radial\\and angular functions};
\begin{scope}[shift={(34,17)}]
  \foreach \h [count=\i] in {5,8,3,6,9,4} {\fill[bar] (\i*2.6,0) rectangle ++(1.8,\h);}
\end{scope}
\node[note] at (43.5,11) {rotation- and permutation-\\invariant fingerprint};
\node[note,text=teal!50!black] at (26.5,4) {SOAP, ACSF, Voronoi, OFM, MBTR};
\end{scope}
\begin{scope}[shift={(112,0)}]
\node[panel,anchor=south west] at (0,0) {};
\node[ptitle] at (1.5,49) {c\quad Symbolic regression};
\foreach \n/\x in {$x_1$/7,$x_2$/16,$x_3$/25}{\node[draw=black!50,rounded corners=1pt,fill=white] (p\x) at (\x,37) {\n};}
\node[note] at (16,42.5) {primary features};
\node[circle,draw=teal!60!black,fill=white,inner sep=1pt] (op1) at (11.5,27) {$\sqrt{\ }$};
\node[circle,draw=teal!60!black,fill=white,inner sep=1pt] (op2) at (20.5,27) {$\div$};
\draw[black!50] (p7)--(op1) (p16)--(op2) (p25)--(op2) (op1)--(op2);
\node[draw=black!50,rounded corners=2pt,fill=white] (d) at (16,17.5) {$d=\sqrt{x_1}\,/\,(x_2x_3)$};
\draw[arr] (op2)--(d);
\begin{scope}[shift={(34,13)}]
  \draw[->,black!50] (0,0)--(16,0) node[note,below left]{$d$};
  \draw[->,black!50] (0,0)--(0,22) node[note,above right]{$y$};
  \draw[teal!60!black,thick] (1,2)--(15,20);
  \foreach \p in {(2,4),(4,5),(5,8),(7,9),(9,13),(11,13),(12,16),(14,18)} {\fill[blue!55!black] \p circle (.55);}
\end{scope}
\node[note] at (27.5,5) {compact, interpretable formula\\(SISSO, tolerance factors)};
\end{scope}
\end{tikzpicture}}
\caption{Hand-crafted materials descriptors. (a) Composition descriptors summarize elemental properties of a formula by weighted statistics \citep{Ward2016Magpie}. (b) Local-environment descriptors expand the neighbor density around each atom into a rotation- and permutation-invariant fingerprint \citep{Bartok2013Representing}. (c) Descriptors are also the inputs to symbolic regression, which searches for a compact analytic formula built from primary features \citep{Ouyang2018Sisso} and is discussed as a model class in Section~\ref{sec:symbolic}.}\label{fig:overview-features}
\end{figure}
A descriptor maps a material to a fixed-length vector that a generic learner can use. Good descriptors are invariant to the symmetries in Section~\ref{sec:problem}, unique enough to separate materials with different properties, smooth so that similar materials have similar vectors, and cheap to compute \citep{Musil2021Physics}. Figure~\ref{fig:representation-taxonomy} places these descriptors among all the representations used in this survey, organized by what they encode and whether they are hand-crafted or learned, and Figure~\ref{fig:overview-features} illustrates the three main kinds of hand-crafted descriptor.

\subsection{Composition descriptors}
Composition descriptors summarize the elemental properties of a formula through weighted statistics. The Magpie set \citep{Ward2016Magpie} computes means, deviations, ranges, and modes of elemental attributes such as electronegativity, atomic radius, and valence-electron counts, and remains the default composition baseline. Composition-only prediction, including physics-guided variants, has been reviewed in its own right \citep{Alghadeer2024Composition}. Earlier work used similar statistics to predict formation energies for combinatorial screening \citep{Meredig2014Combinatorial}. Murdock et al.\ \citep{Murdock2020Domainknowledge} asked whether such domain knowledge is necessary and found that learned element embeddings can match or exceed hand-crafted statistics when training data are plentiful, while descriptors retain an advantage on small sets. The Wyckoff-based representation of Wren \citep{Goodall2022Rapid} sits between composition and structure: it encodes the space group and occupied Wyckoff positions without coordinates, allowing polymorphs to be distinguished before relaxation. Related symmetry-aware representations include invertible string encodings that retain space-group information \citep{Wang2024Slicesplus} and a single architecture that can represent invariance under any space group \citep{Zhang2025Spacegroup}.

\subsection{Structure descriptors}
Structure descriptors encode the atomic arrangement. Global matrix representations---the Coulomb matrix \citep{Rupp2012Fast} and its periodic sine-matrix and Ewald extensions \citep{Faber2015Crystal}---were adapted from molecules but are not smooth under small distortions and scale poorly with cell size. Partial radial distribution functions \citep{Schutt2014Represent} and many-body tensor representations \citep{Huo2022Unified} describe pair and higher-order distance distributions. Local-environment descriptors are now preferred: atom-centered symmetry functions \citep{Behler2011Atom} and the smooth overlap of atomic positions (SOAP) \citep{Bartok2013Representing} expand each atom's neighbor density in radial and angular basis functions and are rotationally invariant by construction. Voronoi-tessellation features \citep{Ward2017Including}, orbital-field matrices \citep{Pham2017Machine}, property-labeled materials fragments \citep{Isayev2017Universal}, classical force-field-inspired descriptors \citep{Choudhary2018Machine}, and local-environment site fingerprints \citep{Zimmermann2020Local} add chemical and coordination information. Isometry invariants---average minimum distances and pointwise distance distributions \citep{Widdowson2022Average,Widdowson2026Pointwise}---are complete and continuous under perturbation, guaranteeing that distinct crystals receive distinct descriptors, a property most fingerprints and many graph networks lack \citep{Gong2023Gnnlimits}. Persistent-homology and other topological descriptors \citep{Lee2017Quantifying,Jiang2021Topological} capture pore and ring structure and have been most useful for porous frameworks. At the other extreme, the electronic charge density itself can serve as a single, physically complete descriptor: a deep-learning framework built on it alone predicts eight different properties with $R^2$ up to 0.94, and its accuracy improves as more properties are learned jointly \citep{Chen2025ChargeDensity}.

\subsection{Toolkits and feature selection}
matminer \citep{Ward2018Matminer} and DScribe \citep{Himanen2020Dscribe} implement most of these featurizers behind common interfaces. Automatminer \citep{Dunn2020Matbench} automates featurization, feature reduction, and model selection and served as the reference baseline when Matbench was introduced. MODNet \citep{DeBreuck2021MODNet} adds relevance--redundancy feature selection and joint learning of related targets, and it remains competitive on the smallest Matbench tasks, illustrating that a well-selected descriptor set is still the strongest option when only a few hundred labels are available.

\subsection{Descriptors as inputs to symbolic regression}
Descriptors are also the raw material for symbolic regression, which combines a small set of primary features into an explicit formula rather than passing a large feature vector to a flexible learner. Because the model is defined by its search over descriptor combinations, it is discussed with the other model classes in Section~\ref{sec:symbolic}.

\subsection{What descriptors still contribute}
On large DFT sets, learned representations now outperform fixed descriptors \citep{Dunn2020Matbench,Choudhary2024Jarvisleaderboard}. Descriptors remain the preferred choice for small data, for interpretable models, and as inputs or auxiliary targets for neural networks. Gong et al.\ \citep{Gong2023Gnnlimits} showed that appending descriptors to graph-network embeddings improves accuracy, and Kong et al.\ \citep{Kong2021Materials} found that representation choice strongly affects transfer across properties, and descriptor-based nearest-neighbor distances are a common way to define applicability domains and OOD splits (Section~\ref{sec:ood}).
\section{Representation learning}\label{sec:representation}
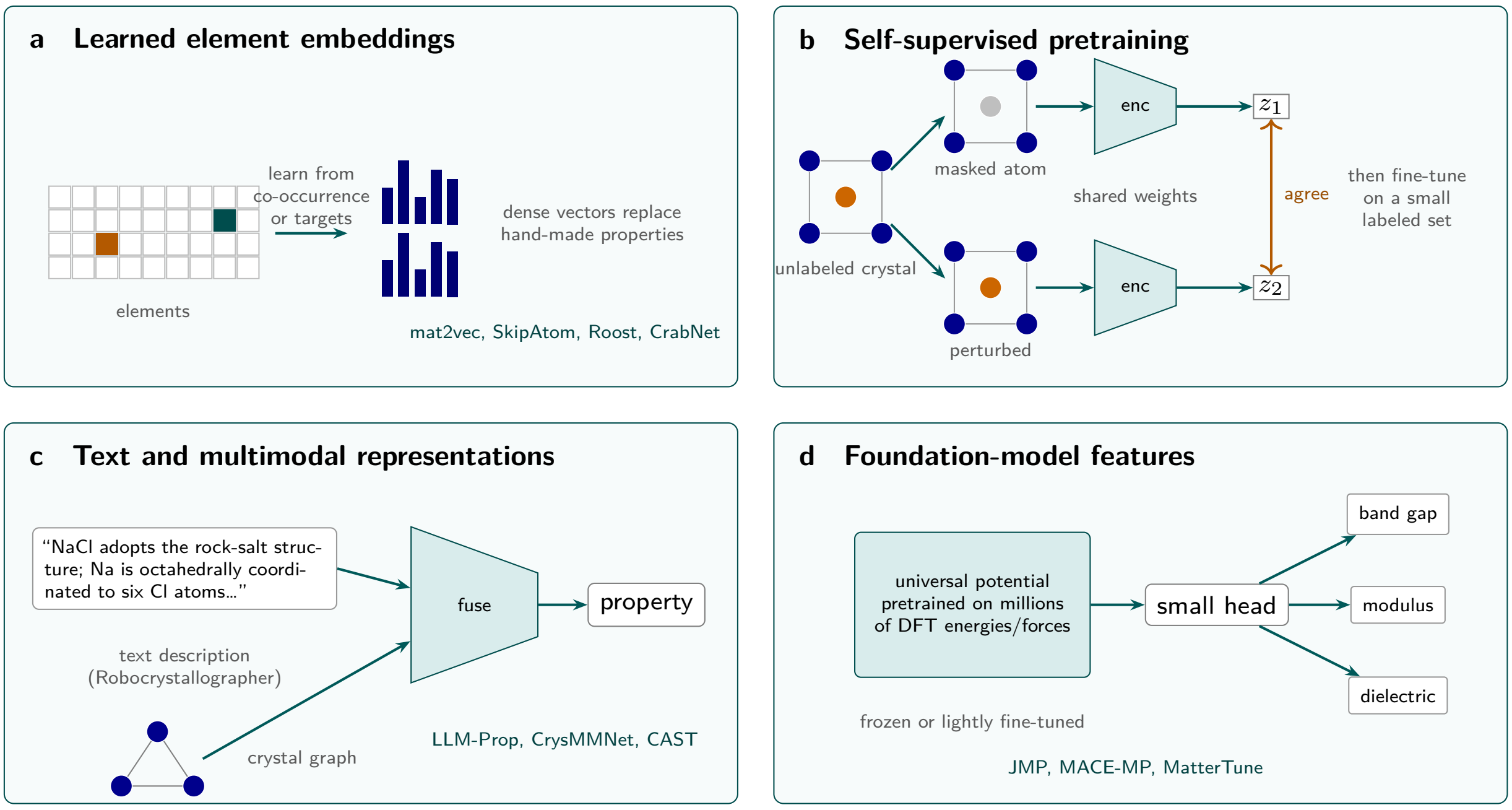
\begin{figure}[!tbp]
\centering
\resizebox{\linewidth}{!}{\begin{tikzpicture}[x=1mm,y=1mm,font=\sffamily\scriptsize,
panel/.style={draw=teal!60!black,rounded corners=3pt,fill=teal!3,minimum width=81mm,minimum height=42mm},
ptitle/.style={font=\sffamily\footnotesize\bfseries,anchor=north west},
note/.style={font=\sffamily\tiny,text=black!65,align=center},
arr/.style={-{Stealth[length=1.6mm]},thick,draw=teal!70!black},
enc/.style={draw=teal!60!black,fill=teal!15,trapezium,trapezium angle=70,shape border rotate=270,minimum height=9mm,minimum width=8mm,inner sep=1pt,font=\sffamily\tiny},
atom/.style={circle,inner sep=0,minimum size=2.4mm,draw=white,line width=.3pt},
bar/.style={fill=blue!45!black}]
\newcommand{\minicrystal}[2]{\begin{scope}[shift={(#1)}]\draw[black!40] (0,0) rectangle (8,8);
  \foreach \p/\c in {(0,0)/A,(8,0)/A,(0,8)/A,(8,8)/A} {\node[atom,fill=blue!55!black] at \p {};}
  \node[atom,fill=#2] at (4,4) {};\end{scope}}
\newcommand{\embvec}[1]{\begin{scope}[shift={(#1)}]\foreach \h [count=\i] in {4,7,3,6,5} {\fill[bar] (\i*1.8,0) rectangle ++(1.2,\h);}\end{scope}}
\node[panel,anchor=south west] at (0,46) {};
\node[ptitle] at (1.5,87) {a\quad Learned element embeddings};
\begin{scope}[shift={(5,58)}]
  \foreach \x in {0,...,8} \foreach \y in {0,...,3} {\draw[black!25,fill=white] (\x*2.6,\y*2.6) rectangle ++(2.4,2.4);}
  \fill[orange!70!black] (2*2.6,1*2.6) rectangle ++(2.4,2.4);
  \fill[teal!60!black] (7*2.6,2*2.6) rectangle ++(2.4,2.4);
\end{scope}
\node[note] at (16.5,54.5) {elements};
\draw[arr] (30,63)--(38,63);
\node[note] at (34,67) {learn from\\co-occurrence\\or targets};
\embvec{40,64} \embvec{40,56}
\node[note] at (65,64) {dense vectors replace\\hand-made properties};
\node[note,text=teal!50!black] at (62,52) {mat2vec, SkipAtom, Roost, CrabNet};
\begin{scope}[shift={(85,46)}]
\node[panel,anchor=south west] at (0,0) {};
\node[ptitle] at (1.5,41) {b\quad Self-supervised pretraining};
\minicrystal{4,17}{orange!80!black}
\node[note] at (8,13) {unlabeled crystal};
\draw[arr] (13,24)--(19,30); \draw[arr] (13,18)--(19,12);
\minicrystal{20,27}{black!25}  \node[note] at (24,24.2) {masked atom};
\minicrystal{20,7}{orange!80!black} \node[note] at (24,4) {perturbed};
\node[enc] (e1) at (40,31) {enc}; \node[enc] (e2) at (40,11) {enc};
\draw[arr] (29,31)--(e1); \draw[arr] (29,11)--(e2);
\node[note] at (40,21) {shared weights};
\node[draw=black!50,fill=white,inner sep=1.5pt] (z1) at (55,31) {$z_1$};
\node[draw=black!50,fill=white,inner sep=1.5pt] (z2) at (55,11) {$z_2$};
\draw[arr] (e1)--(z1); \draw[arr] (e2)--(z2);
\draw[<->,thick,orange!70!black] (z1)--(z2) node[midway,right,note,text=orange!60!black]{agree};
\node[note] at (70,21) {then fine-tune\\on a small\\labeled set};
\end{scope}
\node[panel,anchor=south west] at (0,0) {};
\node[ptitle] at (1.5,41) {c\quad Text and multimodal representations};
\node[draw=black!40,fill=white,rounded corners=2pt,text width=31mm,align=left,font=\sffamily\tiny] (txt) at (20,26) {``NaCl adopts the rock-salt structure; Na is octahedrally coordinated to six Cl atoms\ldots''};
\node[note] at (20,15) {text description\\(Robocrystallographer)};
\begin{scope}[shift={(13,2)}]
  \foreach \a/\b in {0/0,8/0,4/6,0/0} {}
  \draw[black!50] (0,0)--(8,0)--(4,6)--cycle;
  \foreach \p in {(0,0),(8,0),(4,6)} {\node[atom,fill=blue!55!black] at \p {};}
\end{scope}
\node[note] at (33,5) {crystal graph};
\node[enc,minimum height=14mm] (fuse) at (52,22) {fuse};
\draw[arr] (txt.east)--(fuse); \draw[arr] (22,5)--(fuse);
\node[draw=black!50,fill=white,rounded corners=2pt] (y) at (71,22) {property};
\draw[arr] (fuse)--(y);
\node[note,text=teal!50!black] at (62,7) {LLM-Prop, CrysMMNet, CAST};
\begin{scope}[shift={(85,0)}]
\node[panel,anchor=south west] at (0,0) {};
\node[ptitle] at (1.5,41) {d\quad Foundation-model features};
\node[draw=teal!60!black,fill=teal!15,rounded corners=2pt,minimum width=26mm,minimum height=16mm,align=center,font=\sffamily\tiny] (fm) at (22,22) {universal potential\\pretrained on millions\\of DFT energies/forces};
\node[note] at (22,9) {frozen or lightly fine-tuned};
\node[draw=black!50,fill=white,rounded corners=2pt] (h) at (49,22) {small head};
\draw[arr] (fm)--(h);
\foreach \t/\y in {band gap/32,modulus/22,dielectric/12} {\node[draw=black!40,fill=white,rounded corners=1pt,font=\sffamily\tiny] (t\y) at (69,\y) {\t}; \draw[arr] (h)--(t\y);}
\node[note,text=teal!50!black] at (40,4) {JMP, MACE-MP, MatterTune};
\end{scope}
\end{tikzpicture}}
\caption{Learned representations of materials. (a) Element embeddings learned from co-occurrence or targets replace hand-made elemental properties \citep{Tshitoyan2019Unsupervised,Goodall2020Roost}. (b) Self-supervised pretraining makes an encoder agree on augmented views of the same unlabeled crystal before fine-tuning \citep{Magar2022CrystalTwins}. (c) Text descriptions and crystal graphs can be fused into one representation \citep{Rubungo2025Llmprop,Das2023Crysmmnet}. (d) Features from pretrained universal potentials can be reused for unrelated properties with a small head \citep{Shoghi2024JMP,Kong2025MatterTune}.}\label{fig:overview-representation}
\end{figure}
Representation learning replaces hand-designed features with vectors optimized from data. For crystals it takes three forms: learned element and composition embeddings, self-supervised pretraining of structure encoders, and representations derived from text and other modalities. Graph networks themselves are representation learners and are treated in Section~\ref{sec:models}. Figure~\ref{fig:overview-representation} summarizes these approaches.

\subsection{Element and composition embeddings}
ElemNet \citep{Jha2018Elemnet} showed that a deep fully connected network on raw element fractions can learn chemically meaningful features when trained on hundreds of thousands of formation energies. Unsupervised element embeddings were learned from co-occurrence in known compounds \citep{Zhou2018Learning}, from the materials-science literature \citep{Tshitoyan2019Unsupervised}, and from local environments in crystal structures \citep{Antunes2022Distributed}. Roost \citep{Goodall2020Roost} treats a formula as a dense weighted graph of elements and learns message-passing representations; CrabNet \citep{Wang2021Compositionally} applies self-attention with fractional-amount encodings; and the formula graph self-attention network of Ihalage and Hao \citep{Ihalage2022Formula} combines both ideas. Doped materials need special treatment, because a small dopant fraction can change a property strongly and non-linearly: DopNet \citep{Na2021DopNet} embeds the host material and the dopants separately and predicted experimentally measured thermoelectric figures of merit with a mean absolute error of 0.06 in $ZT$, extrapolating to unseen materials better than existing methods. Composition-only models also predict chemical quantities that other models use as inputs or checks. BERTOS \citep{Fu2023BERTOS} applies a BERT transformer to predict the oxidation state of every element from the formula alone, with 96.8\% accuracy on cleaned ICSD data, and an electrochemical series for materials fitted to tens of thousands of ICSD entries yields a physical, interpretable model of oxidation states that is more accurate than a transformer baseline \citep{Mueller2024ElectrochemSeries}. Predicted oxidation states support charge-neutrality filtering of hypothetical compositions and oxidation-state-aware descriptors. These models are the main structure-free baselines and the natural choice for experimental datasets.

\subsection{Self-supervised and supervised pretraining}
Self-supervised learning (SSL) pretrains an encoder on unlabeled structures and fine-tunes it on a labeled target. Crystal Twins \citep{Magar2022CrystalTwins} adapted Barlow Twins and SimSiam objectives to crystal graphs with augmentations such as atom masking and perturbation. Denoising objectives, which predict the noise added to atomic positions, link SSL to interatomic potentials \citep{Perez2026SCD}, and supervised multi-property pretraining is a strong alternative when large labeled sets exist \citep{Rahman2025Supervised}. Recent work pretrains on symmetry-aware string or coarse-grained representations \citep{Xu2026Cloud}. Section~\ref{sec:smalldata} discusses the evidence that pretraining helps on small targets: gains are consistent but usually modest, and they shrink as fine-tuning data grow.

\subsection{Text, language-model, and multimodal representations}
Robocrystallographer \citep{Ganose2019Robocrystallographer} generates natural-language descriptions of crystal structures, enabling text encoders to act as structure featurizers. Domain-adapted language models trained on the materials literature, MatSciBERT \citep{Gupta2022Matscibert} and MatBERT \citep{Trewartha2022Matbert}, provide embeddings for text-mining and property tasks. LLM-Prop \citep{Rubungo2025Llmprop} fine-tunes a T5 encoder on Robocrystallographer descriptions and is competitive with graph networks on band gap and unit-cell volume. Embeddings from general-purpose LLMs have also been used directly as regression features \citep{Qu2024Leveraging}. MatText \citep{Alampara2026Mattext} systematically compared text representations of crystals and found that language models rely more on composition and coarse descriptors than on precise geometry---a caution against attributing structural understanding to them.

Multimodal models fuse graph and text or graph and image views: CrysMMNet \citep{Das2023Crysmmnet} and the cross-attention CAST model \citep{Lee2025Cast} report improvements over single-modality baselines, typically largest on small targets where the text channel injects prior knowledge.

\subsection{Universal-potential embeddings as representations}
The most effective general-purpose crystal representation in 2026 is arguably the hidden state of a pretrained uMLIP. Because these models are trained on millions of energies and forces covering most of the periodic table, their node features encode local chemistry and geometry and can be frozen or fine-tuned for unrelated properties \citep{Shoghi2024JMP,Radova2025FrozenTL,Kong2025MatterTune}. This blurs the boundary between representation learning and supervised modeling, and it is the main reason foundation models are reviewed together with property predictors in the next section.
\section{Machine-learning models}\label{sec:models}
\begin{figure}[!tbp]
\centering
\resizebox{\linewidth}{!}{\begin{tikzpicture}[x=1mm,y=1mm,font=\sffamily\scriptsize,
card/.style={draw=teal!60!black,rounded corners=3pt,fill=teal!3,minimum width=26mm,minimum height=34mm},
ctitle/.style={font=\sffamily\scriptsize\bfseries,align=center,anchor=north},
note/.style={font=\sffamily\tiny,text=black!65,align=center},
arr/.style={-{Stealth[length=1.6mm]},thick,draw=teal!70!black},
atom/.style={circle,inner sep=0,minimum size=2.4mm,draw=white,line width=.3pt},
tcard/.style={draw=orange!60!black,rounded corners=3pt,fill=orange!5,minimum width=39mm,minimum height=24mm}]
\node[font=\sffamily\footnotesize\bfseries,anchor=west] at (0,62) {a\quad Model families, from descriptors to foundation models};
\foreach \i/\t/\ex in {0/{Descriptors +\\classical ML}/{RF, GBDT, KRR},
                       1/{Crystal graph\\networks}/{CGCNN, MEGNet},
                       2/{Line graphs\\(bond angles)}/{ALIGNN},
                       3/{Crystal\\transformers}/{Matformer, ComFormer},
                       4/{Equivariant\\networks}/{NequIP, MACE, eSEN},
                       5/{Universal\\potentials}/{CHGNet, Orb, UMA}} {
  \node[card,anchor=south west] at (\i*28.4,20) {};
  \node[ctitle] at (\i*28.4+13,52.5) {\t};
  \node[note,text=teal!50!black] at (\i*28.4+13,23) {\ex};
}
\foreach \i in {0,...,4} {\draw[arr] (\i*28.4+26.3,37)--(\i*28.4+28.2,37);}
\begin{scope}[shift={(13,36)}]
  \node[circle,draw=black!50,fill=white,inner sep=1pt] (r) at (0,6) {};
  \node[circle,draw=black!50,fill=white,inner sep=1pt] (l) at (-5,0) {};
  \node[circle,draw=black!50,fill=white,inner sep=1pt] (rr) at (5,0) {};
  \draw[black!50] (r)--(l) (r)--(rr);
  \foreach \x in {-7,-3,3,7} {\fill[blue!55!black] (\x-0.9,-6.5) rectangle ++(1.8,1.8);}
  \draw[black!40] (l)--(-7,-4.7) (l)--(-3,-4.7) (rr)--(3,-4.7) (rr)--(7,-4.7);
\end{scope}
\begin{scope}[shift={(41.4,36)}]
  \coordinate (A) at (-6,-5); \coordinate (B) at (6,-5); \coordinate (C) at (0,6); \coordinate (D) at (0,-1);
  \draw[black!45] (A)--(D)--(B) (C)--(D) (A)--(C) (B)--(C);
  \foreach \p in {A,B,C} {\node[atom,fill=teal!60!black] at (\p) {};}
  \node[atom,fill=orange!80!black,minimum size=3mm] at (D) {};
  \draw[-{Stealth[length=1.2mm]},orange!70!black] (-4.5,-4)--(-1.3,-1.8);
  \draw[-{Stealth[length=1.2mm]},orange!70!black] (4.5,-4)--(1.3,-1.8);
  \draw[-{Stealth[length=1.2mm]},orange!70!black] (0,4.4)--(0,0.6);
\end{scope}
\node[note] at (41.4,27.5) {messages along bonds};
\begin{scope}[shift={(69.8,34)}]
  \draw[black!50,thick] (-7,-4)--(0,2)--(7,-4);
  \foreach \p in {(-7,-4),(7,-4)} {\node[atom,fill=teal!60!black] at \p {};}
  \node[atom,fill=orange!80!black] at (0,2) {};
  \draw[orange!70!black,thick] ($(0,2)+(-139:4)$) arc (-139:-41:4);
  \node[orange!60!black] at (0,-3.5) {$\theta$};
\end{scope}
\node[note] at (69.8,27.5) {three-body terms};
\begin{scope}[shift={(98.2,36)}]
  \foreach \a in {90,162,234,306,18} {\coordinate (n\a) at (\a:6.5);}
  \foreach \a in {90,162,234,306,18} \foreach \b in {90,162,234,306,18} {\draw[teal!50!black,opacity=.25] (n\a)--(n\b);}
  \foreach \a in {90,162,234,306,18} {\node[atom,fill=blue!55!black] at (n\a) {};}
\end{scope}
\node[note] at (98.2,27.5) {attention over the cell};
\begin{scope}[shift={(126.6,36)}]
  \foreach \p/\v in {(-5,-4)/40,(5,-4)/130,(0,5)/-80} {
    \node[atom,fill=teal!60!black] at \p {};
    \draw[-{Stealth[length=1.3mm]},thick,orange!75!black] \p -- ++(\v:5);}
\end{scope}
\node[note] at (126.6,27.5) {vector/tensor features};
\begin{scope}[shift={(146,30)}]
  \draw[->,black!50] (0,0)--(17,0) node[note,below left]{step};
  \draw[->,black!50] (0,0)--(0,15) node[note,above right]{$E$};
  \draw[teal!60!black,thick] plot[smooth] coordinates {(1,13) (4,8) (7,5) (10,3.6) (14,3)};
\end{scope}
\node[note] at (155,25.5) {relax, then predict};
\draw[black!45,-{Stealth[length=1.6mm]}] (0,15)--(165,15);
\node[note,anchor=west] at (0,12.5) {$\approx$2012};
\node[note,anchor=east] at (165,12.5) {2026\quad more data, more symmetry built in, larger pretrained models};
\node[font=\sffamily\footnotesize\bfseries,anchor=west] at (0,5) {b\quad What is predicted};
\foreach \i/\t in {0/Scalar,1/Tensor,2/Spectrum,3/Hamiltonian} {
  \node[tcard,anchor=north west] at (\i*41.7,1) {};
  \node[font=\sffamily\scriptsize\bfseries,anchor=north] at (\i*41.7+19.5,-0.5) {\t};}
\node[font=\sffamily\small] at (19.5,-13) {$E_\mathrm{f},\ E_g,\ K$};
\node[note] at (19.5,-19) {formation energy, band gap,\\bulk modulus};
\begin{scope}[shift={(53,-19)}]
  \foreach \x in {0,1,2} \foreach \y in {0,1,2} {\pgfmathsetmacro\c{int(20+25*(\x==\y)+10*\x)}\fill[teal!\c!white,draw=white] (\x*3.6,\y*3.6) rectangle ++(3.4,3.4);}
\end{scope}
\node[note] at (77,-12) {elastic, dielectric,\\piezoelectric\\(equivariant output)};
\begin{scope}[shift={(91,-20)}]
  \draw[->,black!50] (0,0)--(20,0) node[note,below left]{$\omega$ or $E$};
  \draw[blue!55!black,thick] plot[smooth] coordinates {(0.5,0.5) (3,3) (5,1.5) (8,8) (10,3) (13,5.5) (16,1.2) (19,2)};
\end{scope}
\node[note] at (101,-6.5) {DOS, phonon DOS};
\begin{scope}[shift={(128,-20)}]
  \foreach \x in {0,...,4} \foreach \y in {0,...,4} {\pgfmathsetmacro\c{int(max(6,70-18*abs(\x-\y)))}\fill[orange!\c!white,draw=white] (\x*2.3,\y*2.3) rectangle ++(2.1,2.1);}
\end{scope}
\node[note] at (154,-15) {DFT Hamiltonian\\$\rightarrow$ bands and\\derived properties};
\node[font=\sffamily\footnotesize\bfseries,anchor=west] at (0,-29) {c\quad Strategies that cut across families};
\foreach \i/\t/\d/\c in {0/{Symbolic regression}/{explicit formula from few labels;\\interpretable (SISSO, LLM-guided)}/violet,
                         1/{Physics-informed}/{long-range electrostatics,\\physical forms, constraints in the loss}/blue,
                         2/{Semi-supervised and PU}/{pseudo-labels from unlabeled data;\\synthesizability without negatives}/orange,
                         3/{Self-supervised foundation}/{masking, denoising, diffusion,\\contrastive pretraining at scale}/teal} {
  \node[draw=\c!60!black,rounded corners=3pt,fill=\c!5,minimum width=39mm,minimum height=15mm,anchor=north west] at (\i*41.7,-32) {};
  \node[font=\sffamily\scriptsize\bfseries,text=\c!50!black,anchor=north] at (\i*41.7+19.5,-33.5) {\t};
  \node[note,anchor=north] at (\i*41.7+19.5,-38.5) {\d};}
\foreach \i/\t/\d/\c in {0/{Uncertainty quantification}/{ensembles, evidential, latent distance;\\calibration and conformal intervals}/red,
                         1/{Explainability}/{attribution, attention, concepts;\\explanations as hypotheses}/brown,
                         2/{Multimodal models}/{structure with text, spectra,\\charge density; fusion and alignment}/magenta,
                         3/{Language models}/{text-encoded inputs, fine-tuned LLMs,\\structure-aware LLM bridges}/olive} {
  \node[draw=\c!60!black,rounded corners=3pt,fill=\c!5,minimum width=39mm,minimum height=15mm,anchor=north west] at (\i*41.7,-49.5) {};
  \node[font=\sffamily\scriptsize\bfseries,text=\c!50!black,anchor=north] at (\i*41.7+19.5,-51) {\t};
  \node[note,anchor=north] at (\i*41.7+19.5,-56) {\d};}
\end{tikzpicture}}
\caption{Model families and prediction targets. (a) Property models have moved from descriptors with classical learners, through crystal graph networks \citep{Xie2018CGCNN}, line graphs with bond angles \citep{Choudhary2021ALIGNN}, and crystal transformers \citep{Yan2024ComFormer}, to equivariant networks \citep{Batatia2022MACE} and universal interatomic potentials that relax a structure before predicting its energy \citep{Deng2023Mptrj}. (b) Targets range from scalars to tensors, spectra, and the DFT Hamiltonian itself \citep{Li2022DeepH}. (c) Strategies that apply across these families: symbolic regression \citep{Ouyang2018Sisso}, physics-informed design \citep{Cheng2025Latent}, semi-supervised and positive--unlabeled learning \citep{Jang2020PUSynth}, self-supervised foundation models \citep{Moro2025MultiMat}, uncertainty quantification \citep{Varivoda2023UQ}, explainability \citep{Zhong2022XAIReview}, multimodal models \citep{Lee2025Cast}, and language models \citep{Rubungo2025Llm4matbench}.}\label{fig:overview-models}
\end{figure}
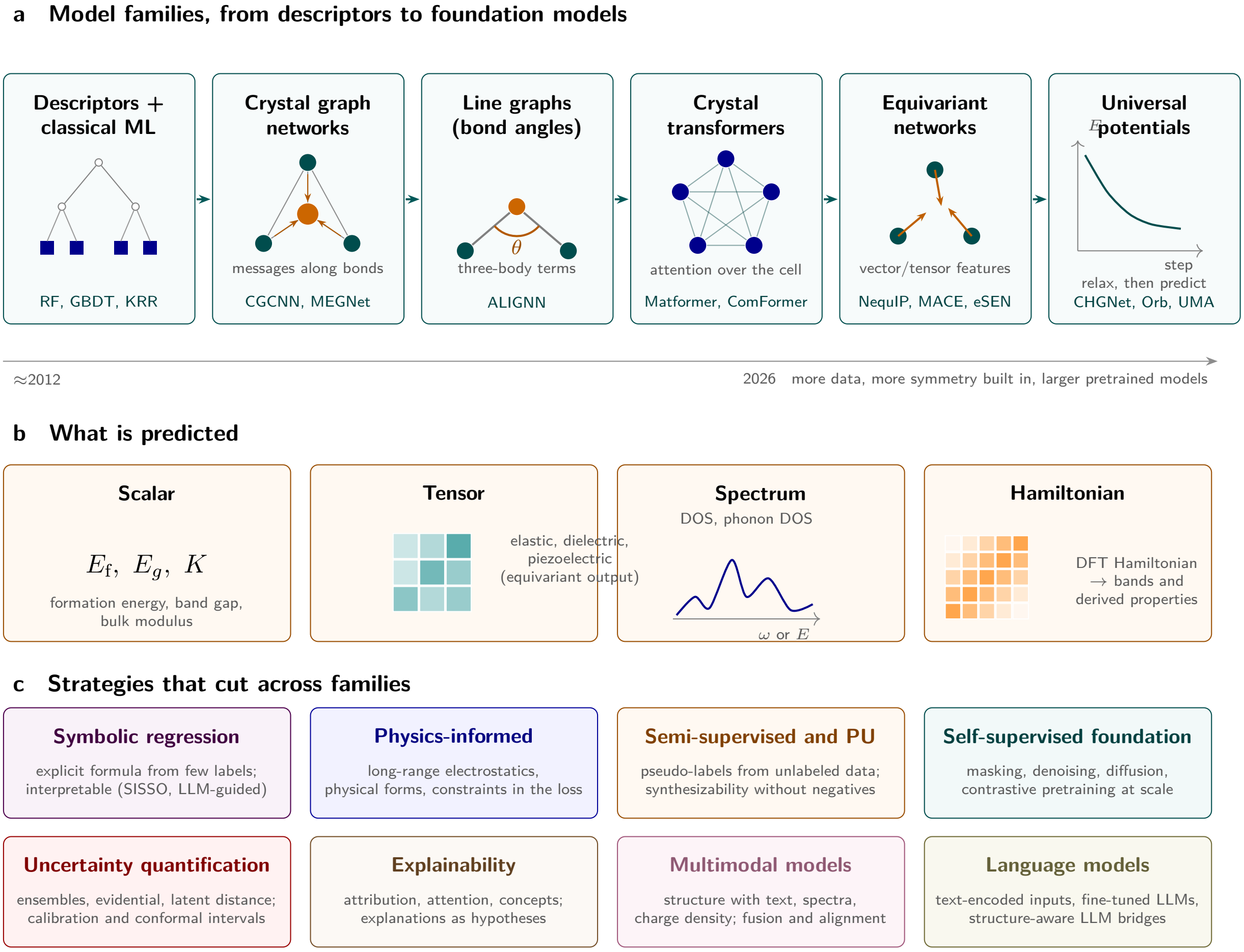
\subsection{Classical learners on descriptors}
Kernel ridge regression and Gaussian processes on structure or composition descriptors produced the first accurate crystal property models, for example for formation energies \citep{Faber2015Crystal}. Tree ensembles became the dominant descriptor-based learner because they are robust to unscaled and irrelevant features: random forests on Magpie or Voronoi features \citep{Ward2016Magpie,Ward2017Including} and gradient-boosted models on elastic data \citep{DeJong2016Elastic} remain hard to beat with fewer than about $10^3$ labels. Gaussian processes continue to be favoured inside Bayesian optimization because they provide uncertainty directly (Section~\ref{sec:smalldata}). Figure~\ref{fig:overview-models} summarizes the model families and the targets they predict.

\subsection{Symbolic regression}\label{sec:symbolic}
Symbolic regression searches the space of analytic expressions for a compact formula that fits the data, so that the fitted model is itself the explanation. Descriptor identification by compressed sensing \citep{Ghiringhelli2015Big} and its successor SISSO \citep{Ouyang2018Sisso} generate a very large space of candidate features by combining primary atomic and structural quantities with algebraic operators, and then select the best low-dimensional combination by sparse regression. Multi-task SISSO \citep{Ouyang2019Simultaneous} and SISSO++ \citep{Purcell2022Sisso} extend its reach. Because the selected formula contains only a few terms and parameters, it can be fitted reliably from tens to a few hundred labeled examples, the regime in which deep networks overfit, which makes symbolic regression one of the main tools for small data (Section~\ref{sec:smalldata}).

The improved perovskite tolerance factor of Bartel et al.\ \citep{Bartel2019New} is the most widely adopted result: a single expression that classifies perovskite formability more accurately than the Goldschmidt factor. Weng et al.\ \citep{Weng2020SRPerovskite} used symbolic regression to identify the descriptor $\mu/t$, the ratio of the octahedral and tolerance factors, for the oxygen-evolution activity of oxide perovskites; of five new perovskites synthesized on its guidance, four were among the most intrinsically active oxide-perovskite catalysts reported.

Recent work tackles the two main weaknesses of classical symbolic regression: its dependence on hand-chosen primary features and the combinatorial cost of the search. LLM-Feynman \citep{Song2025LLMFeynman} uses a large language model to propose formulas informed by domain knowledge, combines this with automated feature engineering, self-evaluation, and Monte Carlo tree search, and rediscovered more than 90\% of a set of fundamental physical formulas; in materials applications it produced interpretable formulas for the synthesizability of two-dimensional materials and perovskites, for GW band gaps, and for ionic conductivity in lithium solid electrolytes. SA-GAT-SR \citep{Liu2025SAGATSR} uses an attention-based graph network to screen a 180-dimensional feature space and passes the selected features to a symbolic-regression module, reducing the cost of the search. Composition-weighted symbolic regression \citep{Huang2026CWSR} learns elemental weightings jointly with the functional form, without predefined descriptors, and reports accuracy competitive with black-box models on Matbench tasks. Symbolic regression combined with reinforcement learning has also been used to discover interpretable interatomic potentials \citep{Varughese2025SRPotentials}. Symbolic models generally trade some accuracy on large datasets for interpretability and, often, better extrapolation \citep{Pilania2021Explainable}, but a simple formula is not necessarily causal: it can only combine the features it is given, and several different formulas may fit the same data equally well.

\subsection{Invariant crystal graph networks}
The crystal graph convolutional neural network (CGCNN) \citep{Xie2018CGCNN} represents a crystal as a multigraph whose nodes are atoms in the unit cell and whose edges connect neighbors within a cutoff across periodic boundaries, with edge features from expanded interatomic distances. Message passing updates atom features, and a pooled readout predicts the property. SchNet \citep{Schutt2017SchNet} introduced continuous-filter convolutions; MEGNet \citep{Chen2019MEGNet} added a global state vector and edge updates; iCGCNN \citep{Park2020iCGCNN} added Voronoi-derived information and three-body correlations; and GATGNN and DeeperGATGNN \citep{Louis2020GATGNN,Omee2022DeeperGATGNN} used graph attention, with the latter showing that differentiable normalization and skip connections allow much deeper networks without over-smoothing. GeoCGNN \citep{Cheng2021GeoCGNN} encodes direction vectors, and AtomSets \citep{Chen2021AtomSets} reuses pretrained MEGNet features with simple set models.

ALIGNN \citep{Choudhary2021ALIGNN} passes messages on both the atom graph and its line graph, whose nodes are bonds and whose edges carry bond angles; this explicit three-body information gave consistent gains across JARVIS and Materials Project tasks, and ALIGNN-d \citep{Hsu2022ALIGNNd} adds dihedral angles. The connectivity-optimized graph networks coGN and coNGN \citep{Ruff2024coNGN} revisited graph construction and nesting and lead several Matbench structure tasks, including formation energy (Section~\ref{sec:benchmarks}). Benchmarking frameworks such as MatDeepLearn \citep{Fung2021Matdeeplearn} found that differences between GNN variants are often smaller than the effect of hyperparameter tuning and dataset choice. Gong et al.\ \citep{Gong2023Gnnlimits} showed that common GNNs fail to capture some periodic and global structural information, which hand-crafted descriptors can supply.

\subsection{Crystal transformers}
Transformers relax the locality of message passing. Matformer \citep{Yan2022Matformer} encodes lattice periodicity explicitly through self-connecting edges, and PotNet \citep{Lin2023PotNet} models complete interatomic potentials, including infinite periodic sums, with efficient approximation. ComFormer \citep{Yan2024ComFormer} builds SE(3)-invariant and equivariant crystal graphs that are complete, ensuring that geometrically distinct crystals map to distinct graphs. Crystalformer \citep{Taniai2024Crystalformer} interprets attention over an infinitely repeating cell as a neural potential summation, and CartNet \citep{Sole2025CartNet} uses Cartesian encodings to predict anisotropic quantities. CrystalFramer \citep{Ito2025CrystalFramer} replaces the fixed coordinate frames of such models with dynamic, task-adaptive frames built into Crystalformer. WyFormer \citep{Kazeev2025Wyckoff} takes a different route: a transformer over space-group and Wyckoff-position tokens that needs no atomic coordinates, which suits generated or partially specified structures. On the standard JARVIS and Materials Project tasks these models report errors below ALIGNN, though margins are often within the spread produced by random seeds and splits.

\subsection{Equivariant networks}
Equivariant networks carry geometric tensors (vectors, higher-rank spherical-harmonic features) through the network so that outputs rotate consistently with inputs. Directional message passing in DimeNet and GemNet \citep{Gasteiger2020DimeNet,Gasteiger2021GemNet} and the vector features of PaiNN \citep{Schutt2021PaiNN} were early examples. The e3nn library \citep{Geiger2022e3nn} made $E(3)$-equivariant convolutions practical, enabling NequIP \citep{Batzner2022NequIP}, the strictly local Allegro \citep{Musaelian2023Allegro}, and MACE \citep{Batatia2022MACE}, which constructs many-body messages efficiently through higher-order tensor products. EquiformerV2 \citep{Liao2024EquiformerV2} and eSEN \citep{Fu2025eSEN} scale equivariant attention and smooth message passing to very large training sets. Kaba and Ravanbakhsh \citep{Kaba2022Equivariant} studied equivariance to crystal space-group symmetries specifically. For scalar property prediction from relaxed structures, invariant models remain competitive; equivariance matters most for forces, tensors, and data efficiency.

\subsection{Physics-informed models}\label{sec:physics}
A model that is accurate inside its training distribution can still violate physics outside it, for example by letting the interaction between separated ions decay too quickly or by producing a free energy that is not thermodynamically consistent. Physics-informed models build known physics into the representation, the architecture, the loss, or the functional form, so that the correct behavior holds where no training data constrain it \citep{Karpatne2017Theory}. Quantum-mechanics-based machine learning (QML) states this aim most explicitly: it combines the numerical efficiency of statistical surrogate models with an ab initio view of matter, reflecting the underlying physics rigorously in order to reach universality and transferability across chemical compound space \citep{Huang2021QML}. Four routes can be distinguished.

\paragraph{Long-range physics in the architecture.} Message-passing networks truncate interactions at a cutoff, which fails for charge transfer, polar surfaces, and interfaces. Charge-equilibration networks predict environment-dependent electronegativities and solve for the global charge distribution: CENT, trained only on CaF$_2$ clusters, reproduced bulk, high-pressure, surface, and phonon properties of the crystal \citep{Faraji2017Transferability}; fourth-generation neural network potentials describe the long-range charge transfer that local models miss \citep{Ko2021Fourth}; and a variational formulation can be trained with or without charge labels \citep{Shaidu2024Variational}. DPLR adds the electrostatics of predicted Wannier centroids to the Deep Potential model and extrapolates to systems larger than those used in training \citep{Zhang2022DPLR}. LODE builds equivariant long-distance descriptors with the asymptotics of the electrostatic potential \citep{Grisafi2019LODE}, and Latent Ewald Summation learns a hidden charge-like variable to which an Ewald sum is applied \citep{Cheng2025Latent}; physically meaningful charges, multipoles, and Born effective charges emerge from it without charge labels \citep{King2025Charges}. For graph networks, Ewald message passing adds a Fourier-space term whose gains concentrate on structures with large long-range energy contributions \citep{Kosmala2023Ewald}, and ReciNet learns a Fourier-series representation over reciprocal lattice vectors for crystal property prediction \citep{Nie2025ReciNet}.

\paragraph{Physical functional forms with learned parameters.} Hybrid models let a network predict the parameters of an established physical model rather than the target itself. The physically informed neural network potential predicts the parameters of an analytical bond-order potential, motivated explicitly by the poor transferability of purely mathematical potentials \citep{Pun2019Physically}. Orbital-interaction features play a similar role in the orbital graph network OGCNN \citep{Karamad2020Orbital}. Supplying low-fidelity physics as an input, such as PBE gaps for predicting experimental band gaps \citep{Chen2021MultiFidelity}, is the data-level counterpart and is treated as multi-fidelity and $\Delta$-learning in Section~\ref{sec:smalldata}.

\paragraph{Constraints and physical supervision in the loss.} Integrable networks are trained on derivative data and integrated analytically, which guarantees a thermodynamically consistent free energy \citep{Teichert2019Integrable}. Supervision can also target physical derivatives directly: phonon fine-tuning matches a potential's energy Hessian to DFT force constants and improves vibrational properties of universal potentials \citep{Koker2026PFT}. Training a static-structure predictor of ionic transport with molecular-dynamics trajectories supplies dynamical information that the structure alone does not contain \citep{Kim2026Teaching}.

\paragraph{Physical descriptors and formulas.} Symbolic regression (Section~\ref{sec:symbolic}) yields models that are physical by construction, such as the SISSO descriptor for the Gibbs energy of inorganic compounds \citep{Bartel2018Gibbs} and the perovskite tolerance factor \citep{Bartel2019New}, which retained 91\% accuracy on more than 1000 experimentally realized perovskites outside its training set.

\paragraph{Does physics improve OOD generalization?} The evidence is mostly qualitative. Many of the papers above report better transfer to larger systems, other phases, or configurations far from the training data, but few test on the OOD splits of Section~\ref{sec:ood}, and the comparison is usually with a local model of the same family rather than the strongest available baseline. Muckley et al.\ \citep{Muckley2023Interpretable} found that on extrapolation tasks across scientific datasets, simple interpretable models performed on average as well as black-box models, suggesting that restricting the hypothesis space can matter as much as adding capacity. Section~\ref{sec:ood} returns to physics-informed design as a way to improve OOD performance, and Section~\ref{sec:smalldata} to its role in reducing the amount of labeled data needed.

\subsection{Universal interatomic potentials}\label{sec:umlip}
A universal interatomic potential predicts energies, forces, and stresses for arbitrary compositions and can therefore relax a candidate structure and evaluate its energy in one model. M3GNet \citep{Chen2022M3GNet} and CHGNet \citep{Deng2023Mptrj} were trained on Materials Project relaxation trajectories \citep{Deng2023Mptrj}; PFP \citep{Takamoto2022PFP} on a proprietary dataset; ALIGNN-FF \citep{Choudhary2023ALIGNNFF} on JARVIS. MACE-MP-0 \citep{Batatia2023MACEMP0} demonstrated that a single equivariant model could run stable molecular dynamics across a broad range of chemistries. GNoME \citep{Merchant2023Gnome} used active learning with GNN energy predictors to discover hundreds of thousands of stable structures. SevenNet \citep{Park2024SevenNet}, MatterSim \citep{Yang2024MatterSim}, Orb \citep{Neumann2024Orb}, GRACE \citep{Bochkarev2024GRACE}, DPA-2 and DPA-3 \citep{Zhang2024DPA2,Zhang2025DPA3}, the OMat24-trained EquiformerV2 and eSEN models \citep{BarrosoLuque2024Omat24,Fu2025eSEN}, and UMA \citep{Wood2025UMA} followed, with progressively larger datasets and model capacity. JMP \citep{Shoghi2024JMP} pretrained jointly on molecules, catalysts, and materials and fine-tuned for property tasks; MatterTune \citep{Kong2025MatterTune} provides a common interface for fine-tuning several of these models on downstream properties. Adapting these large models efficiently is an active topic at machine-learning venues: ELoRA is a low-rank adaptation that preserves equivariance \citep{Wang2025ELoRA}, sparsity-promoting fine-tuning updates only a selected subset of parameters and matches or surpasses full fine-tuning \citep{Cho2026Sparsity}, and Hessian distillation compresses a foundation model into a fast specialized student \citep{Amin2025Distilling}. Their learned embeddings can also be used without any fine-tuning (Section~\ref{sec:foundation}).

These models have changed what ``property prediction'' means for stability-related targets: rather than regressing formation energy from a given relaxed structure, a uMLIP relaxes an unrelaxed candidate and returns its energy, which is the protocol Matbench Discovery tests \citep{Riebesell2025Matbenchdiscovery}. Systematic evaluation has revealed weaknesses that energy and force errors conceal: uMLIPs systematically soften the potential-energy surface, underestimating phonon frequencies and surface energies \citep{Deng2025Softening}; phonon accuracy varies widely between models with similar energy errors \citep{Loew2025Phonons}; and force accuracy alone is a poor predictor of molecular-dynamics reliability \citep{Fu2023ForcesNotEnough}. MLIP Arena \citep{Chiang2025Mliparena} was created to test such physical-consistency properties directly.

\subsection{Non-scalar targets}
Tensor properties require equivariant outputs. Symmetry-adapted Gaussian-process regression \citep{Grisafi2018Tensor} established the approach; MatTen \citep{Wen2024MatTen} predicts full elastic tensors with an equivariant network, GMTNet \citep{Yan2024GMTNet} handles general material tensors with space-group constraints, GoeCTP \citep{Yan2024Canonical} achieves equivariance cheaply by canonicalizing orientation, and equivariant attention networks target piezoelectric tensors \citep{Zhang2025Piezo}. Spectral and functional targets include the electronic density of states (Mat2Spec \citep{Kong2022MatDOS}; a prompt-guided multimodal transformer \citep{Lee2023Density}; structure-aware decoding with physical constraints \citep{Wang2026Deep}), phonon densities of states \citep{Chen2021PhononDOS}, and full phonon band structures through virtual-node GNNs \citep{Okabe2024VVN}. The electron density is a field rather than a vector of numbers; InfGCN treats its prediction as equivariant operator learning \citep{Cheng2023Graphon}, and ELECTRAFI reconstructs periodic charge densities from anisotropic Gaussians whose plane-wave coefficients are evaluated analytically \citep{Elsborg2026Global}. Uncertainty for tensor targets requires a full covariance that is itself equivariant and positive definite, which has now been constructed for rank-2 tensors \citep{Liu2026Equivariant}. At the most fundamental level, DeepH and its successors \citep{Li2022DeepH,Gong2023DeepHE3,Wang2024DeepHUni} and HamGNN \citep{Zhong2023HamGNN} predict the DFT Hamiltonian matrix itself, from which band structures and many derived properties follow; PhiSNet is a molecular precursor \citep{Unke2021SEequivariant}.

\begin{table}[!tbp]
\centering\small
\caption{Representative model families for crystal property prediction. ``Inv.''\ and ``Eq.''\ denote rotation-invariant and rotation-equivariant internal features.}
\label{tab:models}
\begin{tabularx}{\linewidth}{P{30mm}P{26mm}P{12mm}Y}
\toprule
Family & Examples & Features & Typical use \\
\midrule
Descriptor + classical ML & Magpie+RF, SOAP+KRR, MODNet, SISSO & Inv. & Small data, interpretability, composition-only screening \\
Composition networks & ElemNet, Roost, CrabNet & -- & Structure-unknown screening, experimental data \\
Invariant GNNs & CGCNN, MEGNet, ALIGNN, coGN & Inv. & Scalar properties of relaxed structures \\
Transformers & Matformer, PotNet, ComFormer, Crystalformer & Inv./Eq. & Scalar and tensor properties; long-range interactions \\
Equivariant MLIPs & NequIP, Allegro, MACE, eSEN & Eq. & Forces, tensors, molecular dynamics \\
Universal potentials & CHGNet, MACE-MP-0, Orb, UMA, DPA-3 & Eq./Inv. & Relaxation + stability; frozen or fine-tuned features \\
Language models & LLM-Prop, MatSciBERT, fine-tuned LLMs & -- & Text-described inputs, low-data regression \\
Symbolic regression & SISSO, tolerance factor, LLM-Feynman & -- & Interpretable formulas from tens to hundreds of labels \\
Physics-informed models & 4G-HDNNP, LES, Ewald MP, PINN potentials & Inv./Eq. & Long-range interactions, transfer beyond training data \\
Semi-supervised and PU & TSDNN, SynthNN, SynCoTrain & Inv. & Unlabeled pools; synthesizability without negatives \\
Self-supervised foundation & MMPT, CrysLDNet, MultiMat, HackNIP & Inv./Eq. & Pretrained representations for low-data fine-tuning \\
\bottomrule
\end{tabularx}
\end{table}

\subsection{Semi-supervised and positive--unlabeled learning}\label{sec:semisup}
For most properties, labeled examples cover only a small fraction of the compositions and structures that are available, and for some properties reliable negative labels do not exist at all. Semi-supervised learning uses the unlabeled pool during training itself, rather than only for pretraining as in Section~\ref{sec:representation}. In the teacher--student dual neural network TSDNN \citep{Gleaves2023TSDNN}, a teacher assigns pseudo-labels to unlabeled samples and is updated according to the performance of a student trained on them; it improved stability classification based on formation energy and synthesizability prediction over purely supervised baselines.

Synthesizability is the clearest case of a property without negatives. Synthesized materials recorded in databases such as the ICSD form a positive class, but a hypothetical material that is absent may be unsynthesizable or simply not yet attempted, and failed syntheses are rarely published. Positive--unlabeled (PU) learning treats such materials as unlabeled rather than negative. Jang et al.\ \citep{Jang2020PUSynth} trained graph networks by PU learning to score the synthesizability of crystal structures and later extended semi-supervised synthesizability prediction to stoichiometry alone, for compositions whose structures are unknown \citep{Jang2024StoichSynth}. Contrastive PU learning has been proposed to learn better representations of the unlabeled class \citep{Sun2025ContrastivePU}. SynCoTrain \citep{Amariamir2024SynCoTrain} co-trains two complementary graph networks, SchNet and ALIGNN, that exchange predictions to reduce the bias of a single classifier. SynthNN \citep{Antoniuk2023SynthNN} learns from the compositions of all known inorganic materials; it identified synthesizable materials with seven times the precision of DFT formation energies and, in a head-to-head discovery task, outperformed 20 expert materials scientists. Davariashtiyani et al.\ \citep{Davariashtiyani2021SynthImages} instead represented crystals as three-dimensional color-coded images and trained a convolutional classifier to separate synthesizable crystals from generated crystal anomalies.

These models matter for screening because thermodynamic stability is an imperfect proxy for synthesizability: many metastable compounds are made, and many structures predicted to lie on the convex hull are not, so synthesizability classifiers are increasingly used beside energy-above-hull filters (Figure~\ref{fig:applications}). Their evaluation is difficult for the same reason that motivates them. Without true negatives, precision cannot be measured directly, so PU models are typically assessed by recall on held-out positives and by the fraction of unlabeled materials predicted positive, which depends on the assumed class prior. A synthesizability score also inherits the biases of the literature it is trained on, including the chemistries, synthesis methods, and decades that dominate the ICSD.

\subsection{Explainability of deep models}\label{sec:xai}
Symbolic regression produces models that are interpretable by construction (Section~\ref{sec:symbolic}). Most accurate property models are not, and explanation methods are applied after training to ask which inputs drive a prediction \citep{Zhong2022XAIReview}. For descriptor models, feature attribution such as SHAP ranks descriptors by their contribution. For neural networks, CrysXPP pairs a pretrained crystal-graph autoencoder with a learned feature selector that makes its predictions interpretable \citep{Das2022CrysXPP}.

The most careful studies show that explanations depend on the model as much as on the material. Atom-centered contributions to a predicted energy are not uniquely defined and shift with the training data and architecture \citep{Chong2023LocalRobustness}. Two equally accurate networks predicting magnetic anisotropy learned only partly overlapping dependencies; their shared SHAP features matched spin--orbit pathways from perturbation theory, yet controlled perturbations showed that similar attributions did not imply the same functional dependence \citep{Topolnicki2026MAEExplain}. Across machine learning more broadly, popular explainers often disagree about the same prediction \citep{Krishna2022Disagreement}, and on imbalanced materials data standard metrics and confidence scores can mislead \citep{Kailkhura2019ReliableXAI}. Attributions are therefore best treated as hypotheses rather than causal claims. They become credible when they agree across models and random seeds and are confirmed by targeted perturbations, physical theory, or experiment.

\subsection{Uncertainty quantification in property models}\label{sec:uq}
A property model that reports an uncertainty with each prediction can be used for screening, active learning, and deciding which predictions need DFT verification (Figure~\ref{fig:applications}). Uncertainty quantification (UQ) is now part of model design rather than an add-on \citep{Dai2024UQReview}. This subsection reviews the methods; Section~\ref{sec:uq-ood} examines how they behave under distribution shift. Benchmarks of UQ for crystal property models evaluate accuracy, calibration, sharpness, and dispersion together \citep{Tran2020UQ,Varivoda2023UQ,Tan2026Matuq}.

\paragraph{Ensembles and dropout.} Deep ensembles, which train several networks from different initializations or bootstrap samples, are the default and are usually the most robust \citep{Janet2019UQ,Tan2023SingleModelUQ}, but they multiply training and inference cost. Monte Carlo dropout is cheaper, and dropout potentials propagate uncertainty to stresses and phonons \citep{Wen2020DUNN}. Shallow ensembles of output heads on a shared backbone recover much of the benefit of full ensembles at low overhead \citep{Kellner2024ShallowEnsembles}; for universal potentials, ensembles of fine-tuned readouts estimate epistemic uncertainty \citep{Bilbrey2025ReadoutEnsemble}, and disagreement among different pretrained universal potentials tracks the true error across chemistries \citep{Liu2025HeterogeneousEnsemble}.

\paragraph{Single-model methods.} Several methods obtain an uncertainty from one network. Evidential regression predicts the parameters of a higher-order distribution in a single pass \citep{Soleimany2021Evidential}; it gave competitively trustworthy uncertainty at low cost for adsorption energies \citep{Gruich2023Trust} and, as an evidential interatomic potential, outperformed other UQ methods without loss of accuracy \citep{Xu2025EvidentialIP}. Mean--variance and quantile models predict an aleatoric uncertainty directly, and on 12 JARVIS properties directly learning prediction intervals was slightly preferable to quantile losses and Gaussian processes \citep{Tavazza2021Uncertainty}; quantile regression also complements readout ensembles by separating aleatoric from epistemic uncertainty \citep{Bilbrey2025ReadoutEnsemble}. Gaussian-process heads on graph-network features give principled variances and doubled the rate of improvement in entropy-based active learning \citep{Allotey2021Entropy}. Distances and densities in the learned feature space are the cheapest option: single-model latent-space uncertainty matched deep ensembles at an order of magnitude lower cost \citep{Zhu2023FastUncertainty}, last-layer prediction rigidity gives post-hoc uncertainties for any pretrained regressor without retraining \citep{Bigi2024PredictionRigidity}, and a calibrated Mahalanobis extrapolation grade built into GRACE foundation potentials detects structural and chemical extrapolation at percent-level cost \citep{Lysogorskiy2026CALM}.

\paragraph{Calibration and conformal prediction.} Raw uncertainties from all of these methods are usually miscalibrated, so recalibration on held-out data is essential before they are used for decisions \citep{Palmer2022Calibration,Gruich2023Trust}. Conformal prediction provides distribution-free coverage: combined with latent distances it gives calibrated and sharp intervals for force-field energies under independent and identically distributed data \citep{Hu2022Conformal}, and learned, environment-dependent quantile functions on top of MACE-MP-0 substantially improve the correlation between uncertainty and error and transfer across exchange--correlation functionals \citep{Ho2026FlexibleCalibration}.

\paragraph{Assessment.} No single method is consistently best calibrated, and cheap alternatives, including shallow and readout ensembles, latent-distance grades, prediction rigidity, and single-pass evidential heads, now roughly match deep ensembles at little extra cost; full ensembles remain most valuable where model diversity matters. The main weakness appears out of distribution: calibration fitted on in-distribution data transfers inconsistently, ensemble uncertainty can plateau or even fall as the error rises \citep{Kurniawan2026Ensembles}, and in active learning on out-of-domain data calibrated uncertainty often performed no better than random sampling \citep{Dale2026ActiveLearning}. Feature-space distance or density signals \citep{Schultz2025Applicability,Li2023Robustness} therefore complement variance-based uncertainty for detecting when a prediction should not be trusted.

\subsection{Language models as property predictors}
Fine-tuned general LLMs can perform property regression and classification from text-formatted inputs, and Jablonka et al.\ \citep{Jablonka2024Predictive} found that a fine-tuned GPT-3 matched conventional models in low-data chemistry and materials tasks. Specialized approaches fine-tune on CIF or description text \citep{Rubungo2025Llmprop,Liu2025Elasticllm}, concatenate LLM and GNN embeddings \citep{Li2025Hybridllmgnn}, or use CIF-generating models such as CrystaLLM and fine-tuned LLaMA \citep{Antunes2024Crystallm,Gruver2024Finetuned} whose internal representations can be probed for properties. A recent survey reviews foundation models, LLM agents, datasets, and tools for materials science, including their use for property prediction \citep{Van2026Survey}. LLM4Mat-Bench \citep{Rubungo2025Llm4matbench} found that general-purpose LLMs prompted zero- or few-shot remain far less accurate than task-specific models, while fine-tuned text models can be competitive on some properties.
\subsection{Multimodal property prediction}\label{sec:multimodal}
A material can be described in many ways besides its composition and crystal graph: by a text description, a diffraction pattern or spectrum, its electronic charge density or density of states, images, or the conditions under which it was made. Multimodal models combine two or more of these, either to improve property prediction or to make one modality useful when another is missing. MultiMat is representative \citep{Moro2025MultiMat}: it aligns crystal structure, density of states, charge density, and machine-generated text for about 154,000 Materials Project materials in a shared latent space, and its pretrained structure encoder improves downstream property prediction and enables screening by similarity to a target in another modality (Section~\ref{sec:foundation} discusses this and other contrastive models).

\paragraph{Structure and text.} The most common pairing combines a crystal graph with a text description, usually generated by Robocrystallographer. Early fusion models concatenate graph and text embeddings \citep{Das2023Crysmmnet,Li2025Hybridllmgnn}, and later ones fuse them by cross-attention \citep{Lee2025Cast}. Text helps most when it shapes the structure encoder rather than being appended to its output: SAGE-Net uses crystallographic text to gate graph message passing and gave the lowest error on 8 of 10 JARVIS-DFT targets across several backbones \citep{Zhang2026SAGENet}. Knowledge can also flow between modalities: transferring structural information to composition-only models, by pretraining on multimodal embeddings or by generating structures, reached state-of-the-art results on 25 of 32 composition-based tasks \citep{Rubtsov2025CrossModal}. Language models with structural encoders bridge to conversational use: MatterChat aligns a pretrained interatomic potential with a language model \citep{Tang2025MatterChat}, and graph--text models align language models with graph embeddings for adsorption energies \citep{Ock2024GraphAssisted}.

\paragraph{Spectra, diffraction, and electronic structure.} Measured or simulated spectra carry information that the idealized structure lacks. Combining XANES spectra with pair distribution functions for transition-metal oxides showed that XANES alone usually outperforms PDFs even for structural targets, and dominates when both are combined \citep{NaNarong2025XANESPDF}. Contrastive matching of structures with diffraction patterns learns similarity without labels \citep{Suzuki2022SSL}. Electronic charge densities are a physically complete input: compressed by a three-dimensional autoencoder and combined with composition descriptors, they predict elastic moduli and formation energies with $R^2$ up to 0.96 \citep{Kumar2026ChargeDensity} (see also Section~\ref{sec:features} on charge density as a single descriptor).

\paragraph{Assessment.} The controlled evidence available suggests that one modality usually carries most of the signal \citep{NaNarong2025XANESPDF}, and a benchmark of vision-language models on chemistry and materials tasks found that they synthesize information across modalities poorly \citep{Alampara2025Multimodal}. Electronic-structure and spectral modalities give the clearest gains, mostly where structure alone is insufficient, while text gives smaller and less consistent gains unless it is built into the structure encoder. Reviews note that processing, microstructure, and characterization data, the modalities that matter most for real materials, remain weakly integrated, with most evidence concentrated in composition and idealized structure \citep{Babu2026InverseDesignReview}.

\subsection{Self-supervised foundation models for property prediction}\label{sec:foundation}
Universal interatomic potentials are foundation models pretrained with labels, namely DFT energies and forces. A second line of work pursues the idea behind foundation models in language and vision: pretrain on very large collections of unlabeled or cheaply labeled structures with a self-supervised objective, then fine-tune or probe the representation for properties \citep{Van2026Survey}. Section~\ref{sec:representation} introduced the early objectives; this subsection reviews larger-scale models and the evidence on whether they deliver.

\paragraph{Masking and denoising.} Masked reconstruction is the crystal analogue of masked language modeling. MMPT applies complementary masks to crystal representations, pretrained on 817k OQMD structures, and reported the best results on eight benchmarks \citep{Yu2023MMPT}. CrysGNN pretrains a crystal graph network on unlabeled structures and distils its knowledge into downstream property predictors, improving several existing models \citep{Das2023CrysGNN}. DPF combines masked atom types with denoising of atomic positions and lattice on about 380k crystals \citep{Shen2025DPF}. In a comparison with matched backbone and data, self-conditioned coordinate denoising outperformed other self-supervised objectives and approached supervised force--energy pretraining \citep{Perez2026SCD}. Supervised pretraining with surrogate labels, using available class information even when it is unrelated to the downstream properties, combined with a graph augmentation that injects noise without deforming the structure, improved fine-tuned MAE by 2--6.7\% across six property tasks over self-supervised baselines \citep{Rahman2025Supervised}.

\paragraph{Generative pretraining.} Diffusion models trained to generate crystals learn representations that transfer to properties. CrysDiff pretrains by symmetry-aware diffusion reconstruction \citep{Song2024CrysDiff}, and CrysLDNet pretrains a variational autoencoder and latent diffusion model on 380k GNoME crystals, deduplicated against the test sets, improving average MAE by about 4--5\% over a strong transformer baseline on JARVIS and Materials Project tasks \citep{Mukherjee2026CrysLDNet}. Generated structures can also be used directly as synthetic training data, which helps in extremely data-scarce settings \citep{Li2025MatWheel}.

\paragraph{Multimodal contrastive pretraining.} MultiMat aligns crystal structure, density of states, charge density, and text for about 154k Materials Project materials and improves elastic-property and band-gap prediction \citep{Moro2025MultiMat}; MatBind adds powder diffraction to a shared four-modality embedding that supports zero-shot cross-modal retrieval \citep{Yang2026MatBind}. Structure--text models align crystals with paper titles (CLaSP, 406k COD structures) \citep{Suzuki2025CLaSP} or with synthetic descriptions written by a language model (CLaC) \citep{Park2026CLaC}; so far these mainly enable retrieval and zero-shot screening rather than more accurate regression.

\paragraph{Force-field pretraining as a foundation.} The embeddings of universal potentials are themselves strong general-purpose representations (Section~\ref{sec:representation}). HackNIP feeds frozen ORB, EquiformerV2, or MACE embeddings to a shallow model and ranks near the top of Matbench; with about $10^4$ labels it matched or beat full fine-tuning of ORB on four of five tasks \citep{Kim2026HackNIP}. Even cheap structural fingerprints can serve as pretraining targets, improving average MAE by 15--17\% across 11 datasets without any DFT labels \citep{Jia2025Fingerprints}.

\paragraph{Scaling.} Trikha et al.\ \citep{Trikha2025Scaling} fitted empirical scaling laws in data, model size ($10^2$--$10^9$ parameters), and compute for transformer and EquiformerV2 models of energies and forces; a similar study covers graph networks \citep{Li2025Scaling}. These studies concern supervised energy targets. No comparable study yet shows how downstream property accuracy scales with the amount of unlabeled crystal data.

\paragraph{Assessment.} Self-supervised pretraining on crystals gives consistent but modest gains, typically a few percent to about 15\% in MAE, and the gains are largest when labels are scarce. Pretraining sets remain at $10^5$--$10^6$ structures, far below the scale of language corpora, and the best-controlled comparisons suggest that supervised energy and force pretraining, or self-supervised objectives that approximate it, are at least as effective as masking or contrastive objectives, with frozen uMLIP embeddings a hard baseline up to about $10^4$ labels. Reported gains are difficult to compare because benchmarks, splits, and from-scratch baselines differ between papers, and few papers deduplicate pretraining data against test sets. Pretraining therefore clearly helps in the small-data regime (Section~\ref{sec:smalldata}), but a general-purpose self-supervised crystal foundation model, whose representations transfer across properties in the way language-model representations transfer across text tasks, has not yet been demonstrated.

\section{Major application areas}\label{sec:application-areas}
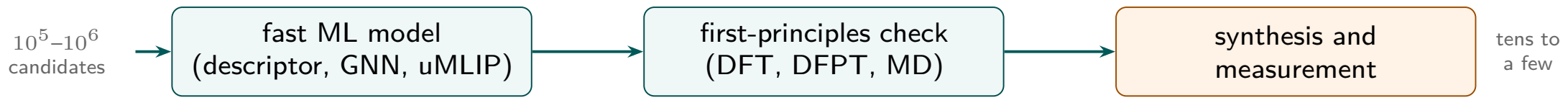
\begin{figure}[!tbp]
\centering
\resizebox{\linewidth}{!}{\begin{tikzpicture}[x=1mm,y=1mm,font=\sffamily\scriptsize,
hdr/.style={font=\sffamily\footnotesize\bfseries,anchor=west},
area/.style={draw=#1!60!black,rounded corners=2pt,fill=#1!12,minimum width=30mm,minimum height=11mm,anchor=north west,align=center,font=\sffamily\scriptsize\bfseries,text width=27mm},
cellt/.style={anchor=north west,align=left,font=\sffamily\tiny,text width=#1},
arr/.style={-{Stealth[length=1.6mm]},thick,draw=teal!70!black},
flowstep/.style={draw=teal!60!black,rounded corners=3pt,fill=teal!6,minimum height=9mm,align=center,font=\sffamily\scriptsize,text width=34mm}]
\node[hdr] at (0,100) {Area};
\node[hdr] at (33,100) {Why it is hard};
\node[hdr] at (80,100) {What ML predicts instead};
\node[hdr] at (130,100) {Representative outcome};
\draw[black!40] (0,96.5)--(176,96.5);
\foreach \k/\col/\name/\hard/\what/\res in {
 0/orange/{Magnetic\\properties}/{order set by exchange paths and symmetry; few experimental $T_C$}/{ordering classes from structure; spin-aware potentials (mMTP, magnetic ACE, SpinGNN)}/{LLM-extracted NEMAD (67,573 entries): ordering 90\%, $T_C$/$T_N$ MAE 56/38~K},
 1/violet/{Superconducting\\properties}/{$T_c$ needs the Eliashberg function $\alpha^2F(\omega)$ from costly electron--phonon calculations}/{$\alpha^2F$, $\lambda$, $\omega_{\log}$ from structure (BETE-NET, BEE-NET); ELF bonding descriptors for hydrides}/{1.3M candidates $\rightarrow$ 741 with DFT $T_c>5$~K; two synthesized and confirmed},
 2/red/{Thermal\\conductivity}/{third- and fourth-order force constants; $\kappa_L$ spans orders of magnitude}/{force constants from (universal) MLIPs + BTE/Wigner, judged by $\kappa_{\mathrm{SRME}}$; descriptors and GNNs for screening}/{record-low measured $\kappa$: CsAg$_2$I$_3$ 0.15--0.16 and CsTlI$_4$ 0.14~W/mK},
 3/brown/{Thermoelectric\\properties}/{$ZT$ couples $S$, $\sigma$, $\kappa$; constant-relaxation-time labels miss scattering}/{electronic-structure descriptors (Fermi-surface complexity); classifiers trained with explicit scattering}/{JARVIS screen of 36k 3D + 900 2D materials},
 4/blue/{Electronic and\\optoelectronic}/{PBE underestimates gaps; defects control conductivity and lifetimes}/{corrections to PBE (HSE, GW); defect formation energies and transition levels}/{14 lead-free perovskite absorbers from 15,659 compositions},
 5/teal/{Ionic\\conductivity}/{$\sigma$ depends exponentially on the barrier; few hundred measured values}/{migration barriers; diffusivity from MLIP molecular dynamics; structure-based classifiers}/{MACE matched DFT-MD on 21 electrolytes at $>$350$\times$ speed; 27 solid-acid proton conductors},
 6/magenta/{Dielectric and\\piezoelectric}/{full tensors; ionic part depends on Born charges and soft phonons}/{equivariant tensors; Born charges + MLIP phonons; field-dependent potentials}/{31 new high-$\kappa$ oxides from $>$8000 candidates}} {
  \pgfmathsetmacro\yt{95-12.5*\k}
  \node[area=\col] at (0,\yt) {\name};
  \node[cellt=44mm] at (33,\yt) {\hard};
  \node[cellt=47mm] at (80,\yt) {\what};
  \node[cellt=45mm] at (130,\yt) {\res};
  \draw[black!15] (0,\yt-12)--(176,\yt-12);
}
\node[font=\sffamily\footnotesize\bfseries,anchor=west] at (0,0) {Common pattern};
\node[flowstep] (s1) at (42,-9) {fast ML model\\(descriptor, GNN, uMLIP)};
\node[flowstep] (s2) at (90,-9) {first-principles check\\(DFT, DFPT, MD)};
\node[flowstep,fill=orange!10,draw=orange!60!black] (s3) at (138,-9) {synthesis and\\measurement};
\node[font=\sffamily\tiny,text=black!60,align=center] at (12,-9) {$10^5$--$10^6$\\candidates};
\draw[arr] (20,-9)--(s1.west); \draw[arr] (s1)--(s2); \draw[arr] (s2)--(s3);
\node[font=\sffamily\tiny,text=black!60,align=center,anchor=west] at (157,-9) {tens to\\a few};
\end{tikzpicture}}
\caption{Major application areas at a glance. For each property, why it is hard to learn, what machine learning predicts instead of the property itself, and a representative outcome: magnetic ordering and transition temperatures from an LLM-extracted database \citep{Itani2025NEMAD}; superconductors from predicted Eliashberg functions, with two compounds synthesized and confirmed \citep{Gibson2026BEENet}; lattice thermal conductivity from machine-learned force constants assessed by the $\kappa_{\mathrm{SRME}}$ metric \citep{Pota2026Foundation,Riebesell2025Matbenchdiscovery} and record-low measured conductivities \citep{Shen2025UltralowDescriptor,Cheng2026Insulation}; thermoelectric screening \citep{Choudhary2020JARVISTE}; lead-free perovskite absorbers from accurate band-gap models \citep{Wang2024BandGapDescriptor}; ionic conductivity from universal-potential molecular dynamics and proton-conductor screening \citep{ShaabanKabakibo2026MDComparison,Hanseroth2026SolidAcid}; and high-$\kappa$ dielectrics from factorized Born charges and phonons \citep{Takigawa2026Ionic}. Across areas, fast models select candidates for first-principles verification and, increasingly, synthesis.}
\label{fig:overview-applications}
\end{figure}
The model families of Section~\ref{sec:models} are general, but for many technologically important properties the most successful approaches combine them with property-specific physics, data, and screening workflows. This section reviews seven such areas: magnetic, superconducting, thermal, thermoelectric, electronic and optoelectronic, ionic-transport, and dielectric and piezoelectric properties. Figure~\ref{fig:overview-applications} summarizes, for each area, why the property is hard to learn, what machine learning predicts instead, and a representative outcome. Two themes recur across them. First, predicting the physical ingredients of a property---the Eliashberg spectral function, force constants, migration barriers, or Born effective charges---and deriving the property from them generalizes better than regressing the property directly. Second, the most convincing results come from screening funnels in which fast models select candidates for first-principles verification, several of which have produced experimentally confirmed materials. Each subsection is necessarily selective, focusing on how the models of Section~\ref{sec:models} are adapted to the property; readers who need deeper coverage of a particular area can consult dedicated reviews of magnetic and magnetocaloric materials \citep{Katsikas2021MagneticMLReview,Mo2025MCEReview}, superconductors \citep{Boeri2022Roadmap,Bai2024HydrideMLReview}, thermal transport \citep{Qian2021MLThermalReview,Luo2023MiniReview}, thermoelectrics \citep{Wang2019TEMLReview,Fu2025TEDefectReview}, optoelectronic and photovoltaic materials \citep{Shu2025Optoelectronic}, solid-state electrolytes \citep{Jain2026SSEReview}, and ferroelectrics \citep{Bai2026FerroMLMD}. Material families that this survey treats only briefly (Section~\ref{sec:outlook}), including alloys and high-entropy materials, glasses, polymers, and catalysts, are likewise covered by dedicated reviews \citep{Hart2021Mlalloys,Ravinder2021Glasschallenges,Chen2021Polymerinformatics,Esterhuizen2022Interpretablecatalysis}.

\subsection{Magnetic properties}\label{sec:magnetic}
Magnetic properties are among the hardest targets for property models. Magnetic order depends on exchange paths and symmetry rather than on composition alone, materials with the same composition can differ in magnetization by space group \citep{Katsikas2021MagneticMLReview}, and reliable experimental labels are scarce. An equivariant network that sees only atomic coordinates classifies ferromagnetic, antiferromagnetic, and non-magnetic order with 78\% accuracy \citep{Merker2022MagnetismClassifier}. Equivariant networks trained on experimental MAGNDATA structures now predict full collinear, noncollinear, and incommensurate magnetic structures \citep{Chotrattanapituk2026MSN}. For transition temperatures, composition-only models regress to the mean, over-predicting low and under-predicting high Curie temperatures \citep{Belot2023HighTC}. Larger datasets help: NEMAD, a database of 67,573 entries extracted from the literature by a language model, supports 90\% accuracy for ordering classification and mean absolute errors of 56~K and 38~K for Curie and N\'eel temperatures \citep{Itani2025NEMAD}.

Many magnetic models appear inside discovery studies rather than as stand-alone methods. Hard-magnet screens have usually been restricted to uniaxial crystal systems because the anisotropy constant $K_1$ is defined only there; a unified effective anisotropy constant valid for all seven crystal systems removes this restriction, allowing a two-stage classification--regression model to screen the Materials Project without symmetry prefiltering and a fine-tuned diffusion model to propose DFT-confirmed rare-earth-free candidates \citep{Kim2026HardMagnet}. For magnetocaloric refrigerants, physics-informed models built on DFT data map the design space of magnetocaloric high-entropy alloys at 40--60\% lower computational cost \citep{Cui2026MCEHEA}; a recent review summarizes the field \citep{Mo2025MCEReview}. For two-dimensional magnets, Curie temperatures are missing from most databases because they require exchange calculations followed by Monte Carlo simulation; an automated pipeline computed them for 786 materials and trained a model that extended the search to further high-Curie-point candidates \citep{Kabiraj2020Curie2D}.

Interatomic potentials need explicit spin degrees of freedom to describe magnetic phases. Spin-dependent symmetry functions reproduce the magnetically distorted structure and N\'eel temperature of MnO \citep{Eckhoff2021MagneticHDNNP}, magnetic moment tensor potentials and a noncollinear magnetic atomic cluster expansion describe several magnetic states of iron and their excitations \citep{Novikov2022mMTP,Rinaldi2024MagneticACE}, and SpinGNN runs spin--lattice dynamics of BiFeO$_3$ with more than a million atoms \citep{Yu2024SpinGNN}. These models work well but are built system by system. Most universal potentials treat magnetism only implicitly. Spin-aware foundation models and larger experiment-grounded datasets remain the main open needs.

\subsection{Superconducting properties}\label{sec:supercond}
Superconductivity is a demanding target, and the search for higher critical temperatures, including the routes to room-temperature superconductivity, has been charted in a community roadmap \citep{Boeri2022Roadmap}. The critical temperature $T_c$ of a conventional superconductor follows from the Eliashberg spectral function $\alpha^2F(\omega)$, which requires expensive electron--phonon calculations, and experimental datasets mix chemistries, mechanisms, and measurement conditions. Composition-only $T_c$ models trained on experimental databases extrapolate poorly to new families \citep{Meredig2018Extrapolation}, so recent work predicts the physical ingredients of $T_c$ from structure and derives $T_c$ from them. Choudhary and Garrity computed electron--phonon properties for 1058 materials, found 105 dynamically stable compounds with $T_c\geq5$~K, and showed that graph networks predict $T_c$ better when they first predict $\alpha^2F(\omega)$ \citep{Choudhary2022BCSScreening}, and symbolic regression on Eliashberg solutions yields a closed-form $T_c$ formula that corrects the systematic underestimation of the Allen--Dynes equation at high $T_c$ \citep{Xie2022EliashbergSR}. BETE-NET, a bootstrapped ensemble of equivariant graph networks trained with a tempering strategy on $\alpha^2F(\omega)$ for 818 dynamically stable materials, gives $T_c$ with a mean absolute error of 2.1~K when site-projected phonon densities of states are supplied as node attributes \citep{Gibson2025BETENet}. Its successor BEE-NET reaches 0.87~K relative to DFT Allen--Dynes values with a 99.4\% true-negative rate; within a pipeline that also uses elemental substitution and machine-learned interatomic potentials, it reduced 1.3 million candidates to 741 stable compounds with DFT-confirmed $T_c>5$~K, two of which were synthesized and confirmed to superconduct \citep{Gibson2026BEENet}.

Such models are now routinely combined with density-functional perturbation theory in large screens. A model trained on about 7000 electron--phonon calculations screened about 200,000 metals near the convex hull and, after DFPT verification, identified 541 compounds with $T_c$ above 10~K \citep{Cerqueira2024SamplingSC}. Structure-resolved experimental data remain small: 3DSC matches SuperCon entries to approximate crystal structures and shows that structural information improves $T_c$ prediction over composition alone \citep{Sommer2023ThreeDSC}, and SuperCon3D includes disordered structures with partial occupancy \citep{Chen2024Superconductivity}.

Hydrides have their own descriptors and screens \citep{Bai2024HydrideMLReview}. The networking value, derived from the topology of the electron localization function (ELF), was introduced on more than a hundred predicted hydrogen-based superconductors, where it correlated with $T_c$ better than earlier descriptors and, combined with the hydrogen fraction and the hydrogen contribution to the Fermi-level density of states, estimated $T_c$ to within about 60~K \citep{Belli2021NetworkingValue}. A search for ambient-pressure hydrides found about 50 compounds with $T_c$ above 20~K among more than 150,000 candidates, with the highest-$T_c$ candidates lying above the convex hull \citep{Cerqueira2024AmbientHydrides}. Pooling the electron--phonon data of machine-learning-assisted screens, more than 20,000 metals with $T_c$ estimated from the empirical McMillan--Allen--Dynes formula, shows the same pattern more generally: $\omega_{\log}$ rarely exceeds 1800~K, it trades off against the coupling constant $\lambda$, and compounds with higher predicted $T_c$ are increasingly unstable, making room-temperature conventional superconductivity at ambient pressure extremely unlikely; for the best candidate, Li$_2$AgH$_6$, a Gaussian approximation potential made the anharmonic phonon calculations affordable \citep{Gao2025MaxTc}. This trade-off between $T_c$ and stability means that for superconductors, as for other targets, synthesizability (Section~\ref{sec:semisup}) is becoming the main bottleneck rather than the prediction of the property itself.

\subsection{Thermal conductivity}\label{sec:thermal}
Lattice thermal conductivity $\kappa_L$ spans several orders of magnitude across crystals and is governed by third- and sometimes fourth-order force constants, so a single first-principles calculation can require hundreds to thousands of supercell calculations; computed datasets have therefore been small and experimental ones smaller still \citep{Qian2021MLThermalReview,Luo2023MiniReview}. Three routes have developed: direct regression of $\kappa_L$, interpretable descriptors and formulas, and machine-learned interatomic potentials that make the first-principles calculation itself affordable.

\paragraph{Direct regression and descriptors.} Early work combined machine learning with ab initio data to scan about 79,000 half-Heusler entries \citep{Carrete2014HalfHeusler} and used Bayesian optimization, seeded with $\kappa_L$ for 101 compounds, to find 221 very-low-$\kappa_L$ materials in a library of 54,779 \citep{Seko2015BayesianKappa}. With about 2700 computed values, CGCNN and random forests reached a mean absolute error below 0.15 in $\log\kappa$ and charted $\kappa_L$ for all ordered ICSD crystals \citep{Zhu2021ChartingKappa}, and a crystal attention network that predicts bonding descriptors correlated with $\kappa_L$ screened about 200,000 structures, after which DFT confirmed 106 stable compounds below 5~W/mK and 13 above 100~W/mK \citep{AlFahdi2025CATGNN}. Interpretable models trade accuracy for physical insight: SISSO with sensitivity analysis built an analytic model from only 75 experimental values and found 80 ultra-insulators among 732 materials \citep{Purcell2023SISSO}. Larger datasets are now appearing: the Phonix database of anharmonic phonon calculations covers more than 6500 compounds, and graph-network accuracy on it keeps improving with training-set size \citep{Ohnishi2026Phonix}. A benchmark of 15 surrogates on Phonix under random, space-group-disjoint, and out-of-distribution splits found models built on pretrained-MLIP embeddings best for interpolation, with robustness out of distribution depending on architecture \citep{Wang2026Surrogates}.

\paragraph{Machine-learned interatomic potentials.} The alternative is to keep the physics, solving the Boltzmann transport equation or its Wigner generalization, and replace DFT with a machine-learned potential for the force constants. Moment tensor potentials trained on a few hundred DFT calculations reproduce full-DFT ShengBTE results for several bulk and two-dimensional materials \citep{Mortazavi2021MTPShengBTE}. Universal potentials raise the question of zero-shot accuracy. P\'ota et al.\ defined the symmetric relative mean error (SRME) of per-phonon Wigner conductivity contributions on 103 solids, which became the $\kappa_{\mathrm{SRME}}$ metric of Matbench Discovery \citep{Riebesell2025Matbenchdiscovery}; zero-shot uMLIPs showed sizeable errors, but fine-tuning MACE on three DFT frames brought $\kappa$ for LiBr within 2\% of DFT \citep{Pota2026Foundation}. The systematic softening of uMLIPs \citep{Deng2025Softening} is one cause of such errors. Models designed for smooth and expressive potential-energy surfaces, such as eSEN, target exactly these physical-property tests \citep{Fu2025eSEN}.

\paragraph{Discovery.} The strongest results combine both routes. A descriptor using only the number of atoms in the primitive cell and the sound velocity, together with uMLIP workflows, screened more than 25,000 materials and led to an experimental record-low conductivity of 0.15--0.16~W/mK in CsAg$_2$I$_3$ \citep{Shen2025UltralowDescriptor}, and a uMLIP workflow including wave-like phonon transport found dozens of crystals below 0.2~W/mK and experimentally confirmed CsTlI$_4$ at 0.14~W/mK \citep{Cheng2026Insulation}. Direct regression remains limited by small, mixed-fidelity labels and by poor extrapolation, while MLIP-based calculations are accurate once fine-tuned but cost more per compound; screening funnels that use the former to select candidates for the latter are now the standard approach.

\subsection{Thermoelectric properties}\label{sec:thermoelectric}
The thermoelectric figure of merit $ZT=S^2\sigma T/\kappa$ combines the Seebeck coefficient $S$, the electrical conductivity $\sigma$, and the thermal conductivity $\kappa$ discussed above \citep{Wang2019TEMLReview}. Most machine-learning work on the electronic part uses computed transport. Boltzmann transport tensors in the constant-relaxation-time approximation for about 48,000 Materials Project compounds became the standard label source \citep{Ricci2017BoltzTraPDB}, and the JARVIS thermoelectric screen of about 36,000 three-dimensional and 900 two-dimensional materials found 2932 and 148 candidates and trained gradient-boosted trees on structure-aware descriptors to predict $n$- and $p$-type Seebeck coefficients and power factors \citep{Choudhary2020JARVISTE}. Physical descriptors remain informative: the Fermi-surface complexity factor, which combines valley degeneracy and anisotropy, is high in good thermoelectrics \citep{Gibbs2017FermiSurface}.

The constant-relaxation-time approximation is the main accuracy limit. A classifier on orbital-field-matrix and composition descriptors trained on transport calculations with explicit scattering screened 3465 cubic semiconductors for high power factor \citep{AlFahdi2024OFMCNN}, and a Wannier-function database of tensorial conductivity, Seebeck coefficient, and $ZT$ for 7301 materials supports symmetry-aware learning of anisotropic transport \citep{Fang2025WannierDB}. Experimental $ZT$ data are dominated by doped compositions, for which models that embed host and dopants separately are needed \citep{Na2021DopNet}, and curated experimental datasets contain errors that conventional curation misses \citep{Athar2025Tecuration}. Real thermoelectrics are also defect-engineered, and recent reviews describe how graph and transformer models combined with high-throughput simulations capture structure--property relationships across point defects, dislocations, grain boundaries, and high-entropy compositions \citep{Fu2025TEDefectReview}.

\subsection{Electronic and optoelectronic properties}\label{sec:optoelectronic}
Band gaps, band edges, defect levels, and absorption determine the performance of materials in solar cells, light-emitting devices, photocatalysts, and photodetectors, and machine learning combined with high-throughput screening is now a standard route to them \citep{Shu2025Optoelectronic}. The PBE band gap is the second most common target in materials databases, but it systematically underestimates experiment, so much of the recent work learns accurate gaps and levels rather than the semilocal ones (see also Section~\ref{sec:data} on label fidelity).

\paragraph{Band gaps beyond semilocal DFT.} Learning corrections to semilocal DFT is more data-efficient than learning accurate gaps from scratch. Multi-fidelity models combine many PBE gaps with few hybrid or experimental ones \citep{Pilania2017MultiFidelity,Chen2021MultiFidelity}, using databases of hybrid-functional gaps \citep{Kim2020Hybridgap}. A neural-network functional of the PBE charge density predicts HSE gaps with an RMSE of 173~meV, 34\% better than a linear PBE-to-HSE mapping \citep{Lentz2020HSEfromPBE}, and state-specific fingerprints from DFT predict G$_0$W$_0$ quasiparticle corrections for two-dimensional materials from 46,000 quasiparticle energies \citep{Knosgaard2022GWStates}. The quality of the training labels matters as much as the model: a band-gap descriptor trained on a consistently computed set of hybrid-functional gaps validated against experiment and GW transferred across single and double perovskites, screened up to 15,659 compositions, and identified 14 lead-free photovoltaic candidates, including MASnBr$_3$ and FA$_2$InBiBr$_6$ \citep{Wang2024BandGapDescriptor}.

\paragraph{Defect and impurity levels.} Defects and dopants control conductivity type and carrier lifetimes. Regression models trained on DFT data for about 12,000 impurity configurations in 34 zinc-blende semiconductors predict impurity formation energies and charge-transition levels \citep{MannodiKanakkithodi2022ZincBlendeDefects}. Graph networks now learn defect energetics directly: a defect graph network predicts site-resolved oxygen-vacancy formation enthalpies from the ideal host crystal alone, without a defect supercell \citep{Witman2023DefectGNN}, and a surrogate model predicts favorable defect reconstructions for unseen defects in 90\% of cases \citep{MosqueraLois2024DefectReconstructions}. For two-dimensional materials, sparse defect representations reduced energy errors at least 3.7-fold \citep{Kazeev2023SparseDefects2D}.

\paragraph{Surfaces, absorption, and screening.} A database of 58,332 work functions trains surface models with a 0.09~eV error and found surfaces with record-low and record-high work functions \citep{Schindler2024WorkFunction}. Frequency-dependent optical spectra are likewise predicted directly from structure (Section~\ref{sec:dielectric}). Screening funnels built on band-gap models have reduced thousands to millions of candidates to tens of lead-free absorbers, among hybrid organic--inorganic perovskites \citep{Lu2018LeadFreeHOIP} and, with composition-based models, among halide perovskite alloys \citep{MannodiKanakkithodi2022PerovskiteAlloys}. Most of these shortlists have been verified only by DFT, effective masses, mobilities, and exciton binding energies remain much less studied than gaps and defect levels, and the gap between computed and experimental band gaps (Section~\ref{sec:dataquality}) still limits how far such predictions transfer to devices.

\subsection{Ionic conductivity}\label{sec:ionic}
Ionic conductivity is central to solid-state batteries and fuel cells but is among the hardest properties to learn \citep{Jain2026SSEReview}. It depends exponentially on the activation energy, so an error of 0.1~eV in a barrier changes the predicted room-temperature conductivity by more than an order of magnitude; it is a collective, temperature-dependent property of the whole mobile sublattice; and experimental data are small and noisy. OBELiX curates 599 synthesized lithium solid electrolytes with measured room-temperature conductivities, of which only about 320 have full crystal structures, and provides leakage-free splits for seven benchmark models \citep{Therrien2026OBELiX}; a curated set of 820 impedance measurements covers 403 unique compositions and supports a composition-only classifier of high and low conductivity \citep{Hargreaves2023LiIonDB}. With so few labels, the field has relied on classification, ranking, and transfer rather than precise regression.

\paragraph{Structure-based screening.} Sendek et al.\ trained a logistic-regression classifier on structure-only features from experimental data and, combined with stability, cost, and electrochemical filters, screened more than 12,000 lithium-containing structures \citep{Sendek2017Holistic}. Unsupervised learning on lithium-containing structures, guided by little conductivity data, led to 16 new fast conductors confirmed by ab initio molecular dynamics \citep{Zhang2019Unsupervised}, and a semi-supervised pipeline that combines scarce labels with many unlabeled structures predicted a new superionic conductor that was synthesized and confirmed experimentally \citep{Laskowski2023SemiSupervised} (Section~\ref{sec:semisup}). IonNet combines static and statistical descriptors, works with or without crystal structures, and identified 87 fast-ion conductors among about 4500 stable compounds \citep{Wang2026IonNet}.

\paragraph{Migration barriers.} Because conductivity follows from barriers, a second route predicts barriers directly. The LiTraj dataset of 13,000 percolation barriers, 122,000 migration barriers from empirical force fields, and 1700 DFT migration trajectories shows that graph networks can separate fast from poor conductors and that fine-tuned universal potentials reach near-DFT accuracy on nudged-elastic-band barriers \citep{Dembitskiy2025LiTraj}. A graph network pretrained on seven bulk properties and fine-tuned on 619 literature DFT barriers distinguishes pathways within a structure and generalizes to multivalent ions \citep{Devi2026TransferBarrier}, and heuristic descriptors read from a universal potential's energy landscape ranked lithium compounds so that 8 of the top 10 were confirmed superionic, about 50 times faster than molecular dynamics with the same potential \citep{Maevskiy2025PESDescriptors}.

\paragraph{Machine-learned molecular dynamics.} The most reliable route computes diffusivity and conductivity by molecular dynamics with machine-learned potentials. Moment tensor potentials reproduce experimental conductivities and activation energies of Li$_{0.33}$La$_{0.56}$TiO$_3$, Li$_3$YCl$_6$, and Li$_7$P$_3$S$_{11}$ and reveal a low-temperature crossover between Arrhenius regimes that ab initio MD cannot reach \citep{Qi2021BridgingMTP}. Universal potentials now make this routine. A MACE foundation model matched DFT-driven MD on 21 lithium electrolytes with experimental reference values while running more than 350 times faster \citep{ShaabanKabakibo2026MDComparison}, but a benchmark of seven universal potentials found barrier errors of about 75--111~meV even for the best model and showed that high-temperature, non-equilibrium training data matter more than model choice \citep{Guo2026uMLIPKinetics}. Fine-tuning on such data is the most consistent remedy: fine-tuned potentials computed proton diffusion coefficients directly in a screen of more than six million materials and identified 27 solid-acid proton conductors \citep{Hanseroth2026SolidAcid}. For proton-conducting perovskite oxides, gradient boosting on physically engineered descriptors mapped the hydration behavior of 8613 hypothetical compositions and led to an experimentally confirmed composition \citep{Hyodo2021ProtonPerovskite}. Learned surrogates that are taught by molecular-dynamics trajectories but predict transport from the static structure \citep{Kim2026Teaching}, and interpretable formulas for ionic conductivity found with language-model-guided symbolic regression \citep{Song2025LLMFeynman}, aim to keep the accuracy of simulation at the cost of a property model.

\subsection{Dielectric and piezoelectric properties}\label{sec:dielectric}
Dielectric and piezoelectric responses are tensors, and their ionic parts depend on Born effective charges and soft phonons, which makes them more demanding than scalar targets (Section~\ref{sec:models}, non-scalar targets). Density-functional perturbation theory supplies the labels: the dielectric database of Petousis et al.\ reported tensors and refractive indices for 1056 compounds \citep{Petousis2017Dielectric}, the piezoelectric database of de~Jong et al.\ provided full piezoelectric tensors \citep{deJong2015Piezo}, and high-throughput DFPT with machine learning extended both to infrared, dielectric, and piezoelectric responses in JARVIS \citep{Choudhary2020Dfpt}.

\paragraph{Full tensors.} Equivariant models now predict the full tensor. An O(3)-equivariant readout on embeddings from a pretrained universal potential predicts the electronic, ionic, and total tensors and identified high-permittivity, wide-gap candidates \citep{Mao2024Dielectric}, and ETGNN obtains equivariant tensors from an invariant network by expanding them along edge directions \citep{Zhong2023ETGNN}. For piezoelectric tensors, equivariant attention networks \citep{Zhang2025Piezo}, space-group-informed networks \citep{Yan2024GMTNet}, and canonicalization \citep{Yan2024Canonical} are discussed with other tensor targets. Born effective charges can be recovered from energies alone through learned latent charges \citep{King2025Charges}. The ionic dielectric tensor is the hardest part, and the most accurate recent approach factorizes it physically: Born effective charges from an equivariant network and phonons from a pretrained machine-learned potential, combined analytically, substantially improved accuracy and identified 31 new high-$\kappa$ oxides among more than 8000 candidates \citep{Takigawa2026Ionic}.

\paragraph{Field-response potentials and optical spectra.} A more unified route makes the interatomic potential a function of the applied electric field. When the electric enthalpy is learned with an equivariant potential, polarization, Born effective charges, and polarizability follow as exact derivatives of one model, reproducing the dielectric properties of $\alpha$-quartz and ferroelectric switching and hysteresis in BaTiO$_3$ \citep{Falletta2025Electric}; MACE-Field couples the field to a foundation model so that a fine-tuned universal potential predicts these responses across chemistries \citep{Martin2026MACEField}. Machine-learned molecular dynamics of this kind is now used to study polarization switching and domain dynamics in ferroelectrics, with long-range electrostatics the main open problem \citep{Bai2026FerroMLMD}. Frequency-dependent optical response is a related spectral target: an equivariant network trained on only 944 materials predicts Kramers--Kronig-consistent optical spectra \citep{Hung2024GNNOpt}.

\section{Out-of-distribution generalization}\label{sec:ood}
\begin{figure}[!tbp]
\centering
\resizebox{\linewidth}{!}{\begin{tikzpicture}[x=1mm,y=1mm,font=\sffamily\scriptsize,
panel/.style={draw=teal!60!black,rounded corners=3pt,fill=teal!3,minimum width=81mm,minimum height=44mm},
ptitle/.style={font=\sffamily\footnotesize\bfseries,anchor=north west},
note/.style={font=\sffamily\tiny,text=black!65,align=center},
tr/.style={circle,inner sep=0,minimum size=1.6mm,fill=blue!55!black},
te/.style={circle,inner sep=0,minimum size=1.8mm,fill=orange!85!black}]
\newcommand{\clusters}[1]{%
  \foreach \cx/\cy/\k in {6/10/1,18/16/2,11/24/3} {
    \foreach \dx/\dy [count=\j] in {0/0,1.6/0.8,-1.4/1.2,0.6/-1.5,-0.9/-0.8,1.9/-0.9} {
      \pgfmathtruncatemacro\istest{#1==0 ? (mod(\j+\k,4)==0 ? 1 : 0) : (\k==2 ? 1 : 0)}
      \ifnum\istest=1 \node[te] at (\cx+\dx,\cy+\dy) {}; \else \node[tr] at (\cx+\dx,\cy+\dy) {}; \fi}}}
\node[panel,anchor=south west] at (0,48) {};
\node[ptitle] at (1.5,91) {a\quad Redundancy and leakage};
\begin{scope}[shift={(5,52)}] \clusters{0} \end{scope}
\begin{scope}[shift={(42,52)}] \clusters{1} \end{scope}
\node[note] at (18,85) {random split};
\node[note] at (55,85) {cluster / redundancy-controlled split};
\node[note] at (18,51) {test points have near-duplicate\\neighbors in training: optimistic};
\node[note] at (56,51) {whole families held out:\\closer to discovery};
\draw[black!25] (39,54)--(39,83);
\begin{scope}[shift={(85,48)}]
\node[panel,anchor=south west] at (0,0) {};
\node[ptitle] at (1.5,43) {b\quad Extrapolation beyond the training range};
\draw[->,black!50] (6,9)--(75,9) node[note,below left]{property value (e.g. figure of merit)};
\fill[blue!55!black,opacity=.75] plot[smooth,domain=6:52,samples=40] (\x,{9+20*exp(-((\x-26)^2)/120)}) -- (52,9) -- (6,9) -- cycle;
\fill[orange!85!black,opacity=.8] (58,9) rectangle (60,11.5) (63,9) rectangle (65,10.5) (68,9) rectangle (70,10);
\draw[dashed,black!50] (54,9)--(54,34);
\node[note] at (28,33) {training data};
\node[note,text=orange!60!black] at (65,22) {the materials\\we want:\\few or none\\in training};
\end{scope}
\node[panel,anchor=south west] at (0,0) {};
\node[ptitle] at (1.5,43) {c\quad Uncertainty and applicability domain};
\begin{scope}[shift={(8,7)}]
  \draw[->,black!50] (0,0)--(66,0) node[note,below left]{distance from training data};
  \draw[->,black!50] (0,0)--(0,30) node[note,above right]{error};
  \fill[teal!25] plot[smooth,domain=0:62,samples=30] (\x,{2+0.004*\x*\x}) -- plot[smooth,domain=62:0,samples=30] (\x,{max(0.2,2-0.0025*\x*\x)}) -- cycle;
  \draw[teal!60!black,thick] plot[smooth,domain=0:62,samples=30] (\x,{2+0.004*\x*\x});
  \draw[orange!80!black,thick,dashed] plot[smooth,domain=0:62,samples=30] (\x,{2+0.0068*\x*\x});
  \draw[black!45,dashed] (34,0)--(34,28);
  \node[note,anchor=west] at (35,26) {outside the applicability domain};
  \node[note,text=teal!50!black,anchor=west] at (6,9) {predicted uncertainty};
  \node[note,text=orange!60!black,anchor=west] at (44,20) {actual error};
\end{scope}
\begin{scope}[shift={(85,0)}]
\node[panel,anchor=south west] at (0,0) {};
\node[ptitle] at (1.5,43) {d\quad Small energy errors, wrong stability};
\begin{scope}[shift={(10,8)}]
  \draw[->,black!50] (0,0)--(42,0) node[note,below left]{composition $x$};
  \draw[->,black!50] (0,0)--(0,28) node[note,above right]{$E_\mathrm{f}$};
  \draw[blue!55!black,thick] (0,20)--(14,6)--(30,10)--(40,20);
  \foreach \p in {(0,20),(14,6),(30,10),(40,20)} {\fill[blue!55!black] \p circle (0.8);}
  \fill[orange!85!black] (22,9.0) circle (0.9);
  \draw[orange!80!black,thick,-{Stealth[length=1.2mm]}] (22,9.0)--(22,7.0);
  \node[note,anchor=west,text=orange!60!black] at (23,5) {a 20 meV/atom error\\moves it below the hull};
  \node[note,anchor=west] at (18,24) {convex hull};
\end{scope}
\node[note] at (66,22) {stability depends on\\small energy differences:\\report classification\\(F1, DAF), not only MAE};
\end{scope}
\end{tikzpicture}}
\caption{Why in-distribution accuracy overstates discovery performance. (a) Random splits of redundant databases leave near-duplicates of test materials in training; cluster- or redundancy-controlled splits hold out whole families \citep{Meredig2018Extrapolation,Li2024MDHIT}. (b) Discovery targets the tail of a property distribution, beyond the training range \citep{Xiong2020ForwardCV}. (c) Errors grow away from the training data, often faster than predicted uncertainty \citep{Varivoda2023UQ}. (d) Because stability depends on small energy differences, a small energy error can place a compound on the wrong side of the convex hull \citep{Bartel2020Stability}.}\label{fig:overview-ood}
\end{figure}
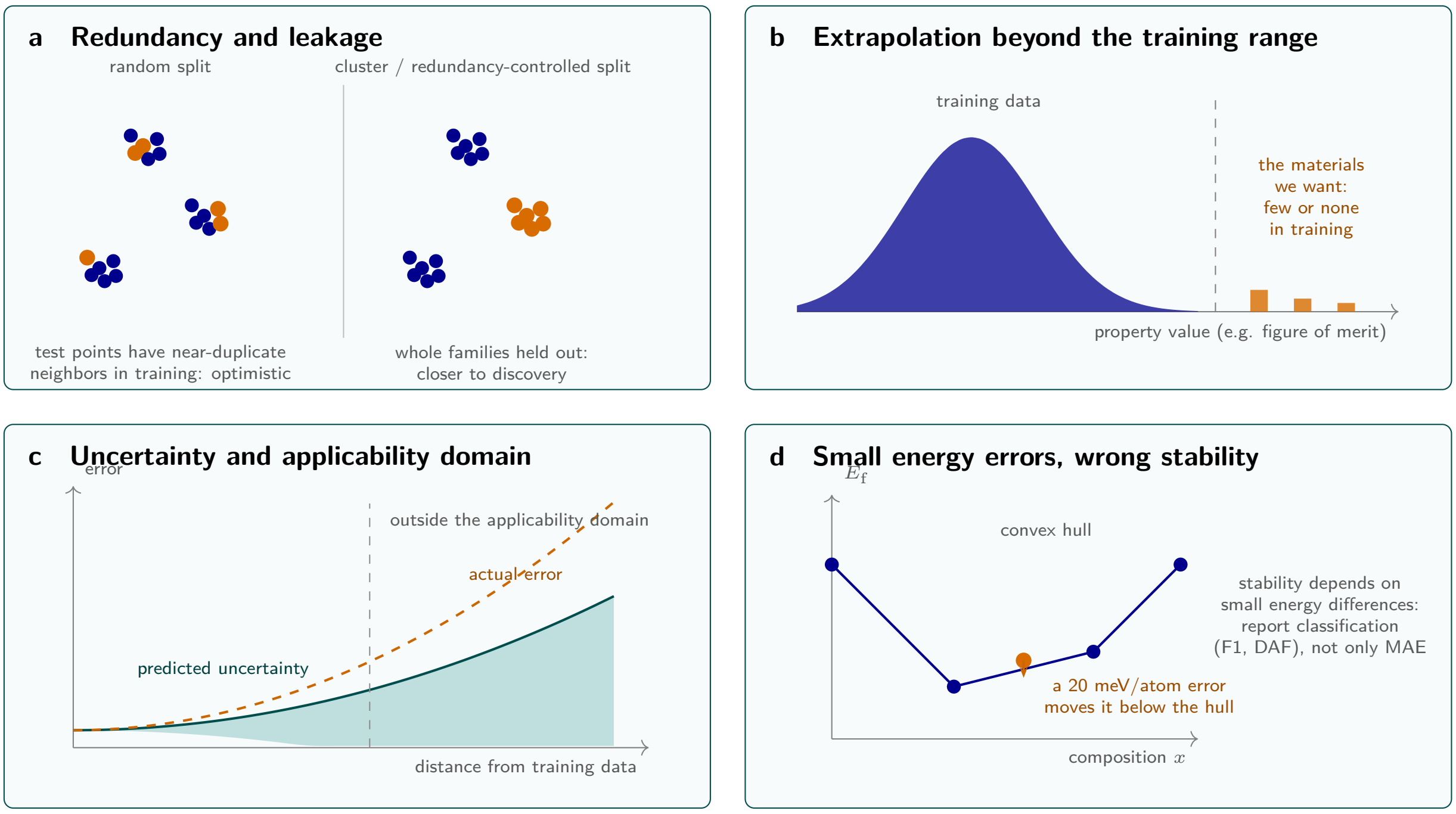
The goal of materials property prediction is discovery: identifying materials that differ from those already known. A model is therefore useful to the extent that it generalizes beyond the distribution of its training set. Most published errors, however, are measured on random splits of a single database, an in-distribution setting that this section argues systematically overstates real performance. Figure~\ref{fig:overview-ood} illustrates the main issues.

\subsection{Redundancy and data leakage}
Materials databases contain many near-duplicates: the same prototype decorated with chemically similar elements, polymorphs that differ by small distortions, and series generated by systematic substitution. Li et al.\ \citep{Li2023Redundancy} showed that large fractions of standard training sets can be removed with little loss of in-distribution accuracy, while OOD performance is not similarly preserved, implying that much of the data adds redundancy rather than information. MD-HIT \citep{Li2024MDHIT} adapted the CD-HIT clustering idea from protein sequences to compositions and structures, enforcing a minimum dissimilarity between training and test sets; random-split errors on benchmarks such as formation energy and band gap were found to be markedly optimistic relative to redundancy-controlled splits. Naively aggregating datasets from different sources can harm rather than help \citep{Ottomano2024Aggregation}.

\subsection{OOD splits and benchmarks}
Leave-one-cluster-out cross-validation (LOCO-CV) \citep{Meredig2018Extrapolation} clusters materials in descriptor space and holds out whole clusters, testing transfer to new chemistries. Forward cross-validation \citep{Xiong2020ForwardCV} sorts samples by target value and tests prediction beyond the training range, and Kauwe et al.\ \citep{Kauwe2020Extraordinary} asked directly whether regression and classification models can identify materials with property values exceeding any in the training data. Omee et al.\ \citep{Omee2024Ood} constructed structure-based OOD splits---by space group, crystal system, element, and clustering in learned-representation space---on Matbench-derived tasks and found that state-of-the-art GNNs degrade substantially relative to random splits, with rankings that differ from those on in-distribution leaderboards. Temporal shift is a natural OOD test: models trained on the 2018 Materials Project degrade on structures added by 2021, especially on chemistries under-represented in the earlier release \citep{Li2023Robustness}. Matbench Discovery \citep{Riebesell2025Matbenchdiscovery} builds a prospective test set from substitution-generated WBM structures, so that test materials were not in the training database.

A recent caution is that many heuristic OOD tasks are less out-of-distribution than they appear. Li et al.\ \citep{Li2025ProbingOOD} analyzed a large collection of chemistry- and structure-based OOD splits and found that most held-out materials still lie within the region of representation space covered by training data; genuinely extrapolative tasks, where errors grow sharply, are a minority. OOD splits should therefore be characterized by their representation-space distance to the training set and not only by the rule that generated them.

\subsection{Improving OOD performance}
Methods proposed to improve OOD accuracy include domain adaptation when the target distribution is known in advance \citep{Hu2024DomainAdaptation}, domain-adversarial training and adversarial fine-tuning \citep{Li2025AdversarialOOD}, transductive approaches for extrapolating to unseen property ranges \citep{Segal2025KnownUnknowns}, and decoupled transfer learning \citep{Sugiura2026Decoupled}. For pretrained interatomic potentials, test-time refinements such as spectral rewiring of the test graph reduce errors under distribution shift without retraining \citep{Kreiman2026Distribution}. Physically informed descriptors are another route: adding crude physical estimates or quantum-mechanical descriptors improves extrapolation on small datasets \citep{Zhang2018SmallData,Shimakawa2024Extrapolative}. Large pretrained uMLIPs are often assumed to generalize better because they see far more chemistry, but their errors on far-from-equilibrium and low-symmetry structures and their systematic softening \citep{Deng2025Softening} show that scale alone does not remove distribution shift. Physics-informed architectures and losses (Section~\ref{sec:physics}) constrain behavior where data are absent: long-range electrostatics, physical functional forms, and thermodynamic constraints are the routes with the most evidence of improved transfer, although few have been evaluated on the OOD splits of Section~\ref{sec:ood}.

\subsection{Discovery-oriented metrics}
Regression error is a poor proxy for discovery. Bartel et al.\ \citep{Bartel2020Stability} demonstrated that composition models with low formation-energy error can still fail to predict stability, because stability depends on small energy differences relative to competing phases on the convex hull, where errors do not cancel. Machine-learning methods for accelerating the prediction of stable materials have been reviewed by Griesemer et al.\ \citep{Griesemer2023Stability}. Borg et al.\ \citep{Borg2023Discovery} and Kim et al.\ \citep{Kim2020Metrics} proposed metrics based on the success of simulated sequential searches, and Matbench Discovery reports classification F1 and discovery acceleration factor alongside regression error \citep{Riebesell2025Matbenchdiscovery}.

\subsection{Uncertainty quantification and applicability domain}\label{sec:uq-ood}
A model that cannot generalize should at least report that it is uncertain. Section~\ref{sec:uq} reviews the methods; here the focus is on how they behave under distribution shift. Ensembles, Monte Carlo dropout, mean--variance estimation, evidential regression, Gaussian-process and distance-based uncertainty have all been applied to materials models \citep{Janet2019UQ,Soleimany2021Evidential,Dai2024UQReview}. Tran et al.\ \citep{Tran2020UQ} proposed evaluating uncertainty by accuracy, calibration, sharpness, and negative log-likelihood together; Varivoda et al.\ \citep{Varivoda2023UQ} benchmarked UQ methods for GNN property predictors, including under OOD conditions, and found that no method is uniformly best and that calibration typically deteriorates out of distribution; MatUQ \citep{Tan2026Matuq} extends such benchmarking to uncertainty-aware OOD prediction across many tasks. Ensembles of neural network potentials can severely underestimate true errors for out-of-sample configurations \citep{Kurniawan2026Ensembles}, although they remain more robust than single-model alternatives \citep{Tan2023SingleModelUQ}; shallow last-layer ensembles offer much of the benefit at lower cost \citep{Kellner2024ShallowEnsembles}. Post-hoc recalibration corrects much of the miscalibration of bootstrap and deep ensembles \citep{Palmer2022Calibration}. Applicability-domain methods, such as kernel density estimation in feature space \citep{Schultz2025Applicability}, flag inputs on which both predictions and uncertainty estimates are unreliable. MOOD benchmarks 15 post-hoc OOD detectors across four GNNs, five Matbench tasks, and 15 compositional and structural shifts \citep{Yu2026MOOD}. Conformal prediction, which offers distribution-free coverage guarantees under exchangeability, is widely discussed \citep{Dai2024UQReview} but has only begun to be evaluated on materials datasets, and its guarantees do not hold under the distribution shifts that matter most for discovery.
\section{Learning with small data}\label{sec:smalldata}
\begin{figure}[!tbp]
\centering
\resizebox{\linewidth}{!}{\begin{tikzpicture}[x=1mm,y=1mm,font=\sffamily\scriptsize,
panel/.style={draw=teal!60!black,rounded corners=3pt,fill=teal!3,minimum width=81mm,minimum height=42mm},
ptitle/.style={font=\sffamily\footnotesize\bfseries,anchor=north west},
note/.style={font=\sffamily\tiny,text=black!65,align=center},
arr/.style={-{Stealth[length=1.6mm]},thick,draw=teal!70!black},
model/.style={draw=teal!60!black,fill=teal!15,rounded corners=2pt,minimum width=14mm,minimum height=8mm,align=center,font=\sffamily\tiny},
stage/.style={draw=black!45,fill=white,rounded corners=2pt,minimum width=17mm,minimum height=6mm,align=center,font=\sffamily\tiny}]
\node[panel,anchor=south west] at (0,46) {};
\node[ptitle] at (1.5,87) {a\quad Transfer learning};
\fill[blue!55!black] (8,52) rectangle (16,80);
\node[note] at (12,82.5) {source};
\node[note] at (12,49.5) {$10^5$--$10^6$ DFT};
\node[model] (pre) at (32,66) {pretrain};
\draw[arr] (16,66)--(pre);
\node[model] (ft) at (54,66) {fine-tune};
\draw[arr] (pre)--(ft) node[midway,above,note]{weights};
\fill[orange!85!black] (68,52) rectangle (76,58);
\node[note] at (72,60.5) {target};
\node[note] at (72,49.5) {$10^2$--$10^3$};
\draw[arr] (68,56)--(ft);
\node[note,text=teal!50!black] at (40,53) {cross-property, cross-functional,\\or foundation-model transfer};
\begin{scope}[shift={(85,46)}]
\node[panel,anchor=south west] at (0,0) {};
\node[ptitle] at (1.5,41) {b\quad Multi-fidelity and $\Delta$-learning};
\foreach \w/\y/\t/\c in {40/8/{PBE: many, cheap, biased}/blue!45,30/17/{HSE / SCAN: fewer}/teal!50,22/26/{experiment: scarce}/orange!70} {
  \fill[\c] ({24-\w/2},\y) rectangle ({24+\w/2},\y+7);
  \node[note,text=black!80] at (24,\y+3.5) {\t};}
\node[model] (mf) at (63,20) {one model\\+ fidelity\\label};
\draw[arr] (44,11.5)--(mf); \draw[arr] (39,20.5)--(mf); \draw[arr] (35,29.5)--(mf);
\node[note] at (63,7) {or learn the\\correction $\Delta$};
\end{scope}
\node[panel,anchor=south west] at (0,0) {};
\node[ptitle] at (1.5,41) {c\quad Active learning and Bayesian optimization};
\node[stage] (m) at (20,27) {train model\\with uncertainty};
\node[stage] (q) at (58,27) {choose next candidate\\(acquisition)};
\node[stage] (c) at (58,9) {DFT calculation\\or experiment};
\node[stage] (l) at (20,9) {add new label};
\draw[arr] (m)--(q); \draw[arr] (q)--(c); \draw[arr] (c)--(l); \draw[arr] (l)--(m);
\node[note,text=teal!50!black] at (39,18) {each round spends\\one expensive label\\where it helps most};
\begin{scope}[shift={(85,0)}]
\node[panel,anchor=south west] at (0,0) {};
\node[ptitle] at (1.5,41) {d\quad Shared representations};
\node[model,minimum height=20mm] (enc) at (22,18) {shared\\encoder\\(self-supervised\\or multitask)};
\foreach \t/\y in {band gap/30,modulus/18,$T_c$/6} {
  \node[stage,minimum width=13mm] (h\y) at (56,\y) {\t}; \draw[arr] (enc)--(h\y);}
\node[note] at (72,18) {related tasks\\share\\statistical\\strength};
\node[note] at (22,3) {plus augmentation and\\physics-informed features};
\end{scope}
\end{tikzpicture}}
\caption{Strategies for properties with few labels. (a) Transfer learning pretrains on an abundant source property and fine-tunes on the scarce target \citep{Jha2019Transfer}. (b) Multi-fidelity models learn jointly from many low-fidelity and few high-fidelity labels \citep{Chen2021MultiFidelity}. (c) Active learning spends each expensive calculation or experiment where the model is most uncertain or most promising \citep{Lookman2019ActiveLearning}. (d) A shared encoder trained by self-supervision or on related tasks transfers statistical strength across properties \citep{Sanyal2018Mtcgcnn}.}\label{fig:overview-smalldata}
\end{figure}
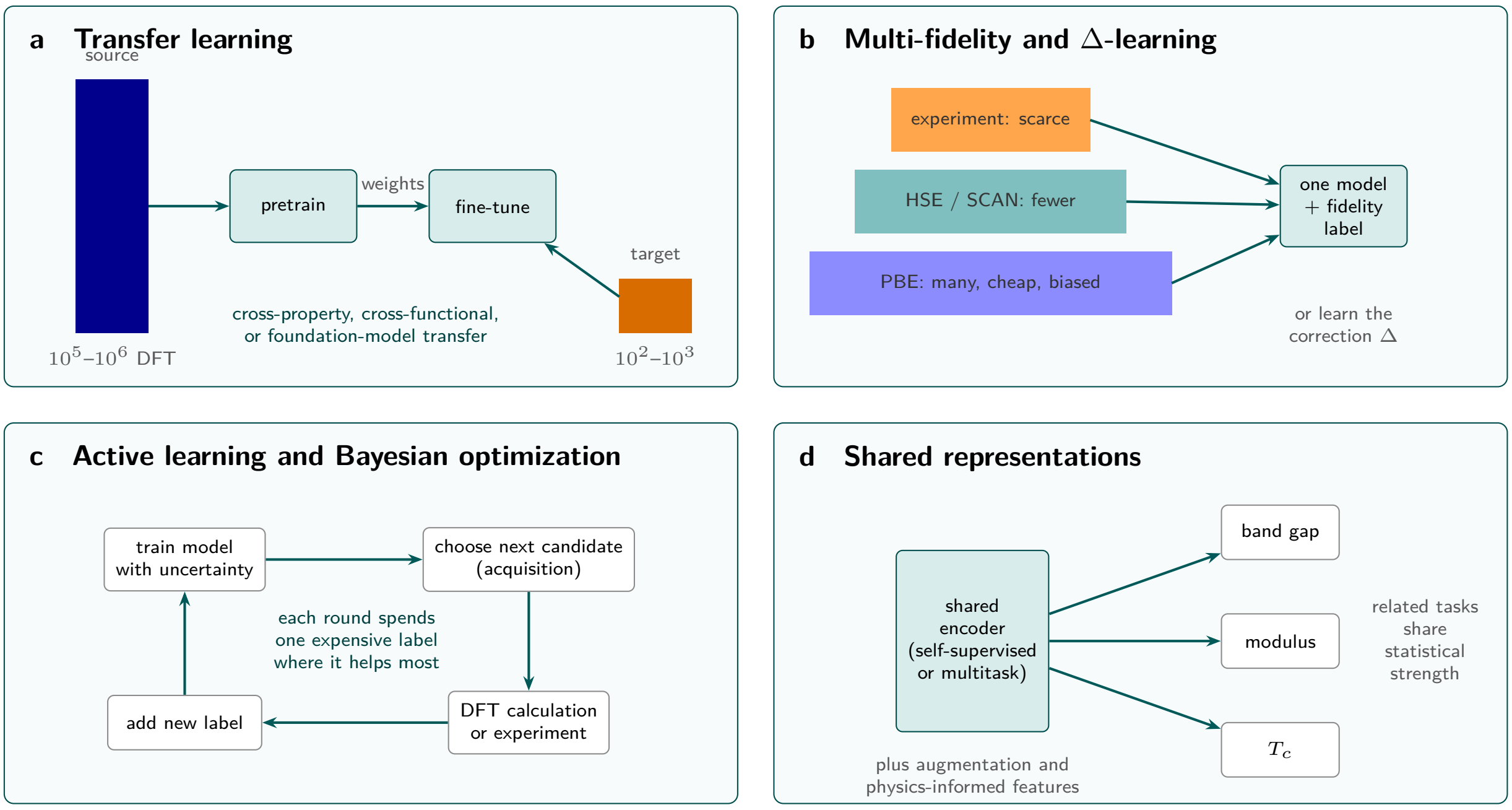
Formation energies and PBE band gaps are available for hundreds of thousands of compounds, but most technologically relevant properties---thermal conductivity, dielectric and piezoelectric tensors, experimental band gaps, hardness, superconducting transition temperatures---have hundreds to a few thousand reliable labels. Of the 13 Matbench tasks, the smallest contains 312 samples \citep{Dunn2020Matbench}. Small-data learning is therefore the norm rather than the exception, and strategies for it have been reviewed specifically \citep{Xu2023SmallDataReview}. Figure~\ref{fig:overview-smalldata} summarizes the main strategies.

\subsection{Descriptors and model choice}
With few labels, inductive bias matters more than capacity. Domain-knowledge features help most on small datasets \citep{Murdock2020Domainknowledge}, and MODNet's feature selection and multi-target learning \citep{DeBreuck2021MODNet} lead many of the smallest Matbench tasks. Adding physically meaningful approximate quantities, such as estimates from cheap models, as descriptors substantially improves accuracy \citep{Zhang2018SmallData,Shimakawa2024Extrapolative}. Symbolic regression (Section~\ref{sec:symbolic}) takes this to its limit: a formula with a handful of fitted constants can be learned from tens of examples and inspected for physical sense, as in the perovskite descriptors of Bartel et al.\ and Weng et al.\ \citep{Bartel2019New,Weng2020SRPerovskite}.

\subsection{Transfer learning}
Transfer learning pretrains on an abundant source property and fine-tunes on the scarce target. Jha et al.\ \citep{Jha2019Transfer} pretrained ElemNet on OQMD formation energies and fine-tuned on experimental formation enthalpies, achieving errors comparable to the DFT--experiment discrepancy. Cross-property transfer from one large property set to many small, different properties is broadly effective for composition models \citep{Gupta2021CrossProperty} and for structure-based ALIGNN \citep{Gupta2024StructureTL}. Libraries of many pretrained models enable ``shotgun'' transfer \citep{Yamada2019Shotgun}, and mixture-of-experts gating over several pretrained sources outperforms single-source transfer \citep{Chang2022MoE}. Transfer across functionals---pretraining on millions of PBE calculations and fine-tuning on PBEsol or SCAN---reduces the high-fidelity data needed \citep{Hoffmann2023LargeTL}. Pretrained uMLIPs are now the most general source models: fine-tuning MACE-MP with a frozen early-layer backbone gives data-efficient system-specific potentials \citep{Radova2025FrozenTL}, and fine-tuning corrects the systematic softening of universal models \citep{Deng2025Softening}.

\subsection{Multitask and meta-learning}
Learning related properties jointly shares statistical strength across targets. MT-CGCNN \citep{Sanyal2018Mtcgcnn} predicted several properties from one crystal graph network, and multi-task SISSO \citep{Ouyang2019Simultaneous} learns descriptors shared across tasks. Meta-learning, which trains across many small tasks so that a model adapts quickly to a new one, has seen little use for crystals; Noda et al.\ \citep{Noda2024Learning} showed that a learning-to-learn scheme improves extrapolative prediction.

\subsection{Multi-fidelity and \texorpdfstring{$\Delta$}{Delta}-learning}
Multi-fidelity methods exploit the hierarchy of computational accuracy. Co-kriging combines many PBE and few HSE band gaps \citep{Pilania2017MultiFidelity}; multi-fidelity MEGNet \citep{Chen2021MultiFidelity} embeds the fidelity level as a learned state and trains jointly on PBE, GLLB-SC, HSE, SCAN, and experimental band gaps, reducing high-fidelity errors relative to single-fidelity training. Low-fidelity labels can also be treated as noisy versions of high-fidelity labels and denoised \citep{Liu2022Denoising}. $\Delta$-learning predicts the correction from a cheap baseline to a high-level method \citep{Ramakrishnan2015DeltaML}. Multi-fidelity learning can also replace the fixed computational funnel used in high-throughput screening: a multi-output Gaussian process that fuses experimental and computational fidelities into a single, dynamically evolving design learns the relationships between methods on the fly, avoids mis-ordered or uninformative funnel stages, and reduced optimization cost by about a factor of three on three materials design problems \citep{Fare2022MultiFidelity}. Physics-informed models (Section~\ref{sec:physics}) are the architectural counterpart of these data-level schemes: they encode the cheap physics in the model rather than in the inputs.

\subsection{Self-supervised pretraining and augmentation}
Self-supervised and multimodal pretraining improves small-data accuracy for structure models \citep{Magar2022CrystalTwins,Rahman2025Supervised} and for composition-only transformers \citep{Huang2024Pretraining}, and contrastive matching of structures with their diffraction patterns learns similarity without labels \citep{Suzuki2022SSL}. Gains are typically largest on the smallest Matbench tasks and diminish as labels grow. Data augmentation for crystals is constrained by the requirement that labels be preserved; perturbing structures and labelling them with their relaxed energies teaches models to predict relaxed properties from unrelaxed inputs \citep{Gibson2022Augmentation}. Generative models offer another source of training data: structures generated by a conditional generative model and used as synthetic training examples help in extremely data-scarce settings \citep{Li2025MatWheel}. The larger self-supervised foundation models of Section~\ref{sec:foundation} show the largest gains in exactly this regime. Semi-supervised learning uses the unlabeled pool during training rather than before it, through pseudo-labelling or teacher--student schemes \citep{Gleaves2023TSDNN}, and positive--unlabeled learning handles targets such as synthesizability for which confirmed negatives are unavailable (Section~\ref{sec:semisup}).

\subsection{Active learning and Bayesian optimization}
When new labels can be acquired, the question becomes which to acquire. Active learning and Bayesian optimization select experiments or calculations by trading predicted value against uncertainty \citep{Lookman2019ActiveLearning}. Adaptive design found low-hysteresis shape-memory alloys from a small initial set \citep{Xue2016AdaptiveDesign}, and target-oriented acquisition functions seek a specific property value rather than an extremum \citep{Tian2025TargetBO}. Tabular foundation models such as TabPFN and TabICL can serve as surrogates for Bayesian optimization without any task-specific training \citep{Floege2026Tabular}. Rohr et al.\ \citep{Rohr2020SequentialLearning} defined acceleration and enhancement metrics for benchmarking sequential learning. Which data to label in the first place matters as much as how to extend them: across 100 space-filling and active-learning algorithms on 60 property prediction tasks, cluster-based training set selection consistently outperformed active learning, a Gaussian-process-variance argument shows it to be optimal in the low-data limit, and because it does not depend on labels, a single training set can be built for several properties in parallel \citep{Gallagher2026ClusterSelection}. These loops depend on the calibration issues of Section~\ref{sec:ood}: overconfident uncertainty leads to premature exploitation.

\subsection{Language models in the low-data regime}
Fine-tuned LLMs are attractive for small data because they bring prior knowledge from pretraining on text. Jablonka et al.\ \citep{Jablonka2024Predictive} reported that fine-tuned GPT-3 models match or exceed conventional models with few training points on several chemistry and materials tasks, and a multi-group benchmark on small, real-world datasets found fine-tuned open-source LLMs better than traditional machine learning in most cases \citep{VanHerck2025Assessment}. For inorganic crystals, transformers given text descriptions of composition, symmetry, and site geometry outperformed crystal graph networks on four of five classification properties and remained accurate in the ultra-small-data limit \citep{Korolev2023Interpretable}. Similar text-based models have been fine-tuned for formation energy, band gap, and superconducting transition temperature \citep{Choudhary2024AtomGPT} and for inorganic synthesizability and precursor selection \citep{Kim2024Synthesis}.

Language models can also help without task-specific training. With in-context learning, a frozen LLM can regress a property, with uncertainty, from a few examples in the prompt; used as the surrogate in Bayesian optimization of catalysts, this matched or outperformed Gaussian processes \citep{Ramos2023BOICL}. Frozen LLM embeddings can instead serve as features for a small regressor (Section~\ref{sec:representation}), and aligning a language model with graph-network embeddings during pretraining reduced adsorption-energy errors by about 10\% \citep{Ock2024GraphAssisted}. These results are not uniformly positive: a systematic study of LLM features and parameter-efficient fine-tuning as Bayesian-optimization surrogates concluded that general-purpose LLMs are not automatically advantageous and must be evaluated against strong baselines \citep{Kristiadi2024Sober}.

Domain-adapted models aim to make the language prior itself more useful. DARWIN~1.5 \citep{Xie2024DARWIN15}, trained on millions of materials papers and 21 experimental datasets, predicts properties from natural language with large gains over its base model by transferring across small tasks. LLaMat \citep{Mishra2024LLaMat} continues pretraining on materials literature and crystallographic data. Multimodal and agent-based systems take a complementary route: MatterChat \citep{Tang2025MatterChat} trains only a bridging module between a pretrained interatomic potential and an LLM, while agents such as LLaMP \citep{Chiang2024LLaMP} answer property questions by retrieving database values or calling property models and simulations, which grounds their answers without fine-tuning. Whether these advantages persist for structure-sensitive crystal properties, where text representations underuse geometry \citep{Alampara2026Mattext} and prompted general-purpose models remain well behind task-specific ones \citep{Rubungo2025Llm4matbench}, remains open; most of the positive low-data evidence so far comes from composition-dominated, experimental, or molecular tasks.
\section{Benchmarks and leaderboards}\label{sec:benchmarks}
Before 2020, property models were usually evaluated on author-chosen subsets of a database with author-chosen splits, making comparisons across papers unreliable. Community benchmarks fix the data, splits, and metrics so that methods can be compared; leaderboards make the comparison public and continuous. Table~\ref{tab:benchmarks} summarizes the main benchmarks.

\begin{table}[!tbp]
\centering\small
\caption{Benchmarks and leaderboards for crystal property prediction. Leaderboard snapshots were read from the live sites on 8 November 2026 and will change.}
\label{tab:benchmarks}
\begin{tabularx}{\linewidth}{P{28mm}P{40mm}Y}
\toprule
Benchmark & Scope & Protocol and metrics \\
\midrule
Matbench \citep{Dunn2020Matbench} & 13 tasks, 312 to about 132k samples; composition and structure inputs & Nested 5-fold CV; MAE (10 regression tasks), ROC-AUC (3 classification tasks) \\
Matbench Discovery \citep{Riebesell2025Matbenchdiscovery} & Prospective stability screening on WBM substitution structures; geometry; thermal conductivity & Train on MPtrj or larger sets, test on unrelaxed WBM inputs; F1, DAF, MAE, RMSD, $\kappa_{\mathrm{SRME}}$; combined performance score (CPS) \\
JARVIS-Leaderboard \citep{Choudhary2024Jarvisleaderboard} & AI, electronic structure, force fields, quantum computation, experiments; 322 benchmarks & Fixed splits per task; MAE, RMSE, accuracy, spectral error \\
MatDeepLearn \citep{Fung2021Matdeeplearn} & GNN comparison on bulk, surface, 2D, cluster data & Common framework, hyperparameter-tuned baselines \\
OOD benchmark \citep{Omee2024Ood} & Structure-based OOD splits of Matbench-derived tasks & Cluster, space-group, element held-out splits; MAE degradation vs.\ random \\
MLIP Arena \citep{Chiang2025Mliparena} & Universal potentials & Diatomics, EOS, MD stability, phonons, NEB, elasticity \\
Phonon benchmark \citep{Loew2025Phonons} & Harmonic phonons of about 10k materials & Frequency and thermodynamic errors vs.\ DFT \\
LLM4Mat-Bench \citep{Rubungo2025Llm4matbench} & LLM property prediction from composition, CIF, or text & Regression and classification across 45 properties \\
MaCBench \citep{Alampara2025Multimodal} & Vision-language understanding in chemistry and materials & Task accuracy \\
\bottomrule
\end{tabularx}
\end{table}

\subsection{Matbench}
Matbench \citep{Dunn2020Matbench} defines 13 supervised tasks drawn from Materials Project, JARVIS, and experimental sources, ranging from 312 exfoliation energies to about 132k formation energies, with composition-only and structure-based inputs and nested five-fold cross-validation. Its leaderboard reports per-task results without an overall ranking. On 8 November 2026 the formation-energy task (\texttt{matbench\_mp\_e\_form}) was led by coGN (MAE 0.0170~eV/atom), followed by coNGN (0.0178) and ALIGNN (0.0215) \citep{Ruff2024coNGN,Choudhary2021ALIGNN}. The leaders differ by task: graph networks dominate the large structure tasks, while MODNet \citep{DeBreuck2021MODNet} leads several of the smallest, which is itself a useful finding about the data-size dependence of model choice. Because Matbench uses random folds on redundant data, its scores measure in-distribution accuracy (Section~\ref{sec:ood}); its tasks have been reused to build redundancy-controlled and OOD variants \citep{Li2024MDHIT,Omee2024Ood}.

\subsection{Matbench Discovery}
Matbench Discovery \citep{Riebesell2025Matbenchdiscovery} evaluates models as they are used in prospective discovery: given an unrelaxed structure from a large set of substitution-generated WBM candidates, predict whether it is thermodynamically stable with respect to the Materials Project convex hull. This rewards models that can relax structures, which is why universal interatomic potentials have dominated it since its release. The benchmark has since added geometry-optimization error (RMSD) and lattice thermal conductivity ($\kappa_{\mathrm{SRME}}$), a demanding test of second- and third-order force constants, and combines them into a combined performance score (CPS). It distinguishes ``compliant'' models trained only on the designated training data from models trained on larger datasets such as OMat24 and Alexandria. On 8 November 2026 the top three entries by CPS in the combined table were DPA-4.1-Max-OAM-PFT (CPS 0.913, F1 0.935), Prophet-OAME-MBD (0.912, F1 0.928), and DPA-4.1-Max-OAM (0.910, F1 0.933); several of these recent entries do not yet have peer-reviewed papers. The leading F1 scores above 0.9 show that stability classification on this distribution is approaching saturation, shifting attention to the thermal-conductivity and physical-consistency components.

\subsection{JARVIS-Leaderboard}
JARVIS-Leaderboard \citep{Choudhary2024Jarvisleaderboard} is broader in scope: it hosts benchmarks for AI property prediction, electronic-structure methods, force fields, quantum computation, and experiments under one framework, with each contribution submitted as code and predictions for reproducibility. On 8 November 2026 the site listed 322 benchmarks, 2087 contributions, and 503 methods; AI contributions were the largest category. For the JARVIS-DFT 3D formation-energy task, coGN led (MAE 0.0271~eV/atom), followed by coNGN (0.0291) and PotNet (0.0293). The inclusion of electronic-structure and experimental benchmarks allows ML errors to be placed alongside the disagreement between DFT functionals and between DFT and experiment, which is the appropriate scale for judging whether further reductions in ML error are meaningful.

\subsection{Interatomic-potential and LLM benchmarks}
As uMLIPs became the default stability predictors, dedicated benchmarks appeared that test physical behavior beyond energy and force errors: MLIP Arena \citep{Chiang2025Mliparena}, phonon benchmarks \citep{Loew2025Phonons}, and the softening analysis of Deng et al.\ \citep{Deng2025Softening}. For language models, LLM4Mat-Bench \citep{Rubungo2025Llm4matbench} is the largest property benchmark, and MaCBench evaluates multimodal extraction and reasoning \citep{Alampara2025Multimodal}.

\subsection{How benchmark design shapes progress}
Three lessons emerge from the history of these benchmarks. First, rankings depend on the split: model orderings on random splits do not carry over to OOD splits \citep{Omee2024Ood}, and redundancy control changes the apparent size of improvements \citep{Li2024MDHIT}. Second, rankings depend on the metric: low regression error does not imply good discovery performance \citep{Bartel2020Stability,Borg2023Discovery}, which motivated the classification-based metrics of Matbench Discovery. Third, rankings depend on training data as much as architecture: the leading Matbench Discovery entries differ more in training set size and composition than in network design, which the benchmark's compliant/non-compliant distinction partly addresses. A benchmark that reports in-distribution, redundancy-controlled, and OOD scores together, with calibrated uncertainty and a stated compute and data budget, does not yet exist and would be the most valuable addition to the field.
\section{Open challenges and outlook}\label{sec:outlook}
A decade ago the limiting factor in materials property prediction was model accuracy on standard benchmarks. That gap has largely closed: graph networks, transformers, and universal interatomic potentials now approach the noise floor of their training labels on in-distribution tests (Section~\ref{sec:dataquality}). The question that remains is whether a model can be trusted on the materials that discovery actually needs, which are new, extreme, defective, or measured rather than computed. Read together, the preceding sections point to three linked challenges: measuring performance in a way that reflects discovery, supplying data and physics beyond the ordered bulk crystals on which most models are trained, and building models whose knowledge transfers across properties, fidelities, and material classes. We discuss them in turn, and then how they depend on one another.

The largest gap between published accuracy and practical usefulness is evaluation. Random splits on redundant databases should be supplemented by default with redundancy-controlled splits \citep{Li2024MDHIT}, out-of-distribution splits whose distance from the training data is quantified \citep{Li2025ProbingOOD}, and prospective or temporal test sets \citep{Li2023Robustness,Riebesell2025Matbenchdiscovery}, and reporting should include uncertainty calibration under shift \citep{Varivoda2023UQ} and discovery-oriented metrics \citep{Borg2023Discovery}. Better evaluation matters most at the tails of property distributions---the highest conductivity, the widest gap at given stability---because that is where discovery operates and where training data are thinnest. Yet methods aimed explicitly at extrapolation remain few \citep{Kauwe2020Extraordinary,Segal2025KnownUnknowns,Sugiura2026Decoupled}, and no standard benchmark targets the tail. Uncertainty is the natural bridge between these goals, but Section~\ref{sec:uq} showed that calibration fitted in distribution transfers poorly out of it, and Section~\ref{sec:xai} that explanations can differ between equally accurate models. Benchmarks that score calibration, tail recall, and the stability of explanations alongside error would reward the properties that discovery depends on.

Even a perfectly evaluated model is limited by what its training data cover. Most models predict DFT quantities for ordered, defect-free bulk crystals, whereas applications need measured properties of real materials. Multi-fidelity and transfer methods \citep{Chen2021MultiFidelity,Jha2019Transfer} bridge part of this gap, but experimental datasets remain small, inconsistent, and frequently lack structures, and larger, curated, structure-linked experimental datasets would have more impact than further architecture improvements. The same limitation applies to the targets themselves. Tensors, spectra, and Hamiltonians are increasingly accessible \citep{Wen2024MatTen,Li2022DeepH,Okabe2024VVN}, but finite-temperature, defect, interface, and disordered-material properties remain largely outside current benchmarks.

Defects and disorder illustrate the difficulty. Many functional properties are controlled by point defects, partial site occupancy, or pore geometry, and defect properties require large supercells and relaxed defect structures. Defect-specific graph networks avoid part of this cost by predicting vacancy formation enthalpies from the host crystal alone \citep{Witman2023DefectGNN}, and SuperCon3D shows that structures with partial occupancy can be modeled directly rather than discarded \citep{Chen2024Superconductivity}. Metal--organic frameworks, zeolites, and other porous materials pose a related problem: unit cells are large and adsorption depends on the whole pore network. Shared benchmarks for defective, disordered, and porous materials, comparable to Matbench for bulk crystals, are needed before progress in these areas can be measured.

Beyond these, several material classes have active machine-learning literatures that this survey covers only in passing, and each stretches the representations of Sections~\ref{sec:features} and~\ref{sec:representation} in a different direction. Oxide glasses lack long-range order, so their models are mostly composition based, and the open challenges have been reviewed \citep{Ravinder2021Glasschallenges}. Alloys, and especially high-entropy alloys, combine chemical disorder with processing-dependent microstructure, so their properties must be predicted by averaging over atomic configurations or from composition and processing descriptors \citep{Hart2021Mlalloys,Liu2023Heareview}. Surfaces and interfaces underpin catalysis: the OC20 dataset \citep{Chanussot2021Oc20} made adsorption-energy prediction a large-scale benchmark, and interpretable descriptors for catalyst surfaces have been reviewed \citep{Esterhuizen2022Interpretablecatalysis}. Polymers are described by repeat units and chain statistics rather than unit cells, and polymer informatics has developed its own fingerprints, language models, and benchmarks \citep{Chen2021Polymerinformatics}. Many methods reviewed here transfer to these classes, but their representations and data regimes differ enough that each deserves dedicated treatment.

Because labeled data will remain scarce for most of these targets, progress depends on models whose knowledge transfers. Universal potentials provide excellent representations for energy-related properties, but their value for electronic, optical, and transport properties depends on fine-tuning and on the information their pretraining objective captures \citep{Shoghi2024JMP,Kong2025MatterTune}; systematic comparisons of frozen universal-potential features, task-specific networks, and descriptor models across data regimes would clarify when pretraining pays off. The application areas of Section~\ref{sec:application-areas} suggest a complementary route: models that predict the physical ingredients of a property---spectral functions, force constants, migration barriers, Born effective charges---transfer better than models that regress the property directly, and they connect naturally to physics-informed design (Section~\ref{sec:physics}). Text-based and multimodal models extend transfer in another direction, but so far rely more on composition than on geometry \citep{Alampara2026Mattext}. Their most likely role is as interfaces and orchestrators that call specialized property models, with the risk of unverifiable outputs that this entails \citep{Van2026Survey}. Finally, transfer to the laboratory requires predicting not only whether a material performs well but whether it can be made: in several application areas the highest-performing candidates are thermodynamically metastable, so synthesizability models (Section~\ref{sec:semisup}) increasingly determine which predictions reach experiment.

The three challenges are not independent. Benchmarks determine which data are collected and which models appear to win; data coverage limits what any model can learn, however well it is evaluated; and models that transfer are needed precisely because the data that discovery requires will always be scarcer than the data that are easy to compute. Progress on one therefore depends on the others: tail- and calibration-aware benchmarks built on curated, structure-linked, multi-fidelity data, with models that predict physically meaningful intermediate quantities and report their uncertainty, would close more of the gap between benchmark accuracy and discovery than further gains on in-distribution leaderboards.

\section{Conclusion}
Materials property prediction has progressed from descriptor-based kernel and tree models to equivariant foundation models trained on hundreds of millions of DFT labels. Accuracy on standard in-distribution benchmarks is now close to the intrinsic noise of the underlying DFT data for the most common targets. The open problems have shifted to generalization: redundancy-aware and out-of-distribution evaluation, calibrated uncertainty, extrapolation to unusual properties, and learning from the small and heterogeneous data that characterize most properties of practical interest. Benchmarks and leaderboards---Matbench, Matbench Discovery, and JARVIS-Leaderboard---have been decisive in making progress measurable, and their next iterations will determine whether the field optimizes for what discovery actually requires. The curated list released with this survey is intended to track that progress.

\section*{Data availability}
The curated catalogue of citations, the table of property datasets, and the leaderboard snapshots for Matbench, Matbench Discovery, JARVIS-Leaderboard, and MLIP Arena are maintained at \url{https://github.com/usccolumbia/awesome-materials-property-prediction}.
\section*{Acknowledgements}
We would like to thank the support of the Anthropic's Claude Team plan for scientists, a specialized program for academic and nonprofit research labs across all scientific fields. We also greatly appreciate the support from OpenAI for the ChatGPT for Academic Researchers program. AI tools (Anthropic's Claude and OpenAI's ChatGPT) were used to collect relevant papers, extract dataset entries, and assist with preparing initial drafts of sections and polishing the language, under the author's direction. All content, including every reference and dataset entry, was adjusted, reviewed, and verified by the author, who takes full responsibility for the content of this article.

\section*{Competing interests}
The authors declare no competing interests.

\bibliographystyle{unsrtnat}
\bibliography{references}
\end{document}